\documentclass[a4paper, 11 pt]{article}
\usepackage[T1]{fontenc}
\usepackage[utf8]{inputenc}
\usepackage[english]{babel}
\usepackage{amsmath}
\usepackage{amssymb}
\usepackage{braket}
\usepackage{mathtools}
\usepackage{dsfont}
\usepackage{subcaption}
\usepackage{booktabs}
\usepackage{yfonts}
\usepackage{setspace}
\usepackage{cite}
\usepackage{verbatim}
\usepackage{graphicx}
\usepackage{framed}
\usepackage{bbm}

\usepackage{amstext} 
\usepackage{array}   
\newcolumntype{C}{>{$}c<{$}} 

\usepackage{geometry}
\usepackage[usenames,dvipsnames]{color}
\usepackage{tikz}
\usetikzlibrary{calc}
\usepackage{hyperref}
\hypersetup{
  colorlinks,
  citecolor=Blue,
  linkcolor=Blue,
  urlcolor=Blue}

\numberwithin{equation}{section}

\def\be{\begin{equation}}
\def\ee{\end{equation}}

\newcommand{\diff}{\mathrm{d}}
\newcommand{\ii}{\mathrm{i}} 

\newcommand{\dd}{\mathrm{d}}
\newcommand{\wt}{\widetilde}

\newcommand{\cC}{\mathcal{C}}
\newcommand{\cD}{\mathcal{D}}

\newcommand{\cJ}{\mathcal{J}}

\newcommand{\cL}{\mathcal{L}}

\newcommand{\cN}{\mathcal{N}}
\newcommand{\cO}{\mathcal{O}}
\newcommand{\cP}{\mathcal{P}}

\newcommand{\cR}{\mathcal{R}}

\newcommand{\bC}{\mathbb{C}}

\newcommand{\bR}{\mathbb{R}}

\newcommand{\bT}{\mathbb{T}}

\newcommand{\bZ}{\mathbb{Z}}

\newcommand{\fkc}{\mathfrak{c}}

\newcommand{\fkh}{\mathfrak{h}}

\newcommand{\fkm}{\mathfrak{m}}

\newcommand{\fkp}{\mathfrak{p}}

\newcommand{\fkq}{\mathfrak{q}}

\newcommand{\fkt}{\mathfrak{t}}

\begin{document}

\interfootnotelinepenalty=10000

\pagestyle{empty}

\begin{center}

$\,$
\vskip 2cm

{\LARGE{\bf Topological Solitons from the Superconformal Index}}

\vskip 1cm

{\large
Edoardo Colombo,
Enrico Turetta
}

\vskip 1cm

\end{center}

\renewcommand{\thefootnote}{\arabic{footnote}}

\begin{center}
{\it Department of Physics and Research Institute of Basic Science, Kyung Hee University, Seoul 02447, Republic of Korea}.

\vskip 0.5cm

{\small
       {\it E-mail:}
       \href{mailto:edoardo.colombo@khu.ac.kr}{\texttt{edoardo.colombo@khu.ac.kr}},\:\:
       \href{mailto:enrico.turetta@khu.ac.kr}{\texttt{enrico.turetta@khu.ac.kr}}
}

\vskip 3cm

 {\bf Abstract} 
\end{center}

{\noindent 
We consider the Bethe-Ansatz formulation of the superconformal index of four-dimensional ${\cal N}=4$ super Yang-Mills theory, revisiting the analysis of the well-known Hong-Liu solutions. We identify a novel large-$N$ regime, yielding contributions to the logarithm of the index that are linear in the chemical potentials at leading $N^2$ order. We show that these contributions reproduce the on-shell action of a family of AdS$_5$ supersymmetric horizonless topological solitons with orbifold singularities. To this end, on the gravity side, we use equivariant localization to derive a general formula for the on-shell action of generic supersymmetric solutions of 5D gauged supergravity with U$(1)^3$ isometry and orbifold singularities, without the need to construct these geometries explicitly. Focusing on the topological solitons in STU supergravity, we use these results to establish a holographic dictionary between the integers entering the field-theory analysis and those characterizing the gravitational configurations. For a large family of Hong-Liu solutions, we also compute all the perturbative $1/N$ corrections and compare subtle phase terms between the field-theory and gravity sides.}


\setcounter{page}{1}
\pagestyle{plain}

\newpage

\tableofcontents

\newpage 


\section{Introduction}

The supersymmetric indices of superconformal field theories (SCFTs) provide a fundamental tool for investigating quantum gravity through holography, and for understanding the statistical origin of black hole entropy.
In this work, we will focus on the superconformal index of four-dimensional SCFTs\cite{Romelsberger:2005eg,Kinney:2005ej}, a protected observable that receives contributions from states preserving two supercharges.
For holographic four-dimensional SCFTs, the dual five-dimensional gauged supergravity admits asymptotically anti-de Sitter (AdS) black hole solutions preserving the same amount of supersymmetry~\cite{Gutowski:2004ez,Gutowski:2004yv,Chong:2005hr,Kunduri:2006ek}.
The holographic duality then predicts that the gravitational supersymmetric partition function to which these black holes contribute should be computed by the dual superconformal index.

A major breakthrough was the realization that there exists a large-$N$ complex saddle-point of the superconformal index which reproduces the gravitational on-shell action of these AdS$_5$ black holes~\cite{Cabo-Bizet:2018ehj,Choi:2018hmj,Benini:2018ywd}, from which the Bekenstein-Hawking entropy is recovered through a suitable Legendre transform~\cite{Hosseini:2017mds}. 
Subsequent developments~\cite{Aharony:2021zkr} clarified that a larger family of Euclidean black holes, obtained by performing suitable discrete transformations, such as orbifolds and integer shifts of the black hole thermodynamic potentials, contribute to the same superconformal index.
For a review of recent developments, see e.g.~\cite{Cassani:2025sim}. Despite this progress, a systematic understanding of all possible supersymmetric gravitational phases encoded in the large-$N$ limit of the superconformal index remains elusive.\footnote{Other gravitational configurations that are expected to contribute to the microcanonical index at large $N$ have been considered, e.g., in~\cite{Choi:2025lck}.}

The superconformal index admits a representation as a matrix integral over gauge holonomies, whose large-$N$ limit can be studied using a variety of methods. For instance, these include Cardy-like expansions (for an incomplete list of references, see~\cite{Choi:2018hmj,Cabo-Bizet:2019osg,Honda:2019cio,ArabiArdehali:2019tdm,ArabiArdehali:2019orz,ArabiArdehali:2021nsx,Gadde:2020bov,Kim:2019yrz,Cassani:2021fyv}), an elliptic extension of the matrix model facilitating the large-$N$ saddle-point analysis~\cite{Cabo-Bizet:2019eaf,Cabo-Bizet:2020nkr,Colombo:2021kbb}, and the Bethe-Ansatz approach~\cite{Benini:2018mlo,Benini:2018ywd,Lanir:2019abx,GonzalezLezcano:2019nca,GonzalezLezcano:2020yeb,Benini:2020gjh,Aharony:2021zkr,Colombo:2021kbb,Mamroud:2022msu,Amariti:2026pen},\footnote{The Bethe Ansatz approach has also been employed to investigate the superconformal index exactly at finite rank $N$, see ~\cite{Benini:2021ano,Lezcano:2021qbj,Cabo-Bizet:2024kfe,Amariti:2025vjd,Fazzi:2026fao,Fazzi:2026wkb,Eghrari:2026hhq,DeMarco:2026wud}.} among others \cite{Copetti:2020dil,Choi:2021lbk,Choi:2021rxi,Choi:2023tiq}.
In this paper, we consider the Bethe-Ansatz (BA) formulation of the superconformal index of four-dimensional ${\cal N}=4$ super Yang-Mills (SYM) theory with gauge group SU$(N)$. This method provides an exact rewriting of the superconformal index as a sum over residues of a suitably reformulated contour integral, whose poles are located at the solutions of a set of transcendental equations, known as Bethe Ansatz Equations (BAEs)~\cite{Benini:2018mlo}. 
Although there is no a priori reason to expect that every single solution to the BAEs has a gravitational counterpart, it is appealing to try to interpret each individual term in the BA expansion in terms of asymptotically AdS$_5\times S^5$ geometries.\footnote{Indeed, some motivation for this perspective comes from the agreement at large-$N$ between the contributions to the BA formula and the saddle points obtained from the elliptic extension of the matrix model established e.g. in~\cite{Cabo-Bizet:2020ewf,Colombo:2021kbb}. Similar results have also been obtained for the saddles of the original matrix integral \cite{Choi:2021rxi}. An interesting parallel also arises from the recent analysis of~\cite{Lee:2026xzq} (see also~\cite{Lee:2025veh}), where the holographic interpretation of an expansion over residues of the grandcanonical partition function of two-dimensional SCFTs was explored. There, too, the residues at the poles encountered after a suitable deformation of the integration contour are associated with contributions from individual bulk configurations, in that case $({\rm AdS}_3\times S^3)/\mathbb Z_k$ orbifolds.}

In this paper we will find new contributions to the BA formula that reproduce at large $N$ the gravitational on-shell actions of certain supersymmetric horizonless AdS$_5$ configurations, carrying macroscopic charges but exhibiting vanishing entropy, and characterized by a non-trivial topology supported by the presence of quantized fluxes. We will refer to them as topological solitons. Although (smooth) topological solitons were first constructed in five-dimensional gauged supergravity more than twenty years ago~\cite{Cvetic:2005zi,Chong:2005hr} (see also the later generalizations~\cite{Cassani:2015upa, Durgut:2021bpk,Durgut:2023rmu}), their holographically dual description has so far remained comparatively poorly understood. Furthermore, our analysis will lead us to consider a larger class of topological solitons than those studied in previous literature, allowing for horizonless AdS$_5$ geometries with orbifold singularities.

A precedent\footnote{Other supersymmetric geometries with orbifold singularities have also recently played a role in supersymmetric holography in other contexts, see e.g.~\cite{Ferrero:2020laf,Ferrero:2020twa,Colombo:2024mts}.} for our analysis involving horizonless orbifold geometries is offered by recent developments in the context of the duality between quantum gravity on AdS$_3\times S^3 \times K3$ and the D1-D5 CFT. Here, the D1-D5 elliptic genus admits an exact rewriting, also known as Farey-tail expansion~\cite{Dijkgraaf:2000fq}, as a sum over modular images of a finite set of polar contributions, which correspond to states lying below the threshold for black hole formation. These modular images are then interpreted as SL$(2,\mathbb Z)$ families of AdS$_3\times S^3$ black holes contributing to the supersymmetric partition function. 
This picture was recently revisited in~\cite{Cassani:2026njv} (see also~\cite{Lee:2026xzq}), where a family of suitable Euclidean horizonless $({\rm AdS}_3\times S^3)/\mathbb Z_k$ orbifold geometries was identified with (a subset of) the polar contributions,\footnote{It may also be useful to recall that the Lorentzian versions of these horizonless AdS$_3\times S^3$ geometries were previously understood in~\cite{Giusto:2012yz} as states of the dual D1-D5 CFT obtained by fractional spectral flow of Ramond-Ramond ground states.} through a direct comparison of the corresponding saddle-point actions, thereby providing evidence that such configurations contribute to the gravitational partition function computed by the dual elliptic genus. These horizonless geometries can be obtained starting from topological solitons of five-dimensional ungauged supergravity, upon uplifting to type IIB supergravity on $S^1\times K3$ and taking a suitable decoupling limit that removes the asymptotically flat space; hence, they
are closely related to the subclass of the solitons considered in this work that admit a limit to ungauged supergravity. 
Indeed, we will later encounter some further analogies with this AdS$_3$/CFT$_2$ setup, including the subtle role of modularity in relating horizonless and black hole contributions. 

Obtaining the holographic match requires computing the on-shell action of the asymptotically AdS$_5$ solutions of interest. However, we face the limitation that the catalogue of explicitly known supersymmetric solutions in five-dimensional gauged supergravity remains to this date quite scarce. 
The way forward is offered by equivariant localization~\cite{Martelli:2023oqk,BenettiGenolini:2023kxp}, which allows many gravitational observables, including on-shell actions, to be computed from topological data associated with the degeneration loci of the isometry group, even when the solution realizing that topology is not known explicitly (assuming, however, its existence). A number of works have developed alternative approaches to the localization of the supergravity action in five (or, more generally, odd) dimensions~\cite{Couzens:2024vbn,Cassani:2024kjn,BenettiGenolini:2025icr,Colombo:2025ihp,Colombo:2025yqy,Gaar:2026nqq,Cassani:2026teb,BenettiGenolini:2026cdw,Gaar:2026gmo}. A main difficulty in this context is the consistent treatment of the Chern-Simons terms in the supergravity action in the presence of a topologically non-trivial gauge bundle. In this work, we adopt the approach of~\cite{Colombo:2025ihp,Colombo:2025yqy}, which combines the localization formula for foliated manifolds~\cite{Goertsches:2015vga}, extended to manifolds with boundary in~\cite{Colombo:2025ihp}, with the patchwise formulation of~\cite{Colombo:2025yqy}. We further generalize this setup to accommodate orbifold singularities, showing that the renormalized on-shell action is still expressed in terms of topological data associated with the degeneration loci of the U$(1)^3$ isometry group.

\medskip

Well-known solutions to the BAEs of ${\cal N}=4$ SYM are given by the Hong-Liu (HL)~\cite{Hong:2018viz} family, characterized by three integers denoted by $\{m,n,r\}$, with $N = nm$. It was shown e.g.~in~\cite{Benini:2018ywd,Aharony:2021zkr} that the large-$N$ contribution of these solutions in the large-$n$ regime
\begin{equation}\label{eq:HL_BH}
    \Bigl\{ m\,,\,\frac Nm\,,\,r\Bigr\}\,,\qquad \text{with}\:\:\:m,r\sim {\cal O}(N^0)\,,
\end{equation}
reproduces the on-shell action of a discrete family of Euclidean supersymmetric orbifolds of the AdS$_5$ black holes. The integers $(m,r)$ specify the U$(1)\subset$ U$(1)^3$ isometry whose orbits become contractible where the Euclidean geometry caps off. Schematically, the corresponding Killing vector is given by
\begin{equation}
\label{eq:vector_BH}
    V = m\partial_{\phi_0} + r\left(\partial_{\phi_1} + \partial_{\phi_2}\right)\,,
\end{equation}
where $\phi_0$ parametrizes the asymptotic Euclidean time circle, while $\phi_{1,2}$ are the two angles on $S^3$.\footnote{Here, the conformal boundary topologically is taken as $S^1\times S^3$.} The geometries exhibit orbifold singularities in five dimensions whenever ${\rm gcd}(m,r)>1$. 

In this work, however, we investigate an alternative large-$N$ regime, corresponding to:
\begin{equation}\label{eq:HL_TS}
     \Bigl\{ \frac Nn\,,\,n\,,\,r\Bigr\}\,,\qquad \text{with}\:\:\:n,r\sim {\cal O}(N^0)\,.
\end{equation}
Within this family, the $\{N,1,0\}$ contribution has already been studied in \cite{Benini:2018ywd} and does not have ${\cal O}(N^2)$ growth within the domain of convergence of the index.  We find that the $\{N,1,0\}$ contribution is the exception, and for $n>1$ we uncover novel ${\cal O}(N^2)$ contributions to the logarithm of the superconformal index that are linear in the chemical potentials.
This linear behaviour is reminiscent of that of the polar contributions to the D1-D5 elliptic genus~\cite{Dijkgraaf:2000fq} mentioned above, and is also the one exhibited by the on-shell action of the (smooth) topological solitons computed in~\cite{Colombo:2025yqy}. Indeed, the holographic match we will establish in section~\ref{sec:holographicmatch} identifies these contributions with horizonless orbifolds whose degenerating U$(1)\subset$ U$(1)^3$ is associated with the Killing vector
\begin{equation}\label{eq:vector_TS}
    V = \pm \,n\left(\partial_{\phi_1} + \partial_{\phi_2}\right)\,.
\end{equation}
In contrast to the black hole case, the contractible circle does not wrap the Euclidean time direction, then, the Lorentzian counterpart of these solutions (when it exists) would not possess a Killing horizon. For $n>1$, these configurations exhibit orbifold singularities in five dimensions. An analogy with the AdS$_3$/CFT$_2$ setup emerges from the modular properties of the BAEs~\cite{Hong:2018viz,Benini:2018ywd}. Indeed, we show that a suitable SL$(2,\mathbb Z)$ modular transformation maps the HL solutions associated with topological solitons to families of HL solutions corresponding to orbifolded black holes:
\begin{equation}
    \begin{pmatrix}
        a & b \\ c & d
    \end{pmatrix}
    \,\,:\,\,\Bigl\{ \frac Nn\,,n\,,r\Bigr\} \,\longmapsto\,\Bigl\{ cn\,,\,\frac{N}{cn}\,,\,-an\Bigr\}\,,\qquad ad-bc=1\,,\quad c> 0\,,
\end{equation}
provided $ r= d\,N/(nc)$ modulo $n$, and $N/nc\in\mathbb Z$. Starting from a topological soliton with a certain $n>0$, then, the transformation gives a family of black holes with order of the orbifold singularity given by $n$, since ${\rm gcd}(cn,-an) = n$.
The integer $r$ labelling the HL solutions \eqref{eq:HL_TS} does not appear in the vector \eqref{eq:vector_TS}. In fact, a stronger statement holds: the leading large-$N$ contributions of these solutions turn out to be independent of $r$. We then studied all perturbative subleading terms in the $1/N$ expansion (under a mild restriction that we discuss), and observed that $r$ only enters at subleading order through a phase term independent of the chemical potentials. Then, summing over the different values of $r$ leads to cancellations, unless a suitable divisibility condition between $N$ and the orbifold order $n$ is imposed. This will play an important role in section \ref{sec:holographicmatch}, allowing us to match not only the part of the on-shell action which is linear in the chemical potentials, but also the more subtle phase terms. We also revisit the analysis of the perturbative subleading terms in $1/N$ for the HL solutions in the regime \eqref{eq:HL_BH}, extending the previous analysis of \cite{GonzalezLezcano:2020yeb,Aharony:2021zkr,Mamroud:2022msu}.

\medskip

On the supergravity side, we consider (complex) Euclidean supersymmetric solutions of five-dimensional gauged supergravity with U$(1)^3$ isometry and conformal boundary $S^1\times S^3$, extending previous literature by allowing for orbifold singularities. The geometric and topological data of these solutions are encoded in a collection of integer vectors $V^0,\ldots,V^d$, which we call \emph{fan}, where each vector $V^a$ specifies a U$(1)\subset$ U$(1)^3$ whose orbits degenerate along a codimension-two locus ${\cal D}_a$.\footnote{By analogy with the nomenclature introduced in~\cite{Gibbons:1979xm}, we will sometimes refer to the codimension-two loci as \emph{bolts}.}
These compact bolts have in general the topology of branched lens spaces or $S^1$ times spindle, with their geometries and singularities entirely specified by the fan data. In our analysis, we will devote particular care to the regularity and global properties of the gauge fields. To accommodate orbifold singularities while accounting for the non-trivial topology of the gauge bundles, we combine the approach of~\cite{Ferrero:2021etw}, interpreting the regular gauge field as a connection on a U$(1)$-principal orbibundle, with a patchwise description, with gauge fields related by gauge transformations on overlapping patches. The quantization of the latter allows us to introduce a set of integers encoding the gauge topology of the solution, interpreted as either magnetic fluxes or flat connection parameters~\cite{Colombo:2025yqy}. We finally show how the integers characterizing the fan and gauge topology participate (together with the chemical potentials carried by the solutions) in the thermodynamical constraints that follow from the regularity of the Killing spinor. 

Since the five-dimensional supergravity action contains Chern-Simons terms that are not locally gauge invariant, to obtain a consistent definition we follow the standard prescription based on the uplift of these terms to an auxiliary six-dimensional space. Concretely, we construct such extension by supplementing the fan with an additional vector and extending the gauge fields without introducing new patches, and, as a consequence of this prescription, the choice of auxiliary vector turns out to encode a residual ambiguity in the parametrization of these gauge fields. 
In the patchwise formulation, the on-shell action is then expressed as a sum of contributions from the individual patches, supplemented by additional terms supported at their interfaces. We finally apply patchwise the localization theorem~\cite{Goertsches:2015vga,Colombo:2025ihp}, which, for spaces with orbifold singularities, takes also into account the orbifold orders. However, when expressed in terms of the fan vectors, the explicit dependence on the orbifold order drops out, so that the final result for the renormalized on-shell action, given in~\eqref{eq:localizedaction_final}, takes the same form as the one derived for smooth geometries in~\cite{Colombo:2025yqy}. The result only depends on the integers specifying the geometric and gauge data, and the chemical potentials specified as boundary conditions. 
The presence of the orbifold singularities manifests itself implicitly in the final formula through these fan and gauge data, and it results in a subtle dependence of the on-shell action on the gauge ambiguity mentioned above. Indeed, as we illustrate in explicit examples, orbifold singularities allow for a residual enigmatic dependence on the auxiliary vector specifying the choice of six-dimensional extension, entering through a phase term independent of the chemical potentials. For the topological solitons we are interested in, we show that this ambiguity is resolved by assuming the divisibility condition arising from the field-theory analysis.

After the general analysis, we specialize our discussion to the STU supergravity model, which admits a consistent uplift to type IIB supergravity on $S^5$. In ten dimensions, the five-dimensional fields are geometrized as connections determining the fibration of the internal $S^5$ over the external asymptotically AdS$_5$ factor, and we explicitly show how the fibration data relate to the five-dimensional magnetic fluxes and flat connection parameters. This is also done patchwise, with gauge transformations between patches becoming coordinate transformations of the angles in $S^5$. As a byproduct, we derive the conditions under which the five-dimensional orbifold singularities are resolved in the uplift.\footnote{Interestingly, for the orbifolded black holes and topological solitons, the condition for the absence of orbifold singularities in the ten-dimensional uplift corresponds, under the holographic dictionary that we establish, to the same condition that we assume (as a simplification) in the field theory analysis of the subleading terms in the $1/N$ expansion.}

\medskip 

Equipped with the general formula for the gravitational on-shell action, we finally establish the holographic match with the leading large-$N$ predictions of the superconformal index. To this end, we specialize to the STU model, restrict to equal angular velocities, and consider configurations with a single compact bolt, corresponding either to the family of orbifolded supersymmetric AdS$_5$ black holes~\cite{Aharony:2021zkr}, with corresponding fan vector given by~\eqref{eq:vector_BH}, or to topological solitons, with degenerating vector~\eqref{eq:vector_TS}. The holographic match amounts to a precise map between the integers characterizing the field-theory analysis and those encoding the geometric and gauge data of the supergravity configurations. For the topological solitons, we show that the divisibility condition emerging from the field-theory analysis is sufficient to resolve the ambiguity in the gravitational on-shell action, allowing us to establish a match that also accounts for the subtle phase terms.\footnote{
We can compare these phase terms between gravity and field theory only for the cases where we have computed the subleading corrections in $1/N$.} We also revisit the holographic match for orbifolded black holes, discussing analogous ambiguities in the phase terms.

We finally emphasize that the holographic match extends to families of supersymmetric configurations for which the explicit solution has not been constructed yet. Nonetheless, equivariant localization allows us to determine their on-shell actions under the sole assumption that such solutions exist. Our gravitational analysis alone cannot then establish their existence (nor their relevance as saddles of the gravitational path integral). However, we interpret the non-trivial agreement with the field-theory predictions as strong evidence in favour of their existence.


\paragraph{Outline of the paper.} The remainder of this paper is organized as follows. In section \ref{sec:fieldtheory}, we review the Bethe Ansatz formulation of the superconformal index of ${\cal N}=4$ SYM, introduce the Hong-Liu solutions, and analyze the two alternative large-$N$ regimes. In section \ref{sec:5D_gravity}, we discuss the geometry and topology of five-dimensional supersymmetric solutions with orbifold singularities. We derive the general formula for the localized on-shell action in section \ref{sec:localization}. In section \ref{sec:uplift}, we study their uplift to type IIB supergravity. Section \ref{sec:holographicmatch} is dedicated to the holographic match. Section \ref{sec:discussion} contains our conclusions and outlook. Appendices \ref{app:specialfunctions} and \ref{app:Jacobian} collect the relevant properties of special functions and the details of the computation of the Bethe-Ansatz Jacobian for both topological solitons and orbifolded black holes (under the restriction we discuss), respectively.


\section{Black holes and topological solitons in ${\cal N}=4$ SYM}\label{sec:fieldtheory}

We start our analysis on the field-theory side, focusing on $\mathcal N=4$ SYM with gauge group SU$(N)$, which is holographically dual to type IIB string theory on AdS$_5\times S^5$. 
At leading order in the large-$N$ expansion, the holographic dictionary relates $N$ to the five-dimensional Newton's constant through
\begin{equation}
\label{eq:holodictionary1}
N^2 = \frac{\ell^3\pi}{2G_5}\,,
\end{equation}
being $\ell$ the AdS$_5$ radius. In section \ref{sec:sciandbaformula} we introduce the superconformal index and its Bethe-Ansatz formulation. In section \ref{sec:HL}, we revisit the well-known Hong-Liu solutions to the Bethe-Ansatz Equations and their modular properties. Finally, in section \ref{sec:largeNTS}, we compare the two relevant large-$N$ regimes we identified, including the analysis of the subleading terms in the large-$N$ expansion. The final results are given in \eqref{eq:orbifoldblackholesN=4} and \eqref{eq:logIfinal}, respectively. We specify there the conditions under which our analysis holds.

\subsection{Superconformal index and the Bethe-Ansatz formula}
\label{sec:sciandbaformula}

In $\mathcal N=1$ notation, $\mathcal N=4$ SYM contains a single vector multiplet and three chiral multiplets, all in the adjoint representation of the gauge group, which we take to be SU($N$). The R-symmetry group is SU$(4)$, and we choose a democratic basis for the generators $Q_{1,2,3}$ of its Cartan subgroup, such that each generator assigns R-charge $2$ to one chiral multiplet and zero to the other two. We introduce two generators of the flavour symmetry group, denoted as $F_{1,2} = \frac12\left( Q_{1,2} - Q_3\right)$, which commute with the supercharge ${\cal Q}$, and the ${\cal N}=1$ superconformal R-charge $R = \frac13\left( Q_1 + Q_2 + Q_3\right)$. All fields in the theory have integer charges under $F_{1,2}$. The fermion number $\mathsf F$ is defined as
\begin{equation}
\mathsf F = 2 J_1 = 2 J_2 = Q_{3} \,,\qquad ({\rm mod}\,\,2)\,,
\end{equation}
where $J_{1,2}$ are the two angular momenta (quantized in half-integer units), related to the Cartan generators of the spatial rotation group SU$(2)_+\times$SU$(2)_-$ as $J_\pm=\frac12(J_1\pm J_2)$.

The superconformal index counting $1/16$-BPS states on $S^3$ is defined by the trace~\cite{Romelsberger:2005eg,Kinney:2005ej}
\begin{equation}\label{eq:SCI}
 {\cal I}\left( \tau,\sigma,\xi_a\right) = {\rm Tr}_{{\cal H}[S^3]} \left( -1\right)^{\mathsf F} {\rm e}^{-\beta\{\cal Q,\,\bar{\cal Q}\}} {\rm e}^{2\pi \ii \tau\left(J_1 + \frac{1}{2}R\right)} {\rm e}^{2\pi \ii\sigma\left(J_2 + \frac{1}{2}R\right)} \prod_{a=1,2}\mathsf {\rm e}^{2\pi \ii \xi_aF_a}\,.
 \end{equation}
It is convenient to redefine the flavour chemical potentials $\xi_{1,2}$ as
\begin{equation}
    \Delta_{1,2} = \xi_{1,2} + \frac{\tau+\sigma}{3}\,,
\end{equation}
and to introduce a third electric chemical potential through the constraint
\begin{equation}
\label{eq:constraintN=4SYM}
\sum_{I=1}^3 \Delta_I - \tau- \sigma = n_0\,,\qquad n_0 \in\mathbb Z\,.
\end{equation}
In terms of these variables, the trace \eqref{eq:SCI} can be rewritten as
\begin{equation}\label{eq:SCItrace}
{\cal I} = {\rm Tr}\,{\rm e}^{\ii \pi \left( 1 - n_0\right) \mathsf F} {\rm e}^{-\beta\{{\cal Q},\bar{\cal Q}\} + 2\pi \ii\tau J_1 + 2\pi \ii \sigma J_2 + \pi \ii\sum_{I=1}^3 \Delta_I Q_I}\,,
\end{equation}
with chemical potentials constrained by \eqref{eq:constraintN=4SYM}.\footnote{The role of the integer $n_0$ was especially emphasized in~\cite{Cabo-Bizet:2018ehj,Cabo-Bizet:2019osg}. Although it may be removed by an integer shift of a chemical potential, a special role is played by the choice $n_0 =1\mod2$. In this case the insertion ${\rm e}^{\ii \pi\left( 1-n_0\right)\mathsf F}$ becomes trivial, allowing the index to be obtained from a grandcanonical partition function without the explicit insertion of a fermion number operator thanks to the constraint \eqref{eq:constraintN=4SYM}.} 

\subsubsection{Bethe Ansatz formula}

The superconformal index \eqref{eq:SCI} admits an exact rewriting as a sum over residues associated with the solutions of a set of transcendental equations, known as Bethe Ansatz Equations (BAEs)~\cite{Benini:2018mlo}. Let us restrict, for simplicity, to equal angular chemical potentials, i.e.
\begin{equation}
    \tau = \sigma\,.
\end{equation}
In this case, the Bethe Ansatz (BA) formula reads
\begin{equation}
\label{eq:BAEindex}
    {\cal I}\left(\Delta,\tau\right) = \kappa_N\sum_{u\in {\rm BAEs}}{\cal Z}\left(u;\Delta,\tau\right) H\left(u;\Delta,\tau\right)^{-1}\,,
\end{equation}
where $u\in$ BAEs denote the set of complexified SU$(N)$ holonomies that serve as (isolated)\footnote{Continuous families of solutions may also occur, but require a separate treatment (see e.g.~\cite{ArabiArdehali:2019orz,Benini:2021ano,Cabo-Bizet:2024kfe,Eghrari:2026hhq}).} solutions to the system of BAEs. These can be expressed as
\begin{equation}
    \label{eq:BAEs}
    \frac{\mathsf Q_i}{\mathsf Q_0} =1\,,\qquad i=1,...,N-1\,,
\end{equation}
where $\mathsf Q_i$, with $i=0,...,N-1$ denote the BA operators
\begin{equation}\label{eq:BAEN=4SYM}
    \mathsf Q_i = {\rm e}^{6\pi\ii\sum_j(u_i-u_j)}\prod_{j=0}^{N-1}\frac{\theta_0\left(u_j - u_i + \Delta_1;\tau\right)\theta_0\left(u_j-u_i+\Delta_2;\tau\right)\theta_0\left(u_j-u_i -\Delta_1-\Delta_2;\tau\right)}{\theta_0\left(u_i-u_j + \Delta_1;\tau\right)\theta_0\left(u_i-u_j+\Delta_2;\tau\right)\theta_0\left(u_i-u_j-\Delta_1-\Delta_2;\tau\right)}
    \,.
\end{equation}
Here, the variables $\{u_i\}_{i=0}^{N-1}$ parametrize the SU($N$) holonomies provided that the tracelessness condition is imposed:
\begin{equation}\label{eq:SUNconstraint}
    \sum_{i=0}^{N-1} u_i = 0\,.
\end{equation}
The theta function $\theta_0(u;\tau)$ appearing in \eqref{eq:BAEN=4SYM} is defined as 
\begin{equation}
\theta_0 \left( u; \tau\right) = \left( \mathsf z; \mathsf q\right)_\infty \left( \mathsf z^{-1}\mathsf q; \mathsf q\right)_{\infty}\,,\qquad \mathsf z = {\rm e}^{2\pi \ii u}\,,\quad \mathsf q = {\rm e}^{2\pi \ii \tau}\,,
\end{equation}
in terms of the $q$-Pochhammer symbol
\begin{equation}
    \left(\mathsf s;\mathsf q\right)_\infty \equiv \prod_{l=0}^{\infty}\left(1 -\mathsf s\,\mathsf q^l\right)\,,\qquad |\mathsf q|<1\,.
\end{equation}
The main properties of these special functions are collected in appendix \ref{app:specialfunctions}. Using \eqref{eq:ellipticperiodicity}, it is possible to show that the Bethe Ansatz operators $\mathsf Q_i$ are doubly periodic
\begin{equation}
    \mathsf Q_i\left(u;\Delta,\tau\right) = \mathsf Q_i\left(u+k_1 +k_2\tau; \Delta,\tau\right)\,,\qquad k_{1,2}\in\mathbb Z^{N-1}\,,
\end{equation}
meaning that the holonomies $u_i$ are subject to the identifications $u_i\sim u_i + 1\sim u_i + \tau$, hence live on a torus of modular parameter $\tau$, and also are invariant under SL$(2,\mathbb Z)$ modular transformations
\begin{equation}
\label{eq:Qimodularity}
    \mathsf Q_i\left(\frac{u}{c\tau+d}; \frac{\Delta}{c\tau+d}, \frac{a\tau+b}{c\tau+d}\right) = \mathsf Q_i\left( u; \Delta, \tau\right) \,,\qquad  \begin{pmatrix} a & b \\ c & d\end{pmatrix}\in {\rm SL}(2,\mathbb Z)\,.
\end{equation}
While for $c=0$ \eqref{eq:Qimodularity} follows immediately from \eqref{eq:ellipticflip} and \eqref{eq:ellipticinvariance}, to prove this for $c>0$, one first rewrites \eqref{eq:BAEN=4SYM} as
\begin{equation}
\begin{aligned}
    \mathsf Q_i\left(\frac{u}{c\tau+d}; \frac{\Delta}{c\tau+d}, \frac{a\tau+b}{c\tau+d}\right) &= {\rm e}^{6\pi\ii\sum_j\frac{u_i-u_j}{c\tau+d}}\prod_{I=1}^3\prod_{j=0}^{N-1}\prod_{k=0}^{c-1}\frac{\theta_0\left(\frac{z_{ji,I}}{c\tau+d} + \frac{k}{c}\left( a - \frac{1}{(c\tau+d)}\right);-\frac{1}{c\tau+d}\right)}{\theta_0\left(\frac{z_{ij,I}}{c\tau+d}+ \frac{k}{c}\left( a - \frac{1}{(c\tau+d)}\right);-\frac{1}{c\tau+d}\right)}\,,
    \end{aligned}
\end{equation}
using \eqref{eq:ellipticinvariance} and \eqref{eq:ellipticproducts}, and where we defined $z_{ij,I}$ as
$$
z_{ij,1} = u_i-u_j + \Delta_1\,,\qquad z_{ij,2} = u_i-u_j + \Delta_2\,,\qquad z_{ij,3} = u_i-u_j - \Delta_1-\Delta_2\,.
$$
Then, one uses \eqref{eq:ellipticmodularity}, \eqref{eq:ellipticperiodicity} and $ad-bc=1$ to rewrite the above expression as
\begin{equation}
\begin{aligned}
   \mathsf Q_i\left(\frac{u}{c\tau+d}; \frac{\Delta}{c\tau+d}, \frac{a\tau+b}{c\tau+d}\right) &= {\rm e}^{6\pi\ii\left[1-(a-1)(c-1)\right]\sum_j(u_i-u_j)}\prod_{I=1}^3\prod_{j=0}^{N-1}\prod_{k=0}^{c-1}\frac{\theta_0\left(z_{ji,I} + ka\tau;c\tau\right)}{\theta_0\left(z_{ij,I}+ k a \tau;c\tau\right)}
   \\[1mm]
  & ={\rm e}^{6\pi\ii\sum_j(u_i-u_j)}\prod_{I=1}^3\prod_{j=0}^{N-1}\prod_{k'=0}^{c-1}\frac{\theta_0\left(z_{ji,I} + k'\tau;c\tau\right)}{\theta_0\left(z_{ij,I}+ k' \tau;c\tau\right)}\,,
    \end{aligned}
\end{equation}
being $k'= ak - \lfloor ak/c\rfloor c$. Finally, using again \eqref{eq:ellipticproducts}, we conclude the proof of \eqref{eq:Qimodularity}. 

In the BA formula \eqref{eq:BAEindex}, we refer to ${\cal Z}(u; \Delta,\tau)$ as the integrand. This quantity is indeed the integrand appearing in the integral representation of the index \eqref{eq:SCI} (see e.g.~\cite{Rastelli:2016tbz}) from which the BA formula is derived. The integrand is expressed as a ratio of elliptic gamma functions~\cite{Felder_2000}, defined by
\begin{equation}
\label{eq:ellipticgammafunction}
\Gamma\left(u;\tau,\sigma\right) = \prod_{m,n=0}^\infty \frac{1- {\rm e}^{2\pi\ii((m+1)\tau+(n+1)\sigma-u)}}{1-{\rm e}^{2\pi\ii(m\tau+n\sigma+u)}}\,,\qquad \text{Im}\,\tau>0\,\quad\text{Im}\,\sigma>0\,.
\end{equation}
For ${\cal N}=4$ SYM, it takes the form
\begin{equation}\label{eq:integrandN=4SYM}
{\cal Z}(u_i;\Delta,\tau) = \prod_{i\neq j = 0}^{N-1} \frac{\prod_{I=1}^3\Gamma\left( u_i - u_j + \Delta_I; \tau,\tau\right)}{\Gamma\left( u_i - u_j; \tau,\tau\right)}\,.
\end{equation}
The prefactor $\kappa_N$ in \eqref{eq:BAEindex} reads 
\begin{equation}
\label{eq:prefactorN=4SYM}
\kappa_N = \frac{1}{N!}\Biggl(\frac{ \left(\mathsf q; \mathsf q\right)^2_\infty \Gamma\left( \Delta_1; \tau,\tau\right) \Gamma\left( \Delta_2; \tau,\tau\right) }{\Gamma\left( \Delta_1 + \Delta_2; \tau,\tau\right)}\Biggr)^{N-1}\,, \qquad \mathsf q = {\rm e}^{2\pi \ii \tau}\,,
\end{equation}
while finally the Jacobian $H$ is given by
\begin{equation}
\label{eq:JacobianN=4SYM_maintext}
H = {\rm det}\Biggl( \frac{1}{2\pi \ii} \frac{\partial \log \widehat {\mathsf Q}_i}{\partial u_j}\Biggr)\,,\qquad \widehat {\mathsf Q}_i = \frac{\mathsf Q_i}{\mathsf Q_0}\,.
\end{equation}
We observe that, as a consequence of \eqref{eq:Qimodularity}, the Jacobian transforms under an SL$(2,\mathbb Z)$ modular transformation as
\begin{equation}
\label{eq:modularJacobian}
    H\left( \frac{u}{c\tau +d}; \frac{\Delta}{c\tau +d}, \frac{a\tau+b}{c\tau+d}\right) = \left(c\tau+d\right)^{N-1}\,H\left(u;\Delta,\tau\right)\,.
\end{equation}
Further details on $H$ are collected in appendix \ref{app:Jacobian}. 

Unless stated otherwise, we will analyze the BA formula \eqref{eq:BAEindex} taking the chemical potentials within the domain
\begin{equation}\label{eq:convergencedomain}
 {\rm Im}\tau >0\,,\qquad 0 < {\rm Im}\Delta_I < 2{\rm Im}\tau\,.
\end{equation}
Indeed, this corresponds to the domain of convergence of the plethystic representation of the superconformal index, from which its integral representation -- and ultimately the BA formula -- is derived~\cite{Kinney:2005ej,Dolan:2008qi,Benini:2018mlo}.\footnote{The index can be analytically continued outside this domain, although care is generally required to account for possible poles of the integrand crossing the integration contour.}

\subsection{Hong-Liu solutions}\label{sec:HL}

A broad class of inequivalent solutions to the BAEs of ${\cal N}=4$ SYM was found in~\cite{Hong:2018viz} (see also~\cite{Hosseini:2016cyf}). These solutions, which we refer to as Hong-Liu (HL) solutions, are labelled by three integers
\begin{equation}
\{m,n,r\} \,,\qquad n\, m = N\,,\qquad 0 \leq r < n\,,
\end{equation}
and take the form
\begin{equation}\label{eq:HLansatz}
u_j \equiv u_{j_1j_2} = \bar u + \frac{j_1}{m} + \frac{j_2}{n}\left( \tau + \frac{r}{m}\right)\,,
\end{equation}
where $j = j_1 + m \,j_2$, with $j_1 = 0,...,m-1$ and $j_2 = 0,...,n-1$. Here, $\bar u$ is determined by imposing
\begin{equation}
\sum_{j_1 = 0}^{m-1}\sum_{j_2=0}^{n-1} u_{j_1j_2} = 0\,,
\end{equation}
which gives 
\begin{equation}\label{eq:baru}
\bar u = - \frac{m-1}{2m} - \frac{n-1}{2n}\left( \tau+ \frac{r}{m}\right)\,.
\end{equation}
Notice that the range of the integer $r$ can be extended to be $r\in\bZ$; however, values of $r$ that differ by an integer multiple of $n$ lead to the same solution, so the range $0\leq r<n$ covers all the inequivalent cases once.
It was later shown~\cite{Lanir:2019abx,GonzalezLezcano:2019nca,Benini:2020gjh} that the HL ansatz also solves the BAEs for a broader class of toric quiver gauge theories, providing a universal class of contributions to their superconformal indices. 

The holographic interpretation of the HL solutions was investigated in a series of works with increasing precision, including~\cite{Benini:2018ywd,Benini:2020gjh,Aharony:2021zkr,Colombo:2021kbb,Aharony:2024ntg}.\footnote{See also~\cite{Hong:2021bzg} for the analysis of the topologically twisted index.}
Our interest lies in the regimes of parameters where \eqref{eq:BAEindex} exhibits an exponential behaviour of the form $\mathcal I\sim {\rm e}^{{\cal O}(N^2)}$, which may signal the presence of a dual gravitational saddle whose action should reproduce this large-$N$ contribution. In particular, it was shown that the contribution of the HL solutions to \eqref{eq:BAEindex}, evaluated in the large-$n$ regime
\begin{equation}
n \sim {\cal O}(N) \to \infty\,,\qquad m,r :\,{\rm fixed}\,,
\end{equation}
reproduces the on-shell actions of (orbifolded) Euclidean supersymmetric AdS$_5$ black holes, where the integers $m$ and $r$%
\footnote{The fixed value of $r$ may also be negative.}
specify the orbifold identifications (or, equivalently, the choice of contractible cycle at the black hole horizon). We denote the regime of HL solutions characterized by this scaling as
\begin{equation}\label{eq:largeNBH}
\left\{m\,,\,\frac{N}{m}\,,\,r\right\}\,.
\end{equation}
The simplest example is the configuration $\{1,N,0\}$, which dominates the large-$N$ expansion in an appropriate Cardy-like limit $\tau \to 0$ and reproduces the entropy function of the supersymmetric AdS$_5$ black hole with spherical horizon~\cite{Benini:2018ywd}. 

The large-$N$ limit briefly reviewed above is, however, not the only possible scaling of the HL parameters. As we will show below, another regime of physical interest is given by
\begin{equation}
 m \sim {\cal O}(N) \to \infty\,,\qquad n,r :\,{\rm fixed} \,.
\end{equation} 
Unlike the previous case, this regime will not correspond to Euclidean orbifolded black holes. We will argue instead it corresponds to a family of asymptotically AdS$_5\times S^5$ horizonless topological solitons. The HL solutions in this regime of the integer parameters will be denoted as
\begin{equation}\label{eq:largeNTS}
\left\{\frac{N}{n}\,,\,n\,,\,r\right\}\,.
\end{equation}
The simplest example is the configuration $\{N,1,0\}$, which, as we now discuss, is related to $\{1,N,0\}$ by an $\mathsf S$ modular transformation. However, as already shown in \cite{Benini:2018ywd}, within the domain of convergence \eqref{eq:convergencedomain} of the index, the $\{N,1,0\}$ configuration does \emph{not} lead to an ${\rm e}^{\cO(N^2)}$ contribution to the index, and one might naively think that the same is true for all contributions of the form \eqref{eq:largeNTS}. As we will show, this is not the case, and rather the $\{N,1,0\}$ is the only configuration of this type that does not exhibit ${\rm e}^{\cO(N^2)}$ growth within the domain \eqref{eq:convergencedomain}.

\subsubsection{Modular transformations}\label{secis:modular}

The action of a modular transformation on a HL solution is given by
\begin{equation}
    \tau\mapsto \tau' = \frac{a\tau+b}{c\tau+d}\,,\qquad u\mapsto u' = \frac{u}{c\tau+d}\,,\qquad \begin{pmatrix} a & b \\ c & d\end{pmatrix}\in {\rm SL}(2,\mathbb Z)\,,
\end{equation}
with $ad-bc=1$, $c\geq 0$ and ${\rm gcd}(c,d)=1$. 
The corresponding action on the HL integers takes the form
\begin{equation}
\label{eq:genmodtransf}
    \{m,n,r\} \mapsto \{m',n',r'\} = \big\{ \mathfrak h\,,\,nm/\mathfrak h\,, \,\mathtt k\left( ar - bm\right) -\mathtt l na\big\}\,,\qquad \mathfrak h \equiv {\rm gcd}\left(nc,md-rc\right),
\end{equation}
where $r'$ is understood modulo $n'$, and the integers $\mathtt k$ and $\mathtt l$ satisfy the B\'ezout identity%
\footnote{Notice that $\mathtt k,\mathtt l$ are not univocally defined, but any choice of $\mathtt k,\mathtt l$ that satisfies this equation leads to the same $\{m',n',r'\}$.}
\begin{equation}\label{eq:modtransfgcd0}
    \mathtt k(md-rc) + \mathtt l nc = \mathfrak h\,.
\end{equation}
The generators $\mathsf T$ and $\mathsf S$ are recovered by taking
\begin{equation}\label{eq:SandT}
\mathsf T = \begin{pmatrix}
    1 & 1 \\ 0 &1
\end{pmatrix}\,:\,\{m,n,r\} \mapsto \{ m,n, r - m\} \,,\qquad \mathsf S = \begin{pmatrix}
    0 & -1 \\ 1 & 0
\end{pmatrix} \,:\,\{m,n,r\} \mapsto \Bigl\{ \mathfrak h', \frac{mn}{\mathfrak h'},m \mathtt k\Bigr\}\,,
\end{equation}
where $\mathfrak{h}' = {\rm gcd}(n,r)$, and $\mathtt k$ and $\mathtt l$ now satisfy $r\mathtt k - n \mathtt l = -\mathfrak h'$.\footnote{Our parametrization is consistent with the published version of~\cite{Benini:2018ywd}, as Eq.~(3.26) of the earlier arXiv version contains a more restrictive parametrization of the transformed integer $r$ for the $\mathsf S$ transformation.} 
We now derive Eq.~\eqref{eq:genmodtransf}. A straightforward manipulation gives
\begin{equation}\label{eq:modtransf1}
    u'_{i_1i_2} = \frac{u_{i_1i_2}}{c\tau+d} = \bar u' + \frac{an i_1 + (ar - bm) i_2}{N} + \frac{(dm-cr)i_2 - cn i_1}{N}\tau'\,,
\end{equation}
where we used $\tau/(c\tau+d) = d\tau'-b$ and $1/(c\tau+d) = a-c\tau'$. 
We wish to compare this expression with the canonical parametrization of the HL solution, 
\begin{equation}\label{eq:modtransf2}
    u'_{i'_1i'_2} = \bar u' + \frac{n'i_1' + r'i_2'}{N} + \frac{i_2'}{n'}\tau'\,.
\end{equation}
Since the coefficient of $\tau'$ in \eqref{eq:modtransf1} is an integer multiple of $\mathfrak h/N$, we can identify
\begin{equation}
    n' = \frac{N}{\mathfrak h}\,,\qquad m' = \mathfrak h\,,
\end{equation}
and then introduce the change of indices
\begin{equation}
    i_2' = - \frac{nc}{\mathfrak h}i_1 + \frac{dm-cr}{\mathfrak h}i_2\,,\qquad i_1' = \mathtt k i_1 + \mathtt l i_2\,.
\end{equation}
This is an invertible transformation provided \eqref{eq:modtransfgcd0} is satisfied, with inverse given by
\begin{equation}
    i_1 = \frac{dm-cr}{\mathfrak h}i_1' - \mathtt l i_2'\,,\qquad i_2 = \frac{cn}{\mathfrak h}i_1' + \mathtt k i_2'\,.
\end{equation}
Substituting these expressions into \eqref{eq:modtransf1}, we obtain
\begin{equation}
    u'_{i_1'i_2'}=\bar u' + \frac{i_1'}{m'} + \frac{\mathtt k(ar-bm) - \mathtt l an}{N}i_2' + \frac{i_2'}{n'}\tau'\,.
\end{equation}
Comparison with \eqref{eq:modtransf2} finally gives $r' =\mathtt k(ar-bm) - \mathtt l an$ (which is understood modulo $n'$).\footnote{The ranges of $i_1'$ and $i_2'$ can finally be brought to their canonical ranges using the torus identifications of the HL solutions.}

A modular transformation, therefore, generically maps an HL solution into an inequivalent one. Indeed, solutions related by such transformations need not give the same contribution to the index, since the functions appearing in the BA formula \eqref{eq:BAEindex} are not generally modular invariant. 
As a simple example, the $\mathsf S$ transformation exchanges the two configurations mentioned above,
\begin{equation}\label{eq:S1N0}
\mathsf S\,:\,\{N,1,0\} \mapsto \{1,N,0\}\,,\qquad \mathsf S\,:\,\{1,N,0\} \mapsto \{N,1,0\}\,.
\end{equation} 
More generally, we can investigate how modular transformations relate the two parametrizations \eqref{eq:largeNTS} and \eqref{eq:largeNBH}. Consider a HL solution of the form $\{N/n,n,r\}$, with $n$, $r$ independent of $N$. Under a modular transformation independent of $N$ (with $c\ne0$ so that it is not simply a power of the generator $\mathsf T$) the transformed integers satisfy
\begin{equation}
    m' = {\rm gcd}\left( cn, dN/n- cr\right) = {\cal O}(N^0) \,,\qquad n' = N/{\rm gcd}\left( cn, dN/n- cr\right)= {\cal O}(N)\,.
\end{equation}
Thus, any such transformation exchanges the large-$m$ and large-$n$ regimes. However, the transformed integer $r'$ may still be of order $N$, whereas the regime \eqref{eq:largeNBH} also requires $r'$ to remain fixed. To determine when this additional requirement can be satisfied, let us observe that \eqref{eq:modtransfgcd0}, combined with \eqref{eq:genmodtransf} and $ad-bc=1$, implies
\begin{equation}
    \mathtt k = \frac{cr' + a\mathfrak h}{m}\mod \frac{nc}{\mathfrak h}\,.
\end{equation}
Then, the solution to the identity \eqref{eq:modtransfgcd0} compatible with the large-$m$ limit is $\mathtt k =0$, $\mathtt l=1$ (modulo redefinitions of $\mathtt k, \mathtt l$), which only exists when $\fkh=nc$, and it gives
\begin{equation}
    r' = -an = {\cal O}(N^0)\,.
\end{equation}
This is also equivalent to
\begin{equation}
    m' = nc\,,\qquad \frac{md-rc}{nc}\in\mathbb Z\,,
\end{equation}
which, since ${\rm gcd}(c,d)=1$, can be rewritten as
\begin{equation}
    \frac{m}{c}\in \mathbb Z\,,\qquad r = d\,\frac{m}{c} \mod n\,.
\end{equation}

One therefore finds an $N$-independent modular transformation with $c>0$ mapping an HL solution of the form \eqref{eq:largeNTS} into a family of the type \eqref{eq:largeNBH}:
\begin{equation}
   \Bigl\{\frac{N}{n}\,,n\,,\,r \Bigr\} \longmapsto \Bigl\{nc\,,\,\frac{N}{nc},\,-an \Bigr\}\,,
\end{equation}
with $r= d N/nc\mod n$, and $N/nc\in\mathbb Z$. 

\subsubsection{Multiplicity and reduced BAEs}

Given a $\{m,n,r\}$ holonomy of the form \eqref{eq:HLansatz}, one can easily check that also
\begin{equation}\label{eq:largerHL}
    u'_{j_1j_2} = u_{j_1j_2} + \left( \delta_{j_1,0}\delta_{j_2,0} - N^{-1}\right) \left( s_0 + t_0 \tau\right)\,,
\end{equation}
with $s_0,t_0 = 0,...,N-1$, solves the BAEs \eqref{eq:BAEs} and the tracelessness condition \eqref{eq:SUNconstraint}. Although there are $N^2$ possible choices of integers $s_0$ and $t_0$ parametrizing this shift, there are only $N$ inequivalent choices up to Weyl permutations and torus identifications. As shown in~\cite{Benini:2021ano}, the contribution of the larger family \eqref{eq:largerHL} to the integrand \eqref{eq:integrandN=4SYM} appearing in \eqref{eq:BAEindex} reads
\begin{equation}
   \frac{{\cal Z}\left(u';\Delta,\tau\right)}{{\cal Z}\left(u;\Delta,\tau\right)} = \left[ \left(-1\right)^{N-1}\mathsf Q_0(u;\Delta,\tau)\right]^{-t_0}\,,
\end{equation}
while the Jacobian \eqref{eq:JacobianN=4SYM_maintext} is unchanged, $H(u';\Delta,\tau)=H(u;\Delta,\tau)$.
The sum over $t_0$, then, vanishes unless the stronger condition
\begin{equation}
    \mathsf Q_i = \left(-1\right)^{N-1}\,,\qquad i = 0,...,N-1\,,
\end{equation}
is satisfied. These are the so-called reduced BAEs. The HL solutions \eqref{eq:HLansatz}-\eqref{eq:largerHL} indeed satisfy this stronger set of equations~\cite{Benini:2021ano,Aharony:2021zkr}.


\subsection{Large-$N$ limits}
\label{sec:largeNTS}

The contribution of a given HL solution to the BA formula is~\cite{Benini:2018ywd,Aharony:2021zkr}
\begin{equation}\label{eq:HLN=4SYM}
{\cal I}_{\{m,n,r\}} = (N\times N!)\, \kappa_N \,{\cal Z}(u; \Delta,\tau) H(u; \Delta,\tau)^{-1}\,,
\end{equation} 
where the factor $N\times N!$ takes into account the multiplicity of the $\{m,n,r\}$ solution.\footnote{While the factor of $N$ follows from our discussion around \eqref{eq:largerHL}, the $N!$ is due to the action of the Weyl group that permutes the $N$ holonomies.} 
In this section, we evaluate the large-$N$ limit of this expression. We first consider the scaling regime \eqref{eq:largeNBH}, deriving the final result through a slightly different approach from that used in previous literature, and extending the computation of the subleading terms in the $1/N$ perturbative expansion beyond the case $m=1$ considered in~\cite{Aharony:2021zkr,Mamroud:2022msu}.

We then consider the novel scaling regime specified by \eqref{eq:largeNTS}, keeping track of subleading terms in the large-$N$ expansion (up to the exponentially suppressed corrections). 

\subsubsection{Large-$n$ limit}
\label{sec:orbifoldblackholesN=4}

The starting point is the expression \eqref{eq:HLN=4SYM}
\begin{equation}
\log {\cal I}_{\{m,n,r\}} = \sum_{I=1}^3 \gamma_I - \gamma_0 + \log N + \left(N-1\right)\log \Bigl[\left(\mathsf q;\mathsf q\right)_\infty^2 \prod_{I=1}^3\Gamma\left(\Delta_I;\tau,\tau\right) \Bigr]  - \log H \,,
\end{equation}
where $\gamma_I$ and $\gamma_0$ denote the contributions to the logarithm of the integrand \eqref{eq:integrandN=4SYM} from chiral and vector multiplets, respectively. 

Let us first consider the chiral multiplet contribution, encoded in the building block
\begin{equation}\label{eq:buildingblock}
\gamma_I= \sum_{i\neq j=0}^{N-1} \log\Gamma\left( u_{i}-u_j + \Delta_I;\tau,\tau\right)\,.
\end{equation}
Using the properties of the elliptic gamma function \eqref{eq:gamma_sym}, \eqref{eq:gamma_shift} and \eqref{eq:gamma_prod}, this can be rewritten as
\begin{equation}
\label{eq:buildingblockIproduct}
\begin{aligned}
\gamma_I &= \sum_{i,j}^{N-1} \log \Gamma\left( u_i - u_j + \Delta_I; \tau,\tau\right)  - N \log \Gamma\left( \Delta_I; \tau,\tau\right)
\\[1mm]
&= \log \prod_{j_1 =0}^{m-1} \prod_{j_2 =0}^{n-1} \Gamma\left(-j_1 - \frac{j_2}{n} \left(m\tau+r\right) + m\Delta_I ; m\tau + r, \frac{m \tau+r}{n}\right) - N \log \Gamma\left( \Delta_I; \tau,\tau\right)
\\[1mm]
&=m \log  \Gamma\left( m \Delta_I + \left(1-n\right)\frac{m\tau +r}{n}; \frac{m\tau +r}{n}, \frac{m\tau +r}{n}\right) - N \log \Gamma\left( \Delta_I; \tau,\tau\right) \,.
\end{aligned}
\end{equation}
Introducing the refined potential
\begin{equation}
\check \tau = \frac{m\tau +r}{n}\,,
\end{equation}
we obtain
\begin{equation}
\gamma_I = m \log \Gamma \Bigl( m\left(\Delta_I - \tau\right) + \check \tau ; \check \tau,\check \tau\Bigr) -N\log \Gamma\left(\Delta_I; \tau,\tau\right)\,.
\end{equation}
We have thus reformulated the large-$N$ limit as a limit in which $\check\tau \to 0$. To estimate the elliptic gamma functions in this limit, we use standard asymptotic expressions available in the mathematical literature~\cite{rains2009limits}, which we review in appendix~\ref{app:rains}. To this end, we introduce the discontinuous functions
\begin{equation}\label{eq:discfuncchempot}
\left[ \Delta\right]_\tau \equiv \Biggl( z\,\Big|\,z = \Delta \,\,\,{\rm mod} \,1\,,\,\,{\rm Im} \Bigl( - \frac{1}{\tau}\Bigr) > {\rm Im} \Bigl( \frac{z}{\tau}\Bigr) > 0\Biggr)\,,
\end{equation}
defined for ${\rm Im} \left( \Delta/\tau\right) \notin {\rm Im} \left( -1/\tau\right) \mathbb Z$. The properties of such functions are also reviewed in appendix~\ref{app:rains}. Using \eqref{eq:RAINS} and \eqref{eq:prop_discfunction}, we obtain
\begin{equation}
    \gamma_I = -\frac{\ii\pi N^2}{3m\wt\tau^2}B_3\left( \left[m\Delta_I\right]_{\wt\tau} - \wt\tau +1 \right) + \frac{\ii\pi m}{6}B_1\left(\left[m\Delta_I\right]_{\wt\tau}-\wt\tau+1\right) - N\log \Gamma\left(\Delta_I;\tau,\tau\right)\,,
\end{equation}
where we are neglecting exponentially suppressed terms and where we have defined
\begin{equation}
\label{wt_tau_def}
\widetilde\tau \equiv m\tau +r = n\check\tau\,.
\end{equation}
Recalling the definition of the Bernoulli polynomials \eqref{eq:standardBernoulli}, the above expression reduces to
\begin{equation}\label{eq:buildingblockIBH}
\begin{aligned}
\gamma_I &= - \frac{\ii \pi N^2}{3m}\frac{\left( \left[m\Delta_I\right]_{\widetilde\tau} - \widetilde\tau\right) \left( \left[ m\Delta_I\right]_{\widetilde\tau} - \widetilde\tau + \frac{1}{2}\right) \left( \left[m \Delta_I\right]_{\widetilde\tau} - \widetilde\tau +1\right)}{\widetilde\tau^2} + \frac{\ii\pi m}{6}\left( \left[m\Delta_I\right]_{\wt\tau} - \wt\tau +\frac12\right) 
\\[1mm]
&\quad - N\log \Gamma\left(\Delta_I;\tau,\tau\right)\,.
\end{aligned}
\end{equation}

The asymptotic expansion of \eqref{eq:integrandN=4SYM} thus depends on the variables $\left[m\Delta_I\right]_{\widetilde\tau}$ and $\widetilde\tau$. Recalling that the chemical potentials satisfy the constraint \eqref{eq:constraintN=4SYM}, 
we find, using \eqref{eq:prop_discfunction},\footnote{\label{ft:decomposition} To show this, one first rewrites \eqref{eq:constraintN=4SYM}, using \eqref{eq:prop_discfunction}, as $\left[m\Delta_3\right]_{\wt\tau} = 2\wt\tau -1 -\left[ m(\Delta_1 + \Delta_2)\right]_{\wt\tau}$.
Then, introducing the real numbers $\chi_I$ and $\upsilon_I$ such that the chemical potentials can be decomposed as 
$$\Delta_I = \chi_I + \tau\,\upsilon_I \,, \qquad \upsilon_I = \frac{{\rm Im}\Delta_I}{{\rm Im}\tau}\,,\qquad \chi_I = \frac{{\rm Im}\tau\,{\rm Re}\Delta_I - {\rm Re}\tau \,{\rm Im}\Delta_I}{{\rm Im}\tau}\,,$$
we also find
$$
\left[ m(\Delta_1 + \Delta_2) \right]_{\wt\tau} = \left[m\Delta_1\right]_{\wt\tau} + \left[m\Delta_2\right]_{\wt\tau} - \lfloor \{m\chi_1-r\upsilon_1\} + \{m\chi_2-r\upsilon_2\}\rfloor +1\,,
$$
from which follows that $\delta$ corresponds to $\delta = 1 - \lfloor \{ m\chi_1 -r\upsilon_1\} + \{ m\chi_2 - r\upsilon_2\} \rfloor \in \{0,1\}$.}
\begin{equation}\label{eq:constraint02}
2\widetilde \tau - \sum_{I=1}^3 \left[ m\Delta_I\right]_{\widetilde\tau} = 1 + \delta\,,\qquad \delta \in \{0,1\}\,.
\end{equation}
We will restrict our analysis to $\delta = 0$ for simplicity.\footnote{The case $\delta = 1$ works similarly, if  the discontinuous functions $\left[\Delta_I\right]_\tau'\equiv \left[\Delta_I\right]_\tau +1$ are introduced, which satisfy the constraint $2\wt\tau-\sum_{I=1}^3\left[\Delta_I\right]_{\wt\tau}' =-1$~\cite{Benini:2018ywd,Aharony:2021zkr}.
}

We may parametrize $\left[ m\Delta_I\right]_{\widetilde\tau}$ by introducing three integers $s^I$, defined by
\begin{equation}
\label{s_I_def_black_hole}
\begin{aligned}
s_I &\equiv m\Delta_I - \left[m\Delta_I\right]_{\widetilde\tau}
\\[1mm]
&= 1 + \Biggl\lfloor m \frac{{\rm Im}\tau\,{\rm Re}\Delta_I - {\rm Re}\tau \,{\rm Im}\Delta_I}{{\rm Im}\tau} - r \frac{{\rm Im}\Delta_I}{{\rm Im}\tau}\Biggr\rfloor\,,
\end{aligned}
\end{equation}
where to reach the second line we used \eqref{eq:prop_discfunction2} and the decomposition introduced in footnote~\ref{ft:decomposition}. 
Using this parametrization, we obtain that the chemical potentials and integers appearing in the asymptotic expansion of the gamma functions satisfy the following constraints
\begin{equation}
\label{eq:constraintBHfromFT}
\begin{aligned}
2\tau - \sum_{I=1}^3 \Delta_I =-n_0\,,\qquad 2r +\sum_{I=1}^3 s_I =1 + \delta+m\,n_0\,.
\end{aligned}
\end{equation}

The vector multiplet contribution, given by
\begin{equation}\label{eq:buildingblock0}
\gamma_0 = \sum_{i\neq j=0}^{N-1} \log \Gamma\left( u_{i}-u_j ; \tau,\tau\right)\,,
\end{equation}
requires a separate treatment, as discussed in~\cite{Aharony:2021zkr}. 
We simply quote here their final result (Eq.~(3.25) of~\cite{Aharony:2021zkr}):  
\begin{equation}\label{eq:buildingblock0BH}
\gamma_0 = \frac{\ii\pi N^2}{3m}\frac{\widetilde \tau\left( \widetilde \tau -\frac12\right) \left( \widetilde\tau -1\right)}{\widetilde\tau^2}- \frac{\ii\pi m}{6}\wt\tau + N \log \frac{\wt\tau}{N} + 2N \log \left(\mathsf q;\mathsf q\right)_\infty \,,
\end{equation}
valid up to exponentially suppressed terms.\footnote{We are also using that $N\log\left({\rm e}^{-2\pi \ii n/\wt\tau};{\rm e}^{-2\pi \ii n/\wt\tau}\right)_\infty = {\cal O}(N{\rm e}^{-CN})$, for some $C>0$, as explained in section 3.2 of~\cite{Aharony:2021zkr}.} Finally, the computation of the Jacobian is discussed in appendix \ref{app:Jacobian2}, employing its modular properties \eqref{eq:modularJacobian} under the transformations discussed in section \ref{secis:modular}. The final result is then given in \eqref{eq:Jacobianlargen}.

Putting everything together, the contribution of the $\{m,N/m,r\}$ HL solutions to the superconformal index reads (up to terms that are exponentially suppressed in $N$)
\begin{equation}
\label{eq:orbifoldblackholesN=4}
\begin{aligned}
\log {\cal I}_{\{m,N/m,r\}} &= - \frac{\ii\pi N^2}{m}\frac{\left[ m\Delta_1\right]_{\widetilde\tau}\left[ m\Delta_2\right]_{\widetilde\tau}\left[ m\Delta_3\right]_{\widetilde\tau}}{\widetilde\tau^2} +\frac{\ii\pi m}{12} + \log N - \log \left[{\rm gcd}(m,r)^2\,\wt\tau\right]
\\[1mm]
&\quad - \log \left[\left(\mathsf q;\mathsf q\right)_\infty^2\prod_{I=1}^3\Gamma\left(\Delta_I;\tau,\tau\right) \right] + 2\log \Biggl[\frac{\left(\hat {\mathsf q};\hat{\mathsf q}\right)_\infty}{\prod_{I=1}^3\left(\hat{\mathbf Y}_I; \hat {\mathbf Y}_I\right)_\infty} \Biggr]\,,
\end{aligned}
\end{equation}
where we also set $\delta =0$, and we refer to appendix \ref{app:Jacobian2} for the definition of the functions $\hat{\mathsf q}$ \eqref{eq:appmap2} and $\hat {\mathbf Y}_I$ \eqref{eq:hatYI}. This result is valid under the coprimality condition ${\rm gcd}(s_I,m,r)=1$. In previous literature the subleading $o(N^2)$ orders in the above result had been computed only for $m=1$ \cite{Aharony:2021zkr,Mamroud:2022msu}. When ${\rm gcd}(s_I,m,r)\ne1$ for some $I$, the computation of the subleading terms coming from the Jacobian $H$ that we spell out in appendix \ref{app:Jacobian2} does not apply. Nonetheless, the leading $\cO(N^2)$ term in the above formula is reliable for all finite $m,r$ and values of the chemical potentials.


\subsubsection{Large-$m$ limit}
\label{sec:large-m}

Let us now return to the regime specified by \eqref{eq:largeNTS}. 
To determine the asymptotic expansion of the building blocks $\gamma_I$ contributing to the integrand \eqref{eq:integrandN=4SYM}, we follow the same steps outlined above, leading to \eqref{eq:buildingblockIproduct}. To evaluate this expression in the regime of interest, we need to use Eq.~\eqref{eq:Gamma_buildingblockfinal}, with $z = \Delta + \left( 1-n\right) (\tau/n)$, $\omega = \tau/n$ and $c= d = r/n$. It follows that the result depends on the combination\footnote{Here, we also assume that $\frac{{\rm Im}z}{{\rm Im}\omega}\notin \mathbb Z$. This is equivalent to requiring
$$
n \frac{{\rm Im}\Delta}{{\rm Im}\tau} \notin \mathbb Z \,.
$$
}
\begin{equation}
\Bigl\lfloor\frac{{\rm Im}z}{{\rm Im}\omega}\Bigr\rfloor =  \Bigl\lfloor n\,\frac{{\rm Im}\Delta}{{\rm Im}\tau}\Bigr\rfloor + \left( 1-n\right)\,.
\end{equation}
For each $\Delta_{1,2,3}$, this combination defines an associated integer
\begin{equation}\label{eq:pdelta}
p_I \equiv  \Bigl\lfloor n\,\frac{{\rm Im}\Delta_I}{{\rm Im}\tau}\Bigr\rfloor -n +1\,.
\end{equation}
Since the chemical potentials are assumed to lie in the domain specified by \eqref{eq:convergencedomain}, these integers can only take finitely many values, within the range
\begin{equation}
1-n \leq p_I \leq n\,.
\end{equation}
Moreover, Eq.~\eqref{eq:constraintN=4SYM} implies a linear constraint on the integers $p_I$. To derive this, we first observe that 
\begin{equation}
\sum_{I=1}^3\frac{{\rm Im}\Delta_I}{{\rm Im}\tau} = 2\,,
\end{equation}
which also implies\footnote{The case in which $\sum_{I=1}^3 \Bigl\{ n\frac{{\rm Im}\Delta_I}{{\rm Im}\tau}\Bigr\} =0$ is excluded because none of the ratios $n\frac{{\rm Im}\Delta_I}{{\rm Im}\tau}$ is assumed to be an integer.} 
\begin{equation}
\sum_{I=1}^3\Bigl\lfloor n\frac{{\rm Im}\Delta_I}{{\rm Im}\tau}\Bigr\rfloor = \begin{cases} 2n -1\,, & \sum_{I=1}^3 \Bigl\{ n\frac{{\rm Im}\Delta_I}{{\rm Im}\tau}\Bigr\} =1\,,
\\[2mm]
2n-2\,, & \sum_{I=1}^3 \Bigl\{ n\frac{{\rm Im}\Delta_I}{{\rm Im}\tau}\Bigr\} =2\,.
\end{cases}
\end{equation}
The integers $p_I$ therefore satisfy the constraint
\begin{equation}\label{eq:intconstraintN=4SYM}
\sum_{I=1}^3 p_I  =- n+\frac{\epsilon +3 }{2}\,, \qquad \epsilon = \pm 1\,.
\end{equation}

We are now ready to obtain the asymptotic expression for $\gamma_I$, up to $2\pi \ii \mathbb Z$, and up to exponentially suppressed terms, using Eq.~\eqref{eq:Gamma_buildingblockfinal}:
\begin{equation}
\label{eq:gammaIfinal}
\begin{aligned}
\gamma_I &= 2\pi \ii \left( \frac{N}{n}\right)^2 \frac{p_I\left( p_I-1\right)}{2}\Biggl[-\Delta_I + \frac{3n+2p_I-1}{3n}\tau \Biggr] 
\\[1mm]
&\quad + \ii \pi \frac{N}{n}\frac{p_I\left( p_I -1\right)}{2} + 2\pi \ii\,r\,\frac{N}{n}\frac{p_I\left( p_I -1\right) \left( 2p_I -1\right)}{6n} 
\\[1mm]
&\quad -N\log \Gamma\left( \Delta_I; \tau,\tau\right)\,.
\end{aligned}
\end{equation}
Only the first line, which is linear in the chemical potentials $\Delta_I$ and $\tau$, contributes at order ${\cal O}(N^2)$. The dependence on $r$ enters only at subleading order, while the leading-order expression depends on the integers $p_I$ and $n$. Moreover, the first line vanishes for $p_I \in \{0,1\}$, corresponding to chemical potentials lying in the strip
\begin{equation}
\label{eq:vanishingstrip}
\left( n-1\right) {\rm Im}\tau < n \,{\rm Im} \Delta_I < \left( n+1\right) {\rm Im}\tau\,,
\end{equation}
The vector multiplet contribution requires a careful treatment. We follow the analysis in appendix B.2 of~\cite{Aharony:2021zkr}. First, using \eqref{eq:gamma_reflection} and \eqref{eq:gamma_period}, we express $\gamma_0$ as 
\begin{equation}
\label{eq:gamma01}
\begin{aligned}
\gamma_0 &= \sum_{i\neq j=0}^{N-1} \log \Gamma\left( u_{i}-u_j ; \tau,\tau\right)= -\sum_{i\neq j=0}^{N-1} \log\theta_0\left(u_{i}-u_j;\tau\right)
\\[1mm]
&= -\sum_{i_1,j_1=0}^{m-1}\sum_{i_2\neq j_2}^{n-1} \log \theta_0\left( u_{i_1i_2}-u_{j_1j_2}; \tau\right) - n \sum_{i_1 \neq j_1}^{m-1} \log\theta_0\left( \frac{i_1-j_1}{m}; \tau\right)\,.
\end{aligned}
\end{equation}
The last sum in the second line evaluates to (see Eq.~(B.18) of~\cite{Aharony:2021zkr})
\begin{equation}
n \sum_{i_1 \neq j_1}^{m-1} \log\theta_0\left( \frac{i_1-j_1}{m}; \tau\right) = N \log \Biggl[m\frac{\left(\mathsf q^m; \mathsf q^m\right)^2_\infty}{\left( \mathsf q;\mathsf q\right)^2_\infty} \Biggr]\,.
\end{equation}
This expression can be further simplified in the large-$m$ limit of interest to us. Indeed, using the definition of the $q$-Pochhammer symbol, we may write
\begin{equation}
    \log \left(\mathsf q^m;\mathsf q^m\right)_\infty = \sum_{l=1}^\infty \log \left( 1- \mathsf q^{lm}\right) = - \sum_{l=1}^\infty \sum_{k=1}^\infty \frac{\mathsf q^{lkm}}{k}\,.
\end{equation}
Since ${\rm Im}\tau >0$ and, consequently, $|\mathsf q^m| = {\rm e}^{-2\pi m{\rm Im}\tau}\to 0$ in the large-$m$ limit, we conclude that 
\begin{equation}
    \log \left(\mathsf q^m;\mathsf q^m\right)_\infty = {\cal O}\left( {\rm e}^{-2\pi m{\rm Im}\tau}\right)\,.
\end{equation}
The first sum in the second line of \eqref{eq:gamma01} can be manipulated using \eqref{eq:ellipticflip}, \eqref{eq:ellipticperiodicity}, \eqref{eq:ellipticinvariance} and \eqref{eq:ellipticproducts}, giving
\begin{equation}
\begin{aligned}
\sum_{i_1,j_1=0}^{m-1}\sum_{i_2\neq j_2}^{n-1} \log \theta_0\left( u_{i_1i_2} - u_{j_1j_2}; \tau\right) &=m \sum_{i_2\neq j_2}^{n-1} \log \theta_0\left( \left( i_2-j_2\right) \frac{\widetilde\tau}{n}; \widetilde \tau\right)
\\[1mm]
&= m\sum_{i_2>j_2} \log \Biggl[- {\rm e}^{-2\pi \ii \left( i_2-j_2\right) \frac{\widetilde\tau}{n}}\theta_0\left( \left(i_2-j_2\right)\frac{\widetilde\tau}{n}; \widetilde\tau\right)^2\Biggr]\,,
\end{aligned}
\end{equation}
where we introduced $\widetilde\tau = m\tau +r$. Using the product representation of the elliptic theta function \eqref{eq:elliptictheta}, 
\begin{equation}
\theta_0\left( k\frac{\widetilde\tau}{n}; \widetilde\tau\right) = \left( 1-{\rm e}^{2\pi \ii k\frac{\widetilde\tau}{n}}\right) \prod_{l>0} \left( 1- {\rm e}^{2\pi \ii \left( l \widetilde\tau + k \frac{\widetilde\tau}{n}\right)}\right)\left( 1- {\rm e}^{2\pi \ii \left( l\widetilde\tau - k\frac{\widetilde\tau}{n}\right)}\right)\,,
\end{equation}
we find that, for $0<k<n$ and ${\rm Im}\tau>0$, $\theta_0\left( k(\widetilde\tau/n); \widetilde\tau\right) \to 1$ as $m\to \infty$, up to exponentially suppressed terms. Neglecting these terms, we thus obtain, modulo $2\pi\ii$,
\begin{equation}
\begin{aligned}
\sum_{i_1,j_1=0}^{m-1}\sum_{i_2\neq j_2}^{n-1} \log \theta_0\left( u_{i_1i_2} - u_{j_1j_2}; \tau\right) &= m \sum_{i_2>j_2} \left( \ii \pi - 2\ii\pi \left( i_2-j_2\right) \frac{\widetilde\tau}{n}\right)
\\[1mm]
&= -2\pi \ii \left(\frac{N}{n}\right)^2 \frac{\left( n^2-1\right)}{6}\tau  - 2\pi \ii \frac{N}{n} \frac{n^2-1}{6}\,r+ \ii\pi N \frac{\left( n-1\right)}{2}\,.
\end{aligned}
\end{equation}
We therefore conclude that the vector multiplet contribution takes the form
\begin{equation}\label{eq:gamma0final}
\gamma_0 = 2\pi \ii \left(\frac{N}{n}\right)^2 \frac{\left( n^2-1\right)}{6}\tau  + 2\pi \ii \frac{N}{n} \frac{n^2-1}{6}\,r- \ii\pi N \frac{\left( n-1\right)}{2} -N \log \Biggl[\frac{m}{\left( \mathsf q;\mathsf q\right)^{2}_\infty} \Biggr]\mod 2\pi\ii\,,
\end{equation}
up to exponentially suppressed terms. 

Finally, the Jacobian $H$ can be found to be
\begin{equation}\label{eq:Jacobianfinal}
\log H = N\log m + 3\log n + \left( N-1\right) \log \epsilon + 2\sum_{I=1}^3 \log \left( \mathbf Y_I^n; \mathbf Y_I^n\right)_\infty - 2\log \left( \mathsf q; \mathsf q\right)_\infty \,,
\end{equation}
up to exponentially suppressed terms, where $\mathbf Y_I$, defined in \eqref{eq:YI}, is
\begin{equation}
    \mathbf Y_I = {\rm exp}\Bigl[2\pi \ii \epsilon\left(\Delta_I - \frac{2n+2p_I -1-\epsilon}{2}\frac{\tau}{n} \right) \Bigr]\,.
\end{equation}
The derivation of Eq.~\eqref{eq:Jacobianfinal} is given in appendix \ref{app:Jacobian}. As explained there, this result was obtained under the simplifying condition \eqref{eq:gcdcond}, which we repeat here for convenience:
\begin{equation}\label{eq:gcdcond0}
    {\rm gcd} \left(c_I,n\right) =1\,,\qquad c_I =  \frac{1+\epsilon}{2}-\epsilon p_I\,,
\end{equation}
with $I=1,2,3$. 
We stress that this restriction is not needed for the existence of the HL solutions in the regime \eqref{eq:largeNTS}, rather it is merely a technical assumption that simplifies the present derivation of \eqref{eq:Jacobianfinal}.\footnote{As we will see in section \ref{sec:holographicmatch}, this condition has a very simple gravitational interpretation as a smoothness condition for the type IIB uplifts of the dual gravitational configurations.} Extending the analysis of appendix \ref{app:Jacobian} to configurations for which the condition \eqref{eq:gcdcond0} does not hold would, therefore, be a valuable generalization of the present discussion. 

Combining Eqs. \eqref{eq:HLN=4SYM}, \eqref{eq:prefactorN=4SYM}, \eqref{eq:gammaIfinal}, \eqref{eq:gamma0final} and \eqref{eq:Jacobianfinal}, we obtain that the asymptotic expression for the contribution of HL solutions in the regime specified by \eqref{eq:largeNTS} -- subject to the condition \eqref{eq:gcdcond0}: 
\begin{equation}
\label{eq:logIfinal}
\begin{aligned}
&\log {\cal I}_{\{N/n,n,r\}} = 
\\[1mm]
&= 2\pi \ii \left( \frac Nn\right)^2 \Biggl[ - \sum_{I=1}^3\frac{p_I\left( p_I-1\right)}{2}\Delta_I + \Biggl(\frac{1-n^2}{6}+ \sum_{I=1}^3p_I \left(p_I-1\right) \frac{3n + 2p_I -1}{6n} \Biggr) \tau\Biggr]
\\[1mm]
& + \frac{\ii \pi}{2}\frac{N}{n}\left( n\left(n-1\right) + \sum_{I=1}^3 p_I\left(p_I -1\right) \right) + \frac{\ii\pi}{3} \frac{N}{n}\,r\left( 1-n^2 + \frac{\sum_{I=1}^3 p_I\left( p_I -1\right) \left( 2p_I -1\right)}{n}\right)
\\[1mm]
& + \log N -3 \log n + \left(1-N\right) \log \epsilon - \sum_{I=1}^3 \log \Gamma\left( \Delta_I; \tau,\tau\right) -2 \log \prod_{I=1}^3\left( \mathbf Y_I^n; \mathbf Y_I^n\right)_\infty\,.
\end{aligned}
\end{equation}
This expression holds modulo $2\pi \ii$ and up to exponentially suppressed terms in the large-$m$ expansion. When \eqref{eq:gcdcond0} is not satisfied, the derivation of the Jacobian $H$ in appendix \ref{app:Jacobian} does not apply, but the above formula is still reliable at the $\cO(N^2)$ leading order. Below, we discuss its main features.

\paragraph{The non-trivial ${\cal O}(N^2)$ phase.} 

Eq.~\eqref{eq:logIfinal} contains a non-trivial phase term
\begin{equation}
\Psi\equiv \frac{\ii \pi}{2}\frac{N}{n}\left( n\left(n-1\right) + \sum_{I=1}^3 p_I\left(p_I -1\right) + n\left(\epsilon-1\right)\right) \in \mathbb \ii \pi \mathbb Z \,,
\end{equation}
where we used $\log \epsilon = \frac{\ii\pi}{2}\left( 1-\epsilon\right)$ (since $\epsilon^2 =1$) and
\begin{equation}
n\left(n-1\right) + \sum_{I=1}^3 p_I\left(p_I -1\right) + n\left(\epsilon-1\right) \in 2\mathbb Z\,,\qquad \frac{N}{n}\in \mathbb Z\,.
\end{equation}
Moreover, since
\begin{equation}
\left( \frac{N}{n}\right)^2 = \frac Nn\,\,\,{\rm mod}\,\,2\,,
\end{equation}
we may also express $\Psi$ as
\begin{equation}\label{eq:largeNphase}
\Psi= \frac{\ii \pi}{2}\left(\frac{N}{n}\right)^2\left( n\left(n-1\right) + \sum_{I=1}^3 p_I\left(p_I -1\right) + n\left(\epsilon-1\right)\right) \,,
\end{equation}
which is understood modulo $2\pi \ii$. While at this stage this rewriting seems arbitrary, we have done this in preparation for the match with the gravitational prediction. Indeed, this phase will be reproduced by the two-derivative on-shell action of the corresponding gravitational configurations,
together with the other $\cO(N^2)$ terms, and for this reason we will keep it together with the leading order contributions. There is another phase term in \eqref{eq:logIfinal}, which is also the only term that depends on $r$, whose role is different and will be discussed momentarily.

\paragraph{Leading-order result.} The leading ${\cal O}(N^2)$ contribution to \eqref{eq:logIfinal}, together with the phase $\Psi$ \eqref{eq:largeNphase}, can be expressed as
\begin{equation}\label{eq:largeNlogIfinal}
\log {\cal I}_{\{N/n,n,r\}} = \sum_{I=1}^3 {\cal P}_I \Delta_I + {\cal J} \tau + \Psi + o(N^2).
\end{equation}
where the coefficients ${\cal P}_I$ and ${\cal J}$ are
\begin{equation}
\label{eq:actioncoefficients}
\begin{aligned}
{\cal P}_I &= -2\pi \ii \left( \frac{N}{n}\right)^2 \frac{p_I\left(p_I-1\right)}{2}\,,
\\[1mm]
{\cal J} &= 2\pi \ii \left( \frac{N}{n}\right)^2 \frac{\mathtt j_{(n,p_I)}}{n} - \sum_{I=1}^3 {\cal P}_I\,,
\end{aligned}
\end{equation}
with
\begin{equation}\label{eq:mathttj}
\mathtt j_{(n,p_I)} = \frac{n\left(1-n^2\right) + \sum_{I=1}^3 p_I \left( p_I-1\right) \left( 2p_I -1\right)}{6}\,.
\end{equation}
The discrete data entering the large-$N$ result are therefore the integers $n$ and $p_I$ (defined in \eqref{eq:pdelta}), while the result is independent of $r$, which enters \eqref{eq:logIfinal} only at subleading order. Since, for any $k\in \mathbb Z$,
$$
k\left(k-1\right) \in 2\mathbb Z\,,\qquad k\left(k-1\right)\left(2k -1\right) \in 6\mathbb Z\,,\qquad k\left(1-k\right)\left(1+k\right) \in 6\mathbb Z\,,
$$
we observe that 
\begin{equation}
\label{eq:quantizationcoefficients}
{\cal P}_I \in 2\pi \ii \mathbb Z\,,\qquad {\cal J} \in \frac{2\pi \ii }{n}\mathbb Z\,.
\end{equation}
We finally recall that the chemical potentials appearing in \eqref{eq:largeNlogIfinal} satisfy the constraint \eqref{eq:constraintN=4SYM}, for any $n_0 \in \mathbb Z$.\footnote{This is also related to the invariance of \eqref{eq:largeNlogIfinal} (modulo $2\pi \ii$) under integer shifts of the electric chemical potentials $\Delta_I \to \Delta_I + n_I$, with $n_I \in \mathbb Z$. Indeed, such a shift changes the expression by $n_I {\cal P}_I$, which is trivial since it belongs to $2\pi \ii \mathbb Z$.}   This should be contrasted with the large-$N$ contribution of the HL solutions in the regime \eqref{eq:largeNBH}, given by \eqref{eq:orbifoldblackholesN=4}, which depends on the discontinuous functions $\left[m\Delta_I\right]_{\wt\tau}$, introduced in \eqref{eq:discfuncchempot}, which satisfy the more restrictive constraint \eqref{eq:constraint02}.

\paragraph{A divisibility condition from the sum over $r$.}

Eq.~\eqref{eq:logIfinal} depends on the integer $r$ at order ${\cal O}(N)$, through the term 
\begin{equation}
 2\pi \ii \,r\,\frac Nn \frac{\mathtt j_{(n,p_I)}}{n}  \equiv  2\pi \ii \,r\,\frac mn\,\mathtt j_{(n,p_I)}\,,\qquad  \mathtt j_{(n,p_I)} \in \mathbb Z\,,
\end{equation}
with $0\leq r < n$. When summing the different contributions over all allowed values of $r$, this phase can produce large cancellations between them. Indeed, the sum of these contributions will be proportional to  
\begin{equation}
\label{eq:sumrphases}
\sum_{r=0}^{n-1}{\rm e}^{2\pi \ii \,r\,\frac mn\,\mathtt j_{(n,p_I)}}  = \begin{cases}
n\,, & m\, \mathtt j_{(n,p_I)} \in n\,\mathbb Z\,,\\[2mm]
0\,,& m\,\mathtt j_{(n,p_I)} \notin n\,\mathbb Z\,.
\end{cases} 
\end{equation}
A non-vanishing result (up to exponentially suppressed terms) therefore requires an additional quantization condition
\begin{equation}\label{eq:exclusion}
\mathtt j_{(n,p_I)} 
\in \frac{n^2}{{\rm gcd}(n^2,N)}\mathbb Z\,.
\end{equation}
However, since ${\rm gcd}(\mathtt j_{(n,p_I)},n) =1$,\footnote{To show this, we first rewrite $j_{(n,p_I)}$ using \eqref{eq:gcdcond0}, which gives
$$ j_{(n,p_I)} = \frac{n\left( 1-n^2\right) - \epsilon \sum_{I=1}^3c_I\left( c_I -1\right) \left( 2c_I -1\right)}{6} = -\epsilon\, c_1 c_2 c_3 + n\left( c_1 c_2 + c_1 c_3 + c_2 c_3\right) -\frac{n^2\left( n+\epsilon\right)}{2}\,,$$
where to prove the last equality one needs to use $\sum_{I=1}^3 c_I = \epsilon n +1$ (which follows from \eqref{eq:intconstraintN=4SYM}) with $\epsilon^2=1$. Then, the coprimality condition in \eqref{eq:gcdcond0} immediately implies ${\rm gcd}(\mathtt j_{(n,p_I)},n)=1$. 
}
the condition \eqref{eq:exclusion} is equivalent to requiring that $m$ is divisible by $n$, i.e.
\begin{equation}\label{eq:divisibility}
    \frac mn = \frac{N}{n^2} \in \mathbb Z\,.
\end{equation}
Eqs.~\eqref{eq:exclusion}-\eqref{eq:divisibility} have been derived under the assumption \eqref{eq:gcdcond0}. Extending the derivation of the Jacobian \eqref{eq:Jacobianfinal} to configurations for which this assumption does not hold may lead to a different (possibly weaker) condition. It would therefore be worthwhile to revisit this divisibility condition after generalizing the analysis of appendix \ref{app:Jacobian}. 

Finally, as a consequence of imposing \eqref{eq:exclusion}, the coefficient ${\cal J}$ defined in \eqref{eq:actioncoefficients} now satisfies a stronger quantization condition
\begin{equation}
{\cal J} \in 2\pi \ii \mathbb Z\,,
\end{equation}
replacing the one appearing in \eqref{eq:quantizationcoefficients}.

\paragraph{Comparison with previous literature.} 

The large-$N$ contribution of the $\{N,1,0\}$ solution to the superconformal index was previously studied in \cite{Benini:2018ywd}, using the \emph{plethystic expansion} of the elliptic gamma functions.
The domain of convergence of the plethystic expansions of the gamma functions appearing in the integrand is restricted to the narrower strip (see e.g.~(B.5) of~\cite{Aharony:2021zkr})
\begin{equation}\label{eq:plethysticdomain}
1-\frac1n<\frac{\operatorname{Im}\Delta_I}{\operatorname{Im}\tau}<1+\frac1n\,,\qquad I=1,2,3\,.
\end{equation}
In particular, for $n=1$, the domain of convergence of the plethystic expansion coincides with the whole domain in \eqref{eq:convergencedomain}. 
In this case, the integers $p_I$ defined in \eqref{eq:pdelta} can only take the values $0$ or $1$, 
for which all terms in the first two lines of \eqref{eq:logIfinal} vanish, leaving
\begin{equation}
\log{\cal I}_{\{N,1,0\}} = \log N + \left(1-N\right) \log \epsilon - \sum_{I=1}^3 \log \Gamma\left( \Delta_I;\tau,\tau\right) - 2\log\prod_{I=1}^3\left(\mathbf Y_I; \mathbf Y_I\right)_\infty = {\cal O}\left(\log N\right)\,,
\end{equation}
which is understood modulo $2\pi \ii$.
This shows that the $\{N,1,0\}$ solution does not exhibit exponential growth of order ${\rm e}^{{\cal O}(N^2)}$ within the domain \eqref{eq:convergencedomain}, in agreement with what was observed in~\cite{Benini:2018ywd}. We do note however that outside the domain \eqref{eq:convergencedomain} the $\{N,1,0\}$ solution has non-vanishing $\cO(N^2)$ terms, as already remarked in \cite{Colombo:2021kbb}.

For $n=2$, however, the situation is already different. Within the domain of convergence of the plethystic expansions of the gamma functions, the integers $p_I$ still satisfy $p_I\in \{0,1\}$, so that the chiral multiplet contribution still vanishes at leading order; however, the vector multiplet contribution is non-vanishing, as seen from \eqref{eq:gamma0final}.
More generally, our analysis in appendix~\ref{app:largemlimit}, based on the infinite-product representation of the elliptic gamma functions, does not require the chemical potentials to lie within the narrower domain \eqref{eq:plethysticdomain}. In the larger domain \eqref{eq:convergencedomain}, the integers $p_I$ can take values different from $0$ and $1$, giving rise to additional non-vanishing contributions from the chiral multiplets at order $\mathcal O(N^2)$. 


\subsubsection{Large-$N$ Legendre transform and fixed-charge ensemble}
\label{sec:Legendretransform}

Eq.~\eqref{eq:largeNlogIfinal}, equipped with the constraint \eqref{eq:constraintN=4SYM}, provides a large-$N$ contribution to the supersymmetric partition function \eqref{eq:SCItrace} (with $\tau = \sigma$).
We are also interested in the corresponding microcanonical index, which computes the graded degeneracies of supersymmetric states at fixed charges. Since the chemical potentials satisfy the constraint \eqref{eq:constraintN=4SYM}, only three independent combinations of charges commuting with the supercharges can be kept fixed. These can be chosen as $J+Q_3$ (where $J = J_1 + J_2$), $F_{1,2} = \frac12\left( Q_{1,2}-Q_3\right)$. The corresponding trace is defined by
\begin{equation}\label{eq:FTgradeddegeneracy}
\widehat {\cal I} = {\rm Tr}_{(J+Q_3,F_{1,2})} {\rm e}^{\ii \pi \mathsf F} {\rm e}^{-\beta\{{\cal Q},\bar {\cal Q}\}}= d_{\rm bose}(J+Q_3,F_{1,2}) - d_{\rm fermi}(J+Q_3,F_{1,2})\,,
\end{equation}
where $d_{\rm bose}(J+Q_3, F_{1,2})$ and $d_{\rm fermi}(J+Q_3,F_{1,2})$ denote the degeneracies of bosonic and fermionic states with the specified charges. The index $\widehat{\cal I}$ is related to ${\cal I}$ by an exact inverse Laplace transform,
\begin{equation}
    \widehat {\cal I}\left(J+Q_3, F_{1,2}\right) = \int\Delta_1\int\Delta_2 \int \tau \,{\rm e}^{-2\pi \ii \left[\tau (J+Q_3)+\Delta_1 F_1+ \Delta_2 F_2\right]}\,{\cal I}\left(\Delta_{1,2},\tau\right)\,.
\end{equation}
Performing this transform exactly (up to exponentially suppressed terms), would allow us to extract the graded degeneracies at fixed charges. However, since dealing with the ${\cal O}(1)$ terms in \eqref{eq:logIfinal} is challenging, instead of attempting to evaluate the full Laplace transform, we restrict our analysis to the following large-$N$ Legendre transform defining the indicial entropy ${\cal S}_{\rm ind}$
\begin{equation}\label{eq:FTextremization}
\begin{aligned}
{\cal S}_{\rm ind} &=\underset{\{\tau,\Delta_I,\Lambda\}}{\rm ext}\Biggl[ \log {\cal I}_{\{N/n,n,r\}} - 2\pi \ii \tau J - \ii\pi \sum_{I=1}^3 
\left(\Delta_I - \delta_{I3}n_0\right) Q_I 
\\[1mm]
&\qquad + 2\pi \ii \Lambda \left( 2\tau - \sum_{I=1}^3 \Delta_I + n_0\right)\Biggr]\mod 2\pi\ii\,,
\end{aligned}
\end{equation}
which provides a classical saddle-point contribution to \eqref{eq:FTgradeddegeneracy}. Here, $\Lambda$ is a Lagrange multiplier enforcing the constraint between the chemical potentials. We will now show that our large-$N$ result \eqref{eq:largeNlogIfinal} gives a trivial indicial entropy.
Using \eqref{eq:largeNlogIfinal}, the extremization equations become\footnote{In performing the extremization, the integers $p_I$ have vanishing derivatives since they are locally constant functions.}
\begin{equation}
\begin{aligned}
J &=\frac{1}{2\pi \ii} \frac{\partial \log{\cal I}}{\partial\tau} + 2\Lambda = \frac{{\cal J}}{2\pi \ii}+ 2\Lambda\,,
\\[1mm]
Q_I &= \frac{1}{\ii\pi}\frac{\partial \log {\cal I}}{\partial \Delta_I} - 2\Lambda = \frac{{\cal P}_I }{\ii\pi}- 2\Lambda\,.
\end{aligned}
\end{equation}
Notice that the extremization equations do not fix the chemical potentials in terms of the charges, rather they impose constraints on the charges. This is a consequence of the linear dependence of \eqref{eq:largeNlogIfinal} on the chemical potentials.
Plugging these expressions into \eqref{eq:FTextremization}, gives
\begin{equation}
{\cal S}_{\rm ind} = \ii \pi n_0\left(  Q_3 + 2\Lambda\right) + \Psi = n_0 \,{\cal P}_3 + \Psi + o(N^2) \mod 2\pi\ii\,.
\end{equation}
Since ${\cal P}_3 \in 2\pi \ii \mathbb Z$ and $\Psi\in \ii\pi\mathbb Z$, the transform gives ${\rm Re}{\cal S}_{\rm ind} = o(N^2)$. 
This should be contrasted with what one obtains by performing the transform of \eqref{eq:orbifoldblackholesN=4}~\cite{Hosseini:2017mds,Cabo-Bizet:2018ehj}, which yields a non-trivial macroscopic entropy. We interpret this as further evidence that the gravitational counterparts of the HL solutions \eqref{eq:largeNTS} are expected to correspond to horizonless supergravity configurations.


\section{AdS$_5$ supersymmetric solutions with orbifold singularities }
\label{sec:5D_gravity}

In this section, we turn to five-dimensional gauged supergravity and study the geometric and topological properties of supersymmetric solutions with a $\mathrm U(1)^3$ isometry, allowing for orbifold singularities. The topology of these geometries is characterized by an ordered set of integer vectors (called fan), each specifying a $\mathrm U(1)$ subgroup that degenerates on a codimension-two locus. In section~\ref{sec:5Dgeometry}, we describe the orbifold singularities allowed in our analysis and show that the compact degeneration loci are topologically branched lens spaces or $S^1\times$ spindle.
Following~\cite{Colombo:2025yqy}, we cover the geometry with multiple patches to account for the non-trivial topology of the gauge fields. In section \ref{sec:gauge_fields}, we introduce these patches and discuss the regularity conditions for gauge fields on orbifold geometries, the admissible gauge transformations relating gauge fields across different patches and the resulting quantization conditions. The main result of this section is a general formula for the on-shell action of supersymmetric asymptotically AdS$_5$ orbifold geometries, derived in section \ref{sec:localization}. There, we also explain the subtleties involved in a consistent patchwise treatment of the Chern-Simons terms. The final result, given in Eq.~\eqref{eq:localizedaction_final}, takes the same form as Eq.~(3.60) of~\cite{Colombo:2025yqy}. However, the presence of orbifold singularities introduces additional subtleties, particularly in the treatment of the phase terms in the on-shell action.

Alongside this general analysis, we focus on two subclasses of solutions with a single compact degeneration locus, corresponding to orbifolded supersymmetric black holes and horizonless topological solitons. These configurations will be the main focus of the holographic comparison in section \ref{sec:holographicmatch}.

\subsection{Timelike supersymmetric solutions of 5D gauged supergravity}
\label{sec:sugra}

Here, we summarize the conventions and ingredients of five-dimensional ${\cal N}=2$ gauged supergravity coupled to $n_{\rm v}$ vector multiplets needed in the following sections. We also recall the local classification of supersymmetric solutions, obtained by analyzing the algebraic and differential identities satisfied by the Killing spinor bilinears~\cite{Gauntlett:2003fk,Gutowski:2004ez,Gutowski:2004yv,Gutowski:2005id}. The bosonic field content consists of the metric $g_{\mu\nu}$, $n_{\rm v}+1$ Abelian gauge fields $A^I$, and $n_{\rm v}+1$ (constrained) scalar fields $X^I$.

In Lorentzian $(-++++)$ signature, the two-derivative bosonic action reads
\begin{equation}
\begin{aligned}
\label{bosonic_action}
    {\cal L}\left[g,X^I,A^I\right]&= \left( R - 2{\cal V}\right) \star 1 - Q_{IJ} \diff X^I \wedge \star \diff X^J - Q_{IJ} F^I \wedge \star F^J - \frac{1}{6}C_{IJK}A^I \wedge F^J \wedge F^K\,,
    \\[1mm]
    S &= \frac{1}{16\pi G_5}\int {\cal L}\left[g,X^I,A^I\right]\,,
    \end{aligned}
\end{equation}
where $F^I = \diff A^I$, $I = 1,...,n_{\rm v}+1$, and $C_{IJK}$ is a completely symmetric constant tensor, specifying the coupling of the Chern-Simons terms.\footnote{Since the Chern-Simons terms are in general not gauge invariant, a rigorous definition of their actions when the gauge fields are not globally defined one-forms requires additional care. We will come back to this point later.} The scalars $X^I$ are real in Lorentzian signature and subject to the constraint 
\begin{equation}
   X^I X_I = 1\,,\qquad X_I= \frac{1}{6}C_{IJK}X^J X^K \,,
\end{equation}
which leaves only $n_{\rm v}$ independent scalar fields. The matrix $Q_{IJ}$ and the scalar potential ${\cal V}$ are defined by
\begin{equation}
    Q_{IJ} = \frac92 X_I X_J - \frac12 C_{IJK}X^K\,,\qquad {\cal V} = \frac92 V_I V_J \left( Q^{IJ} - 2 X^I X^J\right)\,.
\end{equation}
The matrix $Q_{IJ}$ is assumed to be invertible -- with inverse $Q^{IJ}$. The scalar potential depends on the Fayet-Iliopoulos gauging constants $V_I$, which determine the linear combination of gauge fields under which the gravitino is charged.\footnote{Five-dimensional ungauged supergravity is recovered by formally setting $V_I=0$. The localization formula for the on-shell action obtained below will then naturally extend to the ungauged theory.} We assume that for asymptotically locally AdS$_5$ solutions the scalar potential admits a critical point at which $\bar {\cal V} = -6\ell^{-2}$, where $\ell$ denotes the AdS radius, and we denote by $\bar X^I$ the values of the scalars extremizing the potential. 

\paragraph{STU model.} 

Although the results of this section apply more generally, in sections \ref{sec:uplift} and \ref{sec:holographicmatch} we will focus on the STU model, also known as U$(1)^3$ gauged supergravity. This is obtained by taking $n_{\rm v}=2$ and choosing the symmetric tensor $C_{IJK}$ as
\begin{equation}
C_{IJK} = C^{IJK} \equiv |\epsilon_{IJK}| = \begin{cases} 1 \,,& I \neq J \neq K \neq I \,,\\[1mm] 0\,,& {\rm otherwise}\,.\end{cases}
\end{equation}
This model admits a consistent uplift to type IIB supergravity on $S^5$ and is therefore holographically dual to the large-$N$ limit of ${\cal N}=4$ SYM. In this model, the scalars satisfy the simple constraint $X^1 X^2 X^3 =1$, and the scalar potential reduces to
\begin{equation}
    {\cal V} = -6\ell^{-2}\Bigl( X_1 + X_2+ X_3\Bigr)\,,\qquad V_I = \frac{1}{3\ell}\,,\quad I =1,2,3\,.
\end{equation}
The scalar potential is then extremized at $\bar X_I = \ell V_I$. 

\subsubsection{Timelike supersymmetric solutions}

Supersymmetric solutions admit a Killing spinor $\varepsilon$, which is found by solving the Killing spinor equations\footnote{This expression follows from Eq. (2.12) of~\cite{Gutowski:2004yv}, using the map
$$
(g_{\mu\nu})_{\rm there} = -g_{\mu\nu} \,,\qquad (\gamma_\mu)_{\rm there} = -\ii \gamma_\mu\,,\qquad (\chi V_I)_{\rm there} = V_I\,.
$$}
\begin{equation}
    \Biggl[{\cal D}_\mu + \frac{\ii}{8}X_I \left( \gamma_\mu{}^{\nu\rho}- 4\delta_\mu^\nu\gamma^\rho\right) F^I_{\nu\rho}- \frac{1}{2}V_I X^I\gamma_\mu \Biggr]\varepsilon =0\,,\qquad {\cal D}_\mu \varepsilon= \nabla_\mu\varepsilon + \frac{3\ii}{2}V_I A^I_\mu \varepsilon\,,
\end{equation}
where the five-dimensional gamma-matrices $\gamma_\mu$ satisfy $\{\gamma_\mu,\gamma_\nu\} = 2 g_{\mu\nu}$.
This also shows that the Killing spinor (and, consequently, the gravitino) is charged under the combination of gauge fields $3V_I A^I$ -- with charge equal to $-1/2$. 

Given $\varepsilon$, the local form of a general supersymmetric solution is determined by analyzing the identities satisfied by the associated spinor bilinears. In particular, we define the scalar and vector bilinears
\begin{equation}
    f = \bar \varepsilon\, \varepsilon\,,\qquad \xi = \bar\varepsilon\, \gamma^\mu\, \varepsilon\,,
\end{equation}
and refer to $\xi$ as the supersymmetric Killing vector. We will focus on supersymmetric solutions in the timelike class, for which $\xi$ is timelike and non-vanishing in some open region of spacetime. The metric takes the form
\begin{equation}
\label{eq:susysolsgeneral}
\begin{aligned}
    \diff s^2_5 &= -(e^0)^2 +f^{-1} \diff s^2_4\left(\mathbb B\right)\,,\qquad e^0 =- \frac{\xi^\flat}{f}\,,
    \end{aligned}
\end{equation}
where $\mathbb B$ is a four-dimensional K\"ahler base and $e^0$ satisfies $\iota_\xi e^0 = f$. The field strengths $F^I$ satisfy the constraints
\begin{equation}
\label{SUSY_constraints_on_F}
    \iota_\xi F^I=-\dd(f X^I)\:,\qquad V_IF^I=\frac13\cR+\dd\big(V_IX^I\,e^0\big)\,,
\end{equation}
where ${\cal R}$ denotes the Ricci form of the K\"ahler base. We refer to the original literature for the complete set of algebraic and differential relations satisfied by these quantities. 

\subsubsection{Analytic continuations and Euclidean solutions}

In this work, we are interested in Euclidean, asymptotically AdS$_5$, supersymmetric solutions, with Euclidean time compactified on a circle of finite size. In particular, we consider Euclidean solutions that can locally be obtained by analytic continuation (including Wick rotation) of the Lorentzian timelike solutions briefly reviewed above, and further assume that they have $\bT = {\rm U}(1)^3$ isometry. Denoting the five-dimensional Euclidean geometries by $M$, we focus on solutions whose conformal boundary has topology $\partial M \cong S^1 \times S^3$. Working in global coordinates, the metric on $M$ then asymptotically approaches
\begin{equation}
\label{eq:asymptoticmetric}
    \diff s^2 \rightarrow \ell^2 \frac{\diff z^2}{z^2} + \frac{\ell^2}{z^2}\Biggl[\Bigl( \frac{\beta}{2\pi\ell}\Bigr)^2\diff\phi_0^2 + \sin^2\theta \Bigl( \diff \phi_1 + \frac{\beta\Omega_1}{2\pi \ii}\diff\phi_0\Bigr)^2 + \cos^2\theta \Bigl( \diff \phi_2 + \frac{\beta\Omega_2}{2\pi \ii}\diff\phi_0\Bigr)^2 \Biggr]\,,
\end{equation}
where $\theta \in [0;\pi/2]$ and the conformal boundary is located at $z=0$.\footnote{Eq.~\eqref{eq:asymptoticmetric} implies that the function $f$ appearing in \eqref{eq:susysolsgeneral} asymptotically tends to $1$.} We have introduced three $2\pi$-periodic angular coordinates $\phi_0,\phi_1,\phi_2\in\bR/2\pi\bZ$ on $M$, such that the torus symmetry $\bT = {\rm U}(1)^3$ rotates the $\phi_i$, while leaving the remaining two coordinates invariant. The coordinate $\phi_0$ parameterizes the circle $S^1$ (with proper length $\beta$), while $\phi_1,\phi_2$ are coordinates on $S^3$. For the solutions of interest, the field strengths $F^I$ vanish at the conformal boundary.%
\footnote{The boundary data also include the boundary holonomy of the gauge fields, which will be introduced later in section \ref{sec:gauge_fields}, and denoted by $\varphi^I$.} In these conventions, the supersymmetric Killing vector $\xi$ can be written as \cite{Cabo-Bizet:2018ehj}
\begin{equation}
\label{xi_explicit}
\xi=\frac1\beta\big(-2\pi\ii\,\partial_{\phi_0}+\omega_1\partial_{\phi_1}+\omega_2\partial_{\phi_2}\big)\:,
\end{equation}
where the angular chemical potentials $\omega_{1,2}$ are defined by
\begin{equation}
    \omega_{1,2}= \beta \left( \Omega_{1,2} - \ell^{-1}\right)\,.
\end{equation}
For the Euclidean solutions of interest, the Euclidean time circle may be contractible in the bulk. Nevertheless we assume that the one-form $e^0$ (obtained by analytic continuation of the Lorentzian expression) is globally well-defined.\footnote{In Lorentzian signature, $f$ may vanish at the so-called evanescent ergosurfaces, where the supersymmetric Killing vector becomes null and $e^0$ would be ill-defined. For the Euclidean geometries, instead, such loci can in general be avoided by a suitable complexification of the metric.}
Finally, we will allow for complexified solutions, and assume that the continuous parameters that the metric and the fields of the solution depend on are complex (unless specified otherwise), while maintaining the underlying manifold and its coordinates real. 

Given a specific asymptotically (locally) AdS$_5$ solution, the (renormalized) Euclidean on-shell action is defined, using background subtraction, as
\begin{equation}\label{eq:renormalizedOSA}
    I =  \frac{1}{16\pi \ii G_5}\int_M {\cal L}\left[g,X^I,A^I\right] \,+\,I_{\partial M} \,-\,I_{\rm AdS}\,.
\end{equation}
The integral of the on-shell Lagrangian, evaluated on the solution, is supplemented by $I_{\partial M}$, which contains a suitable set of boundary terms, including those required to remove the divergences. Beyond that, we subtract $I_{AdS}$ encoding the contribution of a reference asymptotically AdS$_5$ background (with matching boundary), which can be understood as subtracting the vacuum contribution.
In the following sections, we compute \eqref{eq:renormalizedOSA} following the approach of~\cite{Colombo:2025ihp,Colombo:2025yqy}, i.e. combining equivariant localization with the patch-wise treatment required to define the Chern-Simons action on manifolds with non-trivial topology, which we extend here to geometries with possible orbifold singularities.
As explained in detail in~\cite{Colombo:2025ihp,Colombo:2025yqy}, three types of boundary contributions must be combined when evaluating the on-shell action: the boundary terms appearing in \eqref{eq:renormalizedOSA}, those arising when rewriting the on-shell Lagrangian in a form suitable for localization, and the ones produced by applying the localization theorem to manifolds with boundary (see also~\cite{Couzens:2024vbn,Cassani:2024kjn}). Their combined contribution is shown to cancel after background subtraction (a regularization of the computation introducing a cutoff at large but finite radial distance is understood). The same cancellation applies also to the class of solutions considered here, since they share the same asymptotic expansions.
As a result, the renormalized on-shell action can be expressed entirely as a sum of contributions from the degeneration loci of the $\mathbb T=\mathrm U(1)^3$ isometry group, as we will show later.


\subsection{Geometry of 5D Euclidean saddles with U(1)$^3$ symmetry}\label{sec:5Dgeometry}

The Euclidean 5D saddles of interest for this paper have $\bT=$U(1)$^3$ symmetry. We will now describe the geometry of a general saddle of this type, including the possible presence of orbifold singularities, which were not considered in the analysis of \cite{Colombo:2025ihp,Colombo:2025yqy}. 
The asymptotically flat analogue of these solutions, including horizonless geometries and examples with orbifold singularities, have also been recently constructed in a series of papers~\cite{Cassani:2024kjn,Adhikari:2024zif,Boruch:2025qdq,Cassani:2025iix,Boruch:2025sie,Cassani:2026njv}.

Following the conventions of \cite{Colombo:2025ihp,Colombo:2025yqy}, we describe the geometry of the 5D saddles in terms of loci where the torus symmetry $\bT$ has a non-trivial isotropy. We denote with $\cD_a$ the three-dimensional \emph{bolts}
where $\bT$ has a U(1) isotropy that acts on the coordinates $\phi_i$ introduced in \eqref{eq:asymptoticmetric} as follows:
\begin{equation}
\label{bolt_isotropy}
    \phi_i\:\longrightarrow\:\phi_i+\widehat V^a_i\,\theta_a\:,\qquad\theta_a\in\bR/2\pi\bZ\:.
\end{equation}
The integers $\widehat V^a_i\in\bZ$ satisfy gcd$(\widehat V^a_0,\widehat V^a_1,\widehat V^a_2)=1$, and are defined up to a sign, which we will comment on how to fix later. It is useful to think of the isotropy \eqref{bolt_isotropy} as an ambiguity in the definition of the coordinates $\phi_i$ on the bolt $\cD_a$.

We will distinguish two types of orbifold singularities that can occur: codimension-two singularities along the bolts $\mathcal D_a$, and codimension-four singularities along the $\bT$-invariant circles $L_a=\mathcal D_{a-1}\cap\mathcal D_a$ at the intersection of two adjacent bolts. Let us denote the order of the orbifold singularity at a generic point of the bolt $\cD_a$ as $d_{\cD_a}$, and define $V^a\equiv(V^a_0,V^a_1,V^a_2)\in\bZ^3$ the vector of integers given by
\begin{equation}
    V^a_i=d_{\cD_a}\widehat V^a_i\:,\qquad\text{gcd}(V^a_0,V^a_1,V^a_2)=d_{\cD_a}\:.
\end{equation}
With some abuse of notation, we will often also denote as $V^a$ the Killing vector $V^a=\sum_{i=0}^2V^a_i\partial_{\phi_i}$, which by construction vanishes on the bolt $\cD_a$. By convention the index $a$ takes values $a=0,\ldots,d$ for some positive integer $d$, with the ordering of the $\cD_a$ being chosen so that
\begin{equation}
    \cD_b\cap\cD_c=\varnothing\quad\text{if }\:|b-c|>1\:,\qquad\cD_{a-1}\cap\cD_a\,\equiv\,L_a\cong S^1\:.
\end{equation}
The loci $\{L_a\}_{a=1}^d$ are the $\bT$-invariant circles of $M$, they will play a crucial role in the localization of the on-shell action. Let us observe that all the bolts $\cD_a$ are compact with the exception of $\cD_0$ and $\cD_d$ which intersect the boundary. The ordered set of vectors $(V^a)_{a=0}^d$ will be called the \emph{fan} of the solution, and by convention we will always take
\begin{equation}
    V^0=(0,0,1)\:,\qquad V^d=(0,1,0)\:,
\end{equation}
which is compatible with the boundary being $\partial M\cong S^1\times S^3$.
The fan $(V^a)_{a=0}^d$ encodes all the relevant information about the topology of $M$ and its orbifold singularities. Some important information about orbifold singularities was missing in the previously defined $\widehat V^a$.

\subsubsection{Orbifold singularity at $L_a$ and local covering spaces}
\label{sec:orbifold_singularity}

The order of the orbifold singularity at the $\bT$-invariant circles $L_a$, which we will denote as $d_a$, is determined by the formula
\begin{equation}
\label{order_orbifold_singularity}
	d_a=\text{gcd}_{\,i=0,1,2\,}\big(\det(V^{a-1},V^a,e_i)\big)=\min\big\{\det(V^{a-1},V^a,w)>0\:|\:w\in\bZ^3\big\}\:,
\end{equation}
where $(e_i)_j=\delta_{ij}$ and the second equality is a simple consequence of B\'ezout's lemma.
Notice that $d_a$ is a multiple of the product $d_{\cD_{a-1}}d_{\cD_a}$ of the orders of singularity at the bolts: the two types of singularities are not unrelated, since the orbifold group at $L_a$ contains the orbifold groups of the two adjacent bolts as subgroups. Nonetheless, a singularity at $L_a$ may also arise even when both adjacent bolts are smooth.

We will now show that the formula \eqref{order_orbifold_singularity} holds, and in the process we will define some important objects that will be used later.
First, let $d_a$ be the integer defined  by \eqref{order_orbifold_singularity}, we can then always choose a vector $w^a\in\bZ^3$ such that\footnote{Such a vector is not unique, since it is defined up to shifts $w^a\to w^a+v$, where $v\in\operatorname{span}_{\mathbb R}(V^{a-1},V^a)\cap\mathbb Z^3$.}
\begin{equation}
\label{w^a_def}
	\det(V^{a-1},V^a,w^a)=d_a\:,
\end{equation}
and construct the lattice $\Lambda_a$ and finite group $\Gamma_a$ of order $|\Gamma_a|=d_a$ as follows:
\begin{equation}
	\Lambda_a=\text{span}_\bZ(V^{a-1},V^a,w^a)\:,\qquad\Gamma_a=\bZ^3/\Lambda_a\:.
\end{equation}
In order to show that $d_a$ given by \eqref{order_orbifold_singularity} corresponds to the orbifold singularity at $L_a$, we will consider a particular open neighborhood $U_{(a)}$ of $L_a$, and construct a covering space $\wt U_{(a)}$ that supports a smooth metric around the lift $\wt L_a$ of $L_a$, and is such that $U_{(a)}=\wt U_{(a)}/\Gamma_a$, where the $\Gamma_a$ action is effective and leaves the points of $\wt L_a$ fixed. By definition, this makes the order of the orbifold singularity at $L_a$ equal to $|\Gamma_a|=d_a$.

Let $U_{(a)}$ be a connected $\bT$-invariant open set around $L_a$ which only intersects the bolts $\cD_{a-1}$ and $\cD_a$ and no other bolt. Then $U_{(a)}$ admits a $d_a$-fold cover $\wt U_{(a)}$, whose angular coordinates $\wt\phi_i$ have periodicity determined by the lattice $\Lambda_a$,
\begin{equation}
    (\wt\phi_0,\wt\phi_1,\wt\phi_2)\in\bR^3/2\pi\Lambda_a\:,
\end{equation}
and the $d_a$-to-one map from $\wt U_{(a)}$ to $U_{(a)}$ is simply given by
\begin{equation}
    \wt U_{(a)}\:\longrightarrow\:U_{(a)}\:,\qquad(\wt\phi_0,\wt\phi_1,\wt\phi_2)\:\longmapsto\:(\phi_0,\phi_1,\phi_2)=\big(\,(\wt\phi_0,\wt\phi_1,\wt\phi_2)\:\text{ mod }\:2\pi\bZ^3\,\big)\:,
\end{equation}
while the non-angular coordinates are unaffected by the map.
The bolts $\cD_{a-1}$, $\cD_a$ (or more precisely, their intersection with $U_{(a)}$) are lifted to $\wt\cD_{a-1}$, $\wt\cD_a$, where the $\wt\phi_i$ angles are subject to the identifications
\begin{equation}
\begin{aligned}
\label{lifted_bolt_identifications}
    &\text{on }\,\wt\cD_{a-1}\::\qquad&&\wt\phi_i\sim\wt\phi_i+V^{a-1}_i\,\wt\theta_{a-1}\:,\qquad&&\wt\theta_{a-1}\in\bR/2\pi\bZ\:,\\
    &\text{on }\,\wt\cD_{a}\::\qquad&&\wt\phi_i\sim\wt\phi_i+V^{a}_i\,\wt\theta_{a}\:,\qquad&&\wt\theta_{a}\in\bR/2\pi\bZ\:.
\end{aligned}
\end{equation}
Then, we have that
\begin{equation}
	U_{(a)}=\wt U_{(a)}/\Gamma_a\:,
\end{equation}
where $\Gamma_a$ acts on the coordinates $(\wt\phi_0,\wt\phi_1,\wt\phi_2)$ as a shift by an element of $2\pi\bZ^3$. Since the $(\wt\phi_0,\wt\phi_1,\wt\phi_2)$ are periodic under shifts in $2\pi\Lambda_a$, the inequivalent shifts belong in $2\pi(\bZ^3/\Lambda_a)$ and correspond to the action of the different elements of the group $\Gamma_a=\bZ^3/\Lambda_a$. In particular, the action of $\Gamma_a$ outside $\wt\cD_{a-1}$, $\wt\cD_a$ has trivial isotropy group, which also implies that the action of $\Gamma_a$ is effective.
On the other hand, the isotropy subgroup of $\Gamma_a$ on $\wt\cD_{a-1}$, $\wt\cD_a$ (outside of their intersection in $\wt L_a$) has order $d_{\cD_{a-1}}$ and $d_{\cD_a}$ respectively.%
\footnote{On $\wt\cD_a$, where one has to consider the identifications \eqref{lifted_bolt_identifications}, the isotropy subgroup of $\Gamma_a$ corresponds to the shifts of $(\wt\phi_0,\wt\phi_1,\wt\phi_2)$ by $V^a\,\wt\theta_a$ such that $V^a\,\wt\theta_a\in2\pi\bZ^3$, and since gcd$(V^a_0,V^a_1,V^a_2)=d_{\cD_a}$ there are $d_{\cD_a}$ inequivalent values of $\wt\theta_a\in\bR/2\pi\bZ$ for which this happens, so the isotropy subgroup of $\Gamma_a$ at $\wt\cD_a$ has order $d_{\cD_a}$.}
Lastly, on $\wt L_a$, which is the lift of $L_a$, the action of $\Gamma_a$ leaves every point fixed,%
\footnote{Any $u\in\bZ^3$ can be split as $u=\gamma\,w^a+V^{a-1}\,\frac1{2\pi}\wt\theta_{a-1}+V^{a}\,\frac1{2\pi}\wt\theta_{a}$ for some real $\gamma,\wt\theta_{a-1},\wt\theta_{a}$. Modulo shifting $u$ by an element of $\Lambda_a$, we can assume $\gamma\in[0,1)$, which then only leaves $\gamma=0$ as the only possibility that does not contradict \eqref{order_orbifold_singularity}. Therefore any $[u]\in\bZ^3/\Lambda_a=\Gamma_a$ can be written as $[u]=[V^{a-1}\,\frac1{2\pi}\wt\theta_{a-1}+V^{a}\,\frac1{2\pi}\wt\theta_{a}]$, and on $\wt L_a$ where both identifications \eqref{lifted_bolt_identifications} hold the action of $[u]\in\Gamma_a$ sends each point into itself.}
 so the isotropy group has order $|\Gamma_a|=d_a$. As a consequence of these observations, a smooth $\bT$-invariant metric $\wt g$ on $\wt U_{(a)}$ will give a metric $g$ on $U_{(a)}$ whose orbifold singularities at $\cD_{a-1}$, $\cD_a$, $L_a$ are respectively $d_{\cD_{a-1}}$, $d_{\cD_a}$, $d_a$.
 To conclude the argument, we will now show that it is indeed possible to construct such a smooth metric $\wt g$ and write its explicit expression near $\wt L_a$.

Any smooth $\bT$-invariant metric $\wt g$ on $\wt U_{(a)}$ near the lift $\wt L_a$ of $L_a$ must take the form
\begin{equation}
\label{metric_on_cover}
	\wt g\,\big|_{\text{on }\wt U_{(a)}\text{ near }\wt L_a}\approx \big(R_a\,d\phi^0_a\big)^2+\sum_{i=1,2}\Big[\big(dr^i_a\big)^2+
		\big(r^i_a\big)^2\big(d\phi^i_a+c^i_a\,d\phi^0_a\big)^2\Big]\:,
\end{equation}
where $R_a$ and $c_a^i$ are constants, and the $\phi^i_a$ are $2\pi$-periodic coordinates that differ from the $\wt\phi_i$ by a change of basis. By convention $\cD_{a-1}$ lives at $r_a^1=0$ while $\cD_a$ lives at $r^2_a=0$. Smoothness of the metric requires that
\begin{equation}
\label{adapted_coord_condition}
\begin{aligned}
	\wt g(V^{a},V^{a})\,\big|_{\cD_{a}}=0\quad&\implies\quad\iota_{V^{a}}\,\dd\phi_a^0=0=\iota_{V^{a}}\big(\dd\phi_a^1+c_a^1\dd\phi_a^0\big)\:,\\
	\wt g(V^{a-1},V^{a-1})\,\big|_{\cD_{a-1}}=0\quad&\implies\quad
		\iota_{V^{a-1}}\,\dd\phi_a^0=0=\iota_{V^{a-1}}\big(\dd\phi_a^2+c_a^2\dd\phi_a^0\big)\:,
\end{aligned}
\end{equation}
which is a system of equations that must be satisfied by the change of basis between the coordinates $(\phi^0_a,\phi^1_a,\phi^2_a)\in\bR^3/2\pi\bZ^3$ and $(\wt\phi_0,\wt\phi_1,\wt\phi_2)\in\bR^3/2\pi\Lambda_a$, together with the requirement that the change of basis is one-to-one modulo periodicity. The solution can be written as
\begin{equation}
\label{adapted_coordinates}
	\phi^0_a=-\frac{1}{d_a}\det(\wt\phi,V^{a-1},V^a)\,,\qquad\phi^1_a=\frac1{d_a}\det(\wt\phi,V^a,w^a)\,,\qquad
		\phi^2_a=\frac1{d_a}\det(\wt\phi,w^a,V^{a-1})\,,
\end{equation}
where $\wt \phi = (\wt\phi_0,\wt\phi_1,\wt\phi_2)$. This solution is unique up to the choice of $w^a$. It is easy to see from \eqref{w^a_def} that the equations \eqref{adapted_coord_condition} are verified, and that shifting $(\wt\phi_0,\wt\phi_1,\wt\phi_2)\in\bR^3/2\pi\Lambda_a$ by $-w^a,V^{a-1},V^a$, whose linear combinations with integer coefficients form the $\Lambda_a$ lattice, corresponds to shifting $\phi^0_a,\phi^1_a,\phi^2_a$ respectively by $2\pi$.%
\footnote{The minus signs in this change of basis are introduced to be consistent with the orientation conventions of \cite{Colombo:2025yqy}.}


\subsubsection{Horizon bolts, bubble bolts, and their geometry}
\label{sec:bolt_geom}

Let us consider a compact bolt $\cD_a$, with $a=1,\ldots,d-1$. If $V^a_0\ne0$ we will say that $\cD_a$ is a \emph{horizon bolt}, or simply a horizon, while if $V^a_0=0$ we will say that $\cD_a$ is a \emph{bubble bolt}, or simply a bubble. 
For Euclidean 5D saddles, this nomenclature was introduced in the classification of \cite{Cassani:2025iix}, and it is motivated as follows: in a Lorentzian black hole geometry, there is, by definition, a Killing vector that becomes null at the Killing horizon. When the Lorentzian black hole is analytically continued to a Euclidean geometry, this Killing vector vanishes on the locus where it has zero norm, and thus the Lorentzian horizon becomes a bolt, while the region inside the Lorentzian horizon is excised by the analytic continuation. Since the Killing vector generating the Killing horizon has a non-vanishing time component, the vector $V^a$ vanishing at the corresponding horizon bolt $\cD_a$ will have $V^a_0\ne0$. By this analogy, we will employ this terminology also for more general complex Euclidean saddles, which need not admit a regular Lorentzian counterpart.

We will now describe the geometry of the compact bolt $\cD_a$, using an argument analogous to the one of \cite{Colombo:2025yqy}. Geometrically, the compact bolt $\cD_a$ is either a $S^1\times\text{Spindle}$, or a branched lens space, where the spindle and the branched lens space are orbifold generalization of $S^2$ and the lens space $L(\fkp,\fkq)$ respectively, obtained by adding codimension-two orbifold singularities at the North and South poles. See e.g.\ \cite{Inglese:2023tyc} for a detailed description of both the spindle and the branched lens space.

It is always possible to find an SL($3,\bZ$) change of coordinates for the angles $\phi_i$ that sends
\begin{equation}
\label{adapted_bolt_coords}
    V^{a-1}\longrightarrow(*,0,x)\;,\qquad V^a\longrightarrow(d_{\cD_a},0,0)\:,\qquad V^{a+1}\longrightarrow(*,y,z)\:,
\end{equation}
where $*$ denotes components whose value will not matter in the following discussion and $x,y,z\in\bZ$ will be determined shortly.
Indeed, $\text{gcd}(V^a_0,V^a_1,V^a_2)=d_{\cD_a}$, so it is possible to choose an SL($3,\bZ$) transformation that sends $V^a$ to $(d_{\cD_a},0,0)$.
Then, it is possible to act with an additional SL($2,\bZ$) transformation that only affects the last two components in order to set to zero the second component of $V^{a-1}$ in the new basis, obtaining \eqref{adapted_bolt_coords}.
Up to acting with an additional SL($2,\bZ$) transformation, we may always redefine $z\to z+y\,(\text{integer})$ and assume without loss of generality that $x>0$. Since the formula \eqref{order_orbifold_singularity} for the order of the orbifold singularity at $L_a$ can also be applied in these new coordinates, we immediately find $d_a=d_{\cD_a}\,x$, which fixes $x$, and similarly $d_{a+1}=d_{\cD_a}\cdot\text{gcd}(y,z)$.
The vector $w^a$ in these coordinates must then take the form $(*,1,t)$ for some $t\in\bZ$ in order to satisfy $\det(V^{a-1},V^a,w^a)=d_a$.
We can then fix $y$ and $z$ by computing the following determinants, that are invariant under SL($3,\bZ$) coordinate changes,
\begin{equation}
    \det(V^{a-1},V^a,V^{a+1})=d_{\cD_a}\,x\,y=d_a\,y\:,\qquad\det(V^{a},V^{a+1},w^a)=d_{\cD_a}(t\,y-z)\:.
\end{equation}
Up to redefining $z\to z+y\,(\text{integer})$ as mentioned before, we have that the change of coordinates \eqref{adapted_bolt_coords} for $V^{a-1}$ and $V^{a+1}$ takes the form
\begin{equation}
\label{adapted_bolt_coords_final}
    V^{a-1}\longrightarrow\bigg(*\,,\,0,\,\frac{d_a}{d_{\cD_a}}\bigg)\;,\qquad V^{a+1}\longrightarrow\bigg(*\,,\frac{\det(V^{a-1},V^a,V^{a+1})}{d_a},-\frac{\det(V^{a},V^{a+1},w^a)}{d_{\cD_a}}\bigg)\:.
\end{equation}
Since $V^a$ is given by $(d_{\cD_a},0,0)$ in this new basis, the angular coordinate associated to the first component parametrizes the normal space $\cN\cD_a\cong\bC/\bZ_{d_{\cD_a}}$ to the bolt, whereas the bolt $\cD_a$ itself is a three-dimensional compact geometry that can be described by the fan obtained by restricting $V^{a-1}$ and $V^{a+1}$ to the last two components, namely
\begin{equation}
\label{bolt_fan}
    \frac{d_a}{d_{\cD_a}}\,(0,1)\:,\qquad\frac{d_{a+1}}{d_{\cD_a}}\,(\fkp_a,-\fkq_a)\:,
\end{equation}
where $\fkp_a$ and $\fkq_a$ are the coprime integers%
\footnote{The fact that $\fkp_a,\fkq_a\in\bZ$ and gcd$(\fkp_a,\fkq_a)=1$ follows from the relation $d_{a+1}=d_{\cD_a}\cdot\text{gcd}(y,z)$ that we derived before.}
defined by
\begin{equation}
    \fkp_a=\frac{d_{\cD_a}}{d_a\,d_{a+1}}\det(V^{a-1},V^a,V^{a+1})\:,\qquad\fkq_a=\frac1{d_{a+1}}\det(V^{a},V^{a+1},w^a)\:.
\end{equation}

The geometry of the compact bolt $\cD_a$ can be read from the fan \eqref{bolt_fan}: the integers ${d_a}/{d_{\cD_a}}$ and ${d_{a+1}}/{d_{\cD_a}}$ are the orders of the orbifold singularities of $\cD_a$ at $L_a$ and $L_{a+1}$ respectively. Then, the primitive vectors $(0,1)$ and $(\fkp_a,-\fkq_a)$ determine the underlying topology of the bolt $\cD_a$ which ignores the presence of orbifold singularities: it is $S^1\times S^2$ for $\fkp_a=0$ and the lens space $L(|\fkp_a|,|\fkq_a|)$ otherwise. Accounting for the orbifold singularities, the geometry of $\cD_a$ is then either $S^1\times\text{Spindle}$ (when $\fkp_a=0$) or a branched lens space.


\subsubsection{Orbifolded black holes}
\label{sec:OBH topology}

As examples, let us now discuss in further detail two subclasses of solutions, which will be our main focus throughout this paper, namely the geometries with a single compact bolt. In this section we begin with the case where the compact bolt is a horizon bolt.

A family of Euclidean geometries describing an orbifold of the AdS$_5$ black hole, first considered in~\cite{Aharony:2021zkr}, is described by the fan
\begin{equation}
	V^0=(0,0,1)\:,\qquad V^1=(m,r_1,r_2)\:,\qquad V^2=(0,1,0)\:.
\end{equation}
Since $V^a_0=m\ne0$, by the discussion of section \ref{sec:bolt_geom}, the compact bolt $\cD_1$ is indeed a horizon bolt, which makes the above fan the most general 5D Euclidean black hole geometry with a single compact bolt and $\bT=$U(1)$^3$ isometry.
When we will compare with field theory at $\tau=\sigma$, we will have to set $r_1=r_2\,\equiv\,r$, here we will keep them generic.

The formula \eqref{order_orbifold_singularity} gives the following value for the order of the codimension-four orbifold singularities at $L_1$ and $L_2$:
\begin{equation}
	d_1=\text{gcd}(m,r_1)\:,\qquad d_2=\text{gcd}(m,r_2)\:.
\end{equation}
Additionally, on the horizon bolt $\cD_1$ there is a codimension-two orbifold singularity of order $d_{\cD_1}=\text{gcd}(m,r_1,r_2)$, which makes the normal space to the bolt $\cN\cD_1\cong\bC/\bZ_{\text{gcd}(m,r_1,r_2)}$.
The vectors $w^a$ \eqref{w^a_def} can be found using Bézout's lemma,
\begin{equation}
\label{OBH_w}
	w^0=(1,0,0)\:,\qquad w^1=(w^1_0,w^1_1,0)\:,\qquad w^2=(w^2_0,0,w^2_2)\:,
\end{equation}
where the integers $w^1_0,w^1_1,w^2_0,w^2_2$ satisfy
\begin{equation}
\label{OBH_bezout}
	m\,w^1_1-r_1\,w^1_0=\text{gcd}(m,r_1)\:,\qquad m\,w^2_2-r_2\,w^2_0=\text{gcd}(m,r_2)\:.
\end{equation}
From the above data and the discussion of section \ref{sec:bolt_geom}, we  can deduce that the geometry of the horizon bolt $\cD_1$ is a branched lens space, obtained by adding orbifold singularities of orders $\text{gcd}(m,r_1)/\text{gcd}(m,r_1,r_2)$ and $\text{gcd}(m,r_2)/\text{gcd}(m,r_1,r_2)$ at the North and South poles of the lens space $L(|\fkp_1|,|\fkq_1|)=L(|m|\,\text{gcd}(m,r_1,r_2)/(\text{gcd}(m,r_1)\text{gcd}(m,r_2))\,,\:|w^1_0\,r_2|/\text{gcd}(m,r_2)\,)$. When $r_1=r_2=r$, the horizon bolt $\cD_1$ is a lens space without orbifold singularities, and the only source of orbifold singularities is the normal space $\cN\cD_1\cong\bC/\bZ_{\text{gcd}(m,r)}$.

\subsubsection{Topological solitons}
\label{sec:TS topology}

The most generic fan associated to a horizonless topological soliton with a single bubble bolt is
\begin{equation}
	V^0=(0,0,1)\:,\qquad V^1=(0,n_1,n_2)\:,\qquad V^2=(0,1,0)\:,
\end{equation}
with $n_1,n_2 \neq 0$. These correspond to a broader class of geometries than the ones of~\cite{Durgut:2021bpk}, where only the smooth topological soliton with a single bubble, recovered for $n_1=n_2=1$, was considered.
When we will compare with field theory at $\tau=\sigma$ we will set $n_1=n_2\,\equiv\,\epsilon\,n$, where $n$ is a positive integer and $\epsilon$ is a sign.
Formula \eqref{order_orbifold_singularity} gives the order of the codimension-four orbifold singularities at $L_1$ and $L_2$:
\begin{equation}
	d_1=|n_1|\:,\qquad d_2=|n_2|\:,
\end{equation}
with additionally a codimension-two orbifold singularity of order $\text{gcd}(n_1,n_2)$ on the bubble bolt $\cD_1$, which makes the normal space to the bolt $\cN\cD_1\cong\bC/\bZ_{\text{gcd}(n_1,n_2)}$.
The $w^a$ vectors are then
\begin{equation}
\label{TS_w}
	w^0=(1,0,0)\:,\qquad w^1=-\text{sign}(n_1)\cdot(1,0,0)\:,\qquad w^2=-\text{sign}(n_2)\cdot(1,0,0)\:.
\end{equation}
From the above data and the discussion of section \ref{sec:bolt_geom}, it is easy to see that the geometry of the bubble bolt $\cD_1$ is generically $S^1\times\text{Spindle}$, where the spindle has orbifold singularities at its North and South poles of orders $|n_1|/\text{gcd}(n_1,n_2)$ and $|n_2|/\text{gcd}(n_1,n_2)$. In the particular case $n_1=n_2\,\equiv\,\epsilon\,n$, the geometry of $\cD_1$ is simply $S^1\times S^2$, and the only source of orbifold singularities is the normal space $\cN\cD_1\cong\bC/\bZ_n$.

\subsection{Gauge fields in the presence of orbifold singularities}
\label{sec:gauge_fields}

In this section we describe the regularity conditions for the gauge fields in a gauge patch around $L_a$, and the rules to glue the patches together.
We will define integers $s^I_a$ that describe the gauge topology of the solution, and can be interpreted as either magnetic fluxes or flat connection parameters depending on whether $\cD_a$ is a bubble bolt or a horizon bolt.
A simple way to deal with gauge fields in the presence of orbifold singularities is to follow the approach of \cite{Ferrero:2021etw}: first one defines a U(1)-principal orbibundle over $U_{(a)}$, then a generic regular gauge field on $U_{(a)}$ can easily be found by writing a metric on the orbibundle and identifying the gauge field with the Kaluza-Klein vector arising from dimensional reduction along the U$(1)$ fibre.

\subsubsection{Regular gauge fields from U(1)-principal orbibundles}
\label{sec:regular_gauge}

Using the same notation as in section \ref{sec:orbifold_singularity}, let $U_{(a)}$ be a connected $\bT$-invariant open set around $L_a$ which does not intersect the bolt $\cD_b$ for $b\notin\{a-1,a\}$, and let $\wt U_{(a)}$ be its $d_a$-fold cover without orbifold singularities. We will now describe the regularity conditions for a gauge field in $U_{(a)}$.

A U$(1)$-principal orbibundle $P_{(a)}$ over $U_{(a)}$ is constructed as follows: 
\begin{equation}
    P_{(a)}=\left(\wt U_{(a)}\times \text{U}(1)\right)\big/\,\Gamma_a\:.
\end{equation}
The action of $\Gamma_a$ on U$(1)$ is determined by a choice of homomorphism
\begin{equation}\label{eq:GammaU1action}
	\Gamma_a\ni\big[(u_0,u_1,u_2)\big]\,\longmapsto\,\exp\big(2\pi\ii\,u\cdot h_a\big)\in\text{U}(1)\:,
\end{equation}
where
\begin{equation}
    h_a\,\in\,\Lambda_a^*\,\equiv\,\big\{y\in\bR^3\:\big|\:y\cdot x\in\bZ\:,\:\forall x\in\Lambda_a\big\}
\end{equation}
is an element of the lattice $\Lambda_a^*$ dual to $\Lambda_a$, 
so that shifting the representative $(u_0,u_1,u_2)$ by an element of $\Lambda_a$ does not change $\exp(2\pi\ii\,u\cdot h_a)$.
The choice of $h_a$ only matters modulo $\bZ^3$, which only gives $d_a$ inequivalent values for $h_a$ (corresponding to the elements of $\Lambda_a^*/\mathbb Z^3$) and therefore $d_a$ inequivalent orbibundles.

A gauge field $A_{(a)}$ on $U_{(a)}$ defines a connection on $P_{(a)}$ if it can be written as
\begin{equation}
\label{gauge_for_P_a}
	A_{(a)}=\wt A_{(a)}+h_a\cdot\dd\phi\:,
\end{equation}
where $\wt A_{(a)}$ is a one-form that admits a smooth lift on $\wt U_{(a)}$, while the $h_a\cdot\dd\phi$ term is an orbifold flat connection
that is generically singular at $L_a$ (and possibly at $\cD_a$, $\cD_{a-1}$ too)
and cannot be removed by a gauge transformation, which may only shift $h_a$ by a vector in the $\bZ^3$ lattice.
Indeed, the value of $h_a$ modulo $\bZ^3$ determines the topology of the orbibundle $P_{(a)}$,
it is part of the topological data associated to  the gauge field and it cannot be gauged away.
A simple way to see that \eqref{gauge_for_P_a} must hold is to follow the approach of \cite{Ferrero:2021etw}
and observe that since $\wt A_{(a)}$ has smooth lift on $\wt U_{(a)}$ (obtained by replacing $\phi\to\wt\phi$), 
a smooth metric on $\wt U_{(a)}\times$U(1) may be written as 
\begin{equation}
	ds^2_{\,\wt U_{(a)}\times\text{U(1)}}=\big(\dd\chi+\wt A_{(a)}\big)^2+\wt g=\big(\dd\chi-h_a\cdot\dd\wt\phi+A_{(a)}\big)^2+\wt g\:,
\end{equation}
where $\chi\sim\chi+2\pi$ is a coordinate on U$(1)$, i.e. ${\rm e}^{\ii \chi}\in {\rm U}(1)$, and $\wt g$ is the smooth $\bT$-invariant metric on $\wt U_{(a)}$.
If we define $\psi=\chi-h_a\cdot\wt\phi$, then $\psi$ is invariant under the action of $\Gamma_a$ on $\wt U_{(a)}\times$U(1),
since the element $[u]\in\Gamma_a$ sends $\chi\mapsto\chi+2\pi\,u\cdot h_a$ (as follows from \eqref{eq:GammaU1action}), while $\wt\phi_i\mapsto\wt\phi_i+2\pi\,u_i$.
Furthermore, $\psi\sim\psi+2\pi$ on the quotient $P_{(a)}=(\wt U_{(a)}\times \text{U}(1))/\Gamma_a$, and the metric on $P_{(a)}$ reads
\begin{equation}
	ds^2_{P_{(a)}}=\big(\dd\psi+A_{(a)}\big)^2+g\:,
\end{equation}
where $g$ is the orbifold metric on $U_{(a)}$. This leads to the identification of $A_{(a)}$, defined as in \eqref{gauge_for_P_a}, with the local connection one-form
on $U_{(a)}$, or in physics terms a U(1) gauge field.
The requirement that $\wt A^I_{(a)}$ lifts to a smooth one-form on $\wt U_{(a)}$, yields
\begin{equation}
    \iota_{V^a}\wt A^I_{(a)} \big|_{{\cal D}_{a}}  = \iota_{V^{a-1}}\wt A^I_{(a)} \big|_{{\cal D}_{a-1}}=0\,,
\end{equation}
since $V^a$ and $V^{a-1}$ vanish on $\wt {\cal D}_a$ and $\wt {\cal D}_{a-1}$, respectively. From this observation, and using \eqref{gauge_for_P_a}, we find that the regularity conditions\footnote{Notice that for orbifold geometries regularity and smoothness do not necessarily coincide. Here, regularity means that the gauge fields serve as well-defined connections on the orbibundle.} for $A^I_{(a)}$ at the bolts $\cD_{a-1}$ and $\cD_a$ can be written as
\begin{equation}
\label{gauge_filed_regularity}
	\frac{1}{\kappa}\iota_{V^a}\,A^I_{(a)}\,\big|_{\cD_a}=h^I_a\cdot V^a\:,\qquad \frac{1}{\kappa}\iota_{V^{a-1}}\,A^I_{(a)}\,\big|_{\cD_{a-1}}= h^I_a\cdot V^{a-1}\:.
\end{equation}
Notice the normalization: in the conventions we will use below, the gauge fields $A^I_{(a)}$ on the patch $U_{(a)}$ are normalized so that $\kappa^{-1}A^I_{(a)}$ gives a U(1) connection such that
\begin{equation}\label{eq:gaugeforPawithk}
    A_{(a)}^I = \wt A_{(a)}^I + \kappa \,h_a^I \cdot \diff\phi\,.
\end{equation} 
The right-hand sides of \eqref{gauge_filed_regularity} are integers since $h^I_a\in\Lambda_a^*$, but generically no gauge transformation can set them to zero when $h_a^I\notin \mathbb Z^3$. 

Finally, since the solutions that we are interested in have $\bT=\text U(1)^3$ symmetry, without loss of generality we can work with a $\bT$-invariant gauge and impose
\begin{equation}
    \cL_{\partial_{\phi_i}}A^I_{(a)}=0\:,\qquad i=0,1,2\:.
\end{equation}


\subsubsection{Magnetic fluxes, flat connections, thermodynamic potentials}

\begin{figure}[t]
\centering
\definecolor{patchred}{RGB}{185,30,40}
\begin{tikzpicture}[scale=1.15,
    bolt/.style={line width=0.9pt, black},
    iface/.style={densely dashed, line width=0.7pt, patchred},
    plabel/.style={patchred},
    nut/.style={circle, fill=black, inner sep=1.4pt}]

  \coordinate (BL) at (-3.4,3.6);
  \coordinate (BR) at ( 3.4,3.6);
  \coordinate (L1) at (-2.3,1.1);
  \coordinate (L2) at ( 0,0);
  \coordinate (L3) at ( 2.3,1.1);
  \coordinate (C)  at ( 0,2.25);

  \draw[line width=0.9pt, teal] (BL) -- (BR)
     node[midway, above=1pt, teal] {$\:\partial M\cong S^1\times S^3$};

  \draw[bolt] (BL) -- (L1) -- (L2) -- (L3) -- (BR);
  \node[left=4pt]        at ($(BL)!0.5!(L1)$) {$\cD_0$};
  \node[below left=1pt]  at ($(L1)!0.5!(L2)$) {$\cD_1$};
  \node[below right=1pt] at ($(L2)!0.5!(L3)$) {$\cD_2$};
  \node[right=4pt]       at ($(BR)!0.5!(L3)$) {$\cD_3$};

  \foreach \p in {($(BL)!0.55!(L1)$), ($(L1)!0.5!(L2)$), ($(L2)!0.5!(L3)$), ($(BR)!0.55!(L3)$)}
     \draw[iface] (C) -- \p;
  \fill[patchred] (C) circle (2pt);

  \node[plabel] at ( 0,2.94)     {$U_{(0)}$};
  \node[plabel] at (-1.45,1.61)  {$U_{(1)}$};
  \node[plabel] at ( 0,0.93)     {$U_{(2)}$};
  \node[plabel] at ( 1.45,1.61)  {$U_{(3)}$};

  \foreach \L in {L1,L2,L3} \node[nut] at (\L) {};
  \node[left=3pt]  at (L1) {$L_1$};
  \node[below=3pt] at (L2) {$L_2$};
  \node[right=3pt] at (L3) {$L_3$};
\end{tikzpicture}
\caption{\it Schematic picture for the gauge patches $U_{(a)}$ for a solution with two compact bolts $\cD_1$, $\cD_2$. In this diagram the angular coordinates $\phi_0,\phi_1,\phi_2$ are not drawn, making the bolts $\cD_a$ lines and the $\bT$-invariant circles $L_a$ points. The boundary $\partial M$ is also a line. Red dashed lines indicate the interfaces at the transition between two gauge patches $U_{(a-1)}$, $U_{(a)}$.}
\label{fig:patches}
\end{figure}
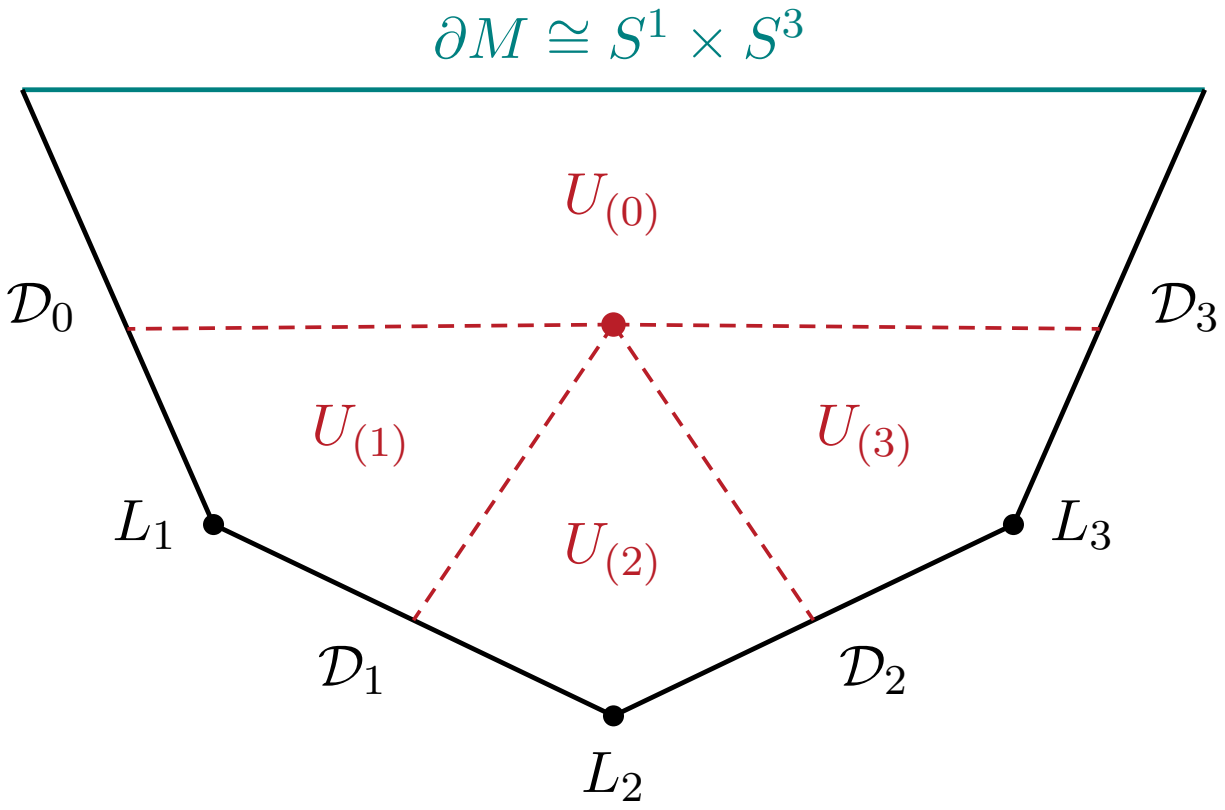

In the previous section we derived the regularity conditions for the gauge field $A^I_{(a)}$ in the patch $U_{(a)}$ around $L_a$.
Now let us partition the entire solution into patches $\{U_{(a)}\}_{a=1}^d$ of this type, with an additional patch $U_{(0)}$ that covers the boundary $\partial M$ but does not intersect any of the compact bolts, as outlined schematically in figure \ref{fig:patches}. At the transition between two patches $U_{(a)}$ and $U_{(a+1)}$, the gauges $A^I_{(a)}$ and $A^I_{(a+1)}$ differ by a gauge transformation.
We will spell out which are the admissible gauge transformations and what the implications are for the magnetic fluxes and flat connections of the solution.
In the process, we will make use of constraints imposed by supersymmetry and discuss their implications.

For the supersymmetric 5D saddles of interest, we define the one-form $\eta^I_{(a)}$ in each patch $U_{(a)}$ as follows:
\begin{equation}
\label{eta_def}
	\eta^I_{(a)}=X^I e^0-A^I_{(a)}+\kappa\,h_a^I\cdot\dd\phi=X^I e^0-\wt A^I_{(a)}\:,
\end{equation}
where $f$, $X^I$, and $e^0$ have been defined in section \ref{sec:sugra}.
From the regularity condition \eqref{gauge_filed_regularity} and the assumption that $e^0$ is a smooth one-form on $M$, we find that
\begin{equation}
\label{eta_smoothness}
    \iota_{V^{a-1}}\eta^I_{(a)}\,\big|_{\cD_{a-1}}=0\:,\qquad\iota_{V^{a}}\eta^I_{(a)}\,\big|_{\cD_a}=0\:,
\end{equation}
or in other words $\eta^I_{(a)}$ is a smooth one-form in the patch $U_{(a)}$.
Since the differential of $\eta^I_{(a)}$ is a globally defined and gauge invariant two-form, we will simply write $\dd\eta^I$ instead of $\dd\eta^I_{(a)}$.
The supersymmetry constraints \eqref{SUSY_constraints_on_F} imply that $\dd\eta^I$ satisfies
\begin{equation}
\label{SUSY_constraints_on_ddeta}
    \iota_\xi\,\dd\eta^I=0\:,\qquad V_I\,\dd\eta^I=-\frac13 \cR\:.
\end{equation}
It is convenient to define a one-form $\wt\eta^I$ on $M\smallsetminus\bigcup_{a=1}^{d-1}\cD_a$ that is $\bT$-invariant, namely $\cL_{\partial_{\phi_i}}\wt\eta^I=0$  for $i=0,1,2$, and satisfies the following:
\begin{equation}
\label{wteta_def}
    \dd\wt\eta^I=\dd\eta^I\:,\qquad\iota_\xi\wt\eta^I=0\:,\qquad\iota_{V^0}\wt\eta^I\,\big|_{\cD_0}=0\:,\qquad\iota_{V^d}\wt\eta^I\,\big|_{\cD_d}=0\:.
\end{equation}
Then the condition $\iota_\xi\,\dd\eta^I=0$, together with the fact that all objects of interest vanish under $\cL_\xi$, implies that
\begin{equation}
\label{eta_vs_wteta}
	\eta^I_{(a)}=\wt\eta^I+\nu^I_{a}\cdot\dd\phi\:,
\end{equation}
for some constants $\nu^I_a\in\bC^3$. The smoothness condition \eqref{eta_smoothness} for $\eta^I_{(a)}$ implies that
\begin{equation}
\label{gauge_regularity}
	V^{a}\cdot\nu^I_a=-\iota_{V^{a}}\wt\eta^I\,\big|_{\cD_{a}}\,\equiv\,\frac{\kappa}{2\pi\ii}\,\varphi^I_{a}\:,\qquad
		V^{a-1}\cdot\nu^I_a=-\iota_{V^{a-1}}\wt\eta^I\,\big|_{\cD_{a-1}}\,\equiv\,\frac{\kappa}{2\pi\ii}\,\varphi^I_{a-1}\:.
\end{equation}
Using the exact same argument as in section 4.4 of \cite{Colombo:2025yqy}, the $\varphi^I_{a}$ correspond to the thermodynamic potentials defined as follows:
\begin{equation}
\label{varphi_def}
    \varphi^I_a=\beta\big(\Phi_{\cD_a}^I-\kappa^{-1}\,V^a_0\bar X^I\big)\:,
\end{equation}
where the potentials $\Phi_{\cD_a}^I$ are given by the gauge-invariant combination~\cite{Kunduri:2013vka}
\begin{equation}
    \Phi_{\cD_a}^I=\frac{2\pi\ii}{\beta\kappa}\,\Big(\iota_{V^a}A^I\,\big|_{\cD_a}-\iota_{V^a}A^I\,\big|_{\partial M}\Big)\:,
\end{equation}
being $A^I$ any $\bT$-invariant one-form on $M\smallsetminus\bigcup_{a=1}^{d-1}\cD_a$ such that $\dd A^I=F^I$.
Notice that from this definition one always finds $\varphi^I_0=\varphi^I_d=0$, consistent with \eqref{gauge_regularity} and \eqref{wteta_def}.
For (complex) Euclidean saddles obtained as the analytic continuation of (real) Lorentzian solutions, in the $\beta\to\infty$ extremal limit the potentials $\varphi^I_a$ stay finite and generically nonzero. The definition \eqref{varphi_def} extends the one first introduced in \cite{Silva:2006xv,Cabo-Bizet:2018ehj,Cassani:2019mms} and is valid for both horizon and bubble bolts (see also~\cite{Cassani:2025iix} for the asymptotically flat analogue).

The regularity conditions \eqref{gauge_regularity} are not the only ones that the gauge constants $\nu^I_a\in\bC^3$ must satisfy, we also have to impose that the gauge shifts between patches are properly quantized. The gauge transformation between the gauge $A^I_{(a-1)}$ in the patch $U_{(a-1)}$ and the gauge $A^I_{(a)}$ in the patch $U_{(a)}$ must be a closed form with integral periods on the torus of coordinates $(\phi_0,\phi_1,\phi_2)$, times $\kappa$, which leads to the following condition:
\begin{equation}
\label{proper_gauge_shift}
	(\nu^I_{a}-\kappa\,h^I_{a})-(\nu^I_{a-1}-\kappa\,h^I_{a-1})\in\kappa\,\bZ^3\:,
\end{equation}
with $h^I_0\,\equiv\,0$. These quantization relations can be obtained for all $a=1,...,d$ by imposing
\begin{equation}
\label{orbifold_quantization}
	\nu_a^I-\nu_0^I\:\in\:\kappa\,\Lambda_a^*\qquad\forall\,a\:,
\end{equation}
and all the possible assignments of $h^I_a\in\Lambda_a^*$ correspond to different possible solutions of \eqref{orbifold_quantization}.
For this reason we will no longer write the $h^I_a$ explicitly, we will instead impose the condition \eqref{orbifold_quantization} that contains them implicitly.
If we contract \eqref{orbifold_quantization} with $V^a$ and use that $V^a\cdot(\kappa\,\Lambda_a^*)\in \kappa\,\bZ$,
we find that it is always possible to define an integer $s^I_a$ such that 
\begin{equation}
\label{s_a_def}
	V^a_0\,\varphi^I-\varphi_a^I=2\pi\ii\,s_a^I\:,\qquad s_a^I\in\bZ\:,\qquad a=1,\ldots,d-1\:,
\end{equation}
where the holonomy $\varphi^I$ is defined so that the boundary gauge is
\begin{equation}
\label{bdy_patch}
	\nu^I_0=\Big(\frac{\kappa}{2\pi\ii}\,\varphi^I,\,0,\,0\Big)\:.
\end{equation}
Large gauge transformations at the boundary correspond to shifting the $\varphi^I$ by integer multiples of $2\pi\ii$.
Such large gauge transformations may change the periodicity of the boundary Killing spinor around the Euclidean time circle. Consequently, when this periodicity is fixed, only a subset of these transformations is allowed, as we will discuss below.

The integers $s^I_a$ encode the magnetic fluxes and discrete flat connections of the solution.
In particular, the magnetic fluxes are given by the integrals of the field strengths $F^I$ over the two-cycles of the geometry. As discussed in \cite{Colombo:2025yqy}, when the geometry is a smooth manifold, the (homology classes of these) two-cycles are in one-to-one correspondence with integer relations among the fan vectors of the form%
\footnote{We are excluding torsion two-cycles which cannot support magnetic fluxes. This exclusion will always be implicit in the rest of this paper.}
$$
\gamma_0\,V^0+\ldots+\gamma_d\,V^d=0 \,,\qquad (\gamma_0,\ldots,\gamma_d)\in\bZ^{d+1}\,.
$$
Then, the magnetic flux of $F^I$ on this two-cycle is shown to be proportional to $\sum_{a=1}^{d-1}\gamma_a s_a^I$. In the presence of orbifold singularities, one may also consider orbifold two-cycles admitting finite covers by smooth two-cycles constructed as above. The corresponding magnetic fluxes are divided by a suitable integer and may therefore take rational values. We will not discuss a general geometric classification of the two-cycles in the presence of orbifold singularities in this paper; instead, we will simply explain what the two-cycles and the respective magnetic fluxes are for each example we consider below.

When $\fkt =\text{gcd}(V^1_0,\ldots,V^{d-1}_0)>1$, the integers $s^I_a$ contain additional information that is not directly associated with a magnetic flux. This is a discrete flat connection parameter, defined as 
\begin{equation}
\label{discrete_flat_connection}
    \fkc_1\,s^I_1+\ldots+\fkc_{d-1}\,s^I_{d-1}\mod\fkt\,,
\end{equation}
where the integers $\fkc_a$ satisfy the condition $\fkc_1\,V^1_0+\ldots+\fkc_{d-1}V^{d-1}_0=\fkt\,$, and exist by B\'ezout's lemma.%
\footnote{Linear combinations of the form $\fkc_1\,s^I_1+\ldots+\fkc_{d-1}\,s^I_{d-1}$ are not associated with a magnetic flux, since there are no $(\gamma_0,\ldots,\gamma_d)\in\bZ^{d+1}$ such that $\gamma_0\,V^0+\ldots+\gamma_d\,V^d=0$ and $(\gamma_1,\ldots,\gamma_{d-1})$ is proportional to $(\fkc_1,\ldots,\fkc_{d-1})$. For a different choice of integers $\fkc_a'$ that satisfy the condition $\fkc_1'\,V^1_0+\ldots+\fkc_{d-1}'V^{d-1}_0=\fkt$, the difference $(\fkc_1\,s^I_1+\ldots+\fkc_{d-1}\,s^I_{d-1})-(\fkc'_1\,s^I_1+\ldots+\fkc'_{d-1}\,s^I_{d-1})$ would be proportional to a magnetic flux, since $\gamma_0\,V^0+\ldots+\gamma_d\,V^d=0$ for $\gamma_a=\fkc_a-\fkc'_a$ when $a=1,\ldots,d-1$ and appropriately chosen $\gamma_0,\gamma_d$. Lastly, $\fkc_1\,s^I_1+\ldots+\fkc_{d-1}\,s^I_{d-1}$ can be shifted by any integer multiple of $\fkt$ by shifting the $\varphi^I$ by an integer multiple of $2\pi\ii$, so the parameter $\fkc_1\,s^I_1+\ldots+\fkc_{d-1}\,s^I_{d-1}$ matters only modulo $\fkt$.}

\subsubsection{Thermodynamic constraint and Killing spinor periodicity}
\label{sec:spinor_constraints}

The relation \eqref{SUSY_constraints_on_ddeta} that connects the Ricci form $\cR$ with the linear combination $V_I\dd\eta^I$ leads to constraints on the thermodynamic potentials and fluxes \cite{Colombo:2025yqy}. The argument of \cite{Colombo:2025yqy} extends trivially to the 5D geometries with orbifold singularities that we are considering in this paper, 
and the end result is
\begin{equation}
\label{thermodynamic_constraint_1}
    3\kappa\,V_I\,\varphi^I_a=V^a_0\,(\omega_1+\omega_2)-2\pi\ii\,(1-V^a_1-V^a_2)\:,\qquad a=1,\ldots,d-1\:,
\end{equation}
where we recall that $\omega_{1,2}$ are components of the supersymmetric Killing vector $\xi$ as in \eqref{xi_explicit}.
We can also rewrite the above constraint in terms of $\varphi^I$ and $s^I_a$ by substituting \eqref{s_a_def} and obtaining
\begin{equation}
\label{thermodynamic_constraint_2}
    V^a_0\,\big(3\kappa\,V_I\,\varphi^I-\omega_1-\omega_2\big)=2\pi\ii\,\big(3\kappa\,V_I\,s^I_a+V^a_1+V^a_2-1\big)\:,\qquad a=1,\ldots,d-1\:.
\end{equation}
Notice that for a bubble bolt $\cD_a$ we have $V^a_0=0$ and the above becomes a simple constraint on the magnetic fluxes, $3\kappa\,V_I\,s^I_a=1-V^a_1-V^a_2$.

The relation between the thermodynamic constraints and the regularity conditions for the Killing spinor was first observed for supersymmetric black holes with a single horizon bolt in \cite{Cabo-Bizet:2018ehj}, and subsequently extended to their orbifolds~\cite{Aharony:2021zkr}. Here, we generalize this observation to geometries with an arbitrary number of bolts, including both horizon and bubble bolts, as well as possible orbifold singularities. In particular, we provide an alternative derivation of \eqref{thermodynamic_constraint_1} from the regularity conditions on the Killing spinor, which is charged under the linear combination of gauge fields $3V_IA^I$ (with charge $-1/2$) so its value is sensitive to gauge choice of the $A^I$.

In each patch $U_{(a)}$, let us denote with $\varepsilon_{(a)}$ the value of the Killing spinor relative to the (non-physical%
\footnote{As per the discussion of section \ref{sec:regular_gauge}, $\wt A^I_{(a)}$ does not define a connection on the same orbibundle as the connection $A^I_{(a)}$ that actually determines the solution. Nonetheless, $\wt A^I_{(a)}$ and $\varepsilon_{(a)}$ are well defined objects that are convenient to work with.}%
) gauge $$\wt A^I_{(a)}=A^I_{(a)}-\kappa\,h_a^I\cdot\dd\phi= X^Ie^0-\wt\eta^I-\nu_a^I\cdot\dd\phi\,.$$
Let us denote by $c^{(a)}_K$ the charge of $\varepsilon_{(a)}$ under a rotation generated by a Killing vector $K$,%
\footnote{By standard arguments, such $c^{(a)}_K$ must exist, since we are working in a gauge where $\cL_K\wt A^I_{(a)}=0$, which makes the Killing spinor equations invariant under $\cL_K$, and without loss of generality one can demand that $\cL_K\varepsilon_{(a)}=\ii\,c^{(a)}_K\,\varepsilon_{(a)}$ for some $c^{(a)}_K$. Furthermore, one can also argue that the Killing spinor is always nowhere vanishing, which also implies that its charge under a rotation that fixes a bolt can only be $\pm1/2$. See \cite{Ferrero:2021etw} for a more detailed explanation of these statements and a discussion of Killing spinors on spaces with orbifold singularities.}
\begin{equation}
    \cL_K\varepsilon_{(a)}=\ii\,c^{(a)}_K\,\varepsilon_{(a)}\:.
\end{equation}
The $c^{(a)}_K$ must be linear with respect to $K$, and since, using \eqref{eta_vs_wteta}, 
\begin{equation}
    3V_I\wt A^I_{(a)}-3V_I\wt A^I_{(a-1)}=3V_I(\nu^I_{a-1}-\nu^I_a)\cdot\dd\phi\,,
\end{equation}
their value in adjacent patches is related by
\begin{equation}
\label{spinor_charge_gauge_shift}
    \varepsilon_{(a)}=e^{\frac{3\ii}2V_I(\nu^I_a-\,\nu^I_{a-1})\,\cdot\,\phi}\:\varepsilon_{(a-1)}\quad\implies\quad c^{(a)}_K=c^{(a-1)}_K+\frac32\,V_I\,K\cdot(\nu^I_a-\nu^I_{a-1})\:.
\end{equation}
Since $\wt A^I_{(a)}$ has a smooth lift on $\wt U_{(a)}$, so does the spinor $\varepsilon_{(a)}$, which must then have charge $\pm1/2$ with respect to rotations generated by either $V^{a-1}$ or $V^a$. As observed around \eqref{bolt_isotropy}, we have not chosen a convention for sign of the vectors $V^a$ of the fan. We will fix it now by requiring that these charges are all $-1/2$,
\begin{equation}
\label{spinor_charge_V}
    c_{V^{a-1}}^{(a)}=c^{(a)}_{V^a}=-\frac12\:,\qquad a=0,\ldots,d\:,
\end{equation}
which is consistent with \eqref{spinor_charge_gauge_shift} since $V^{a-1}\cdot(\nu^I_a-\nu^I_{a-1})=0$. Notice that we are using a cyclic convention for the index $a$, namely $a=-1$ and $a=d+1$ are defined to be the same as $a=d$ and $a=0$ respectively.

In any contractible open set $U\subset M\smallsetminus\bigcup_{a=1}^{d-1}\cD_a$, we can also consider the ``supersymmetric'' gauge $A^I= X^I e^0-\wt\eta^I = \wt A^I_{(a)}  + \nu_a^I \cdot \diff\phi$, which is the same gauge used in \cite{Gutowski:2004yv,Gutowski:2005id}, and denote with $\varepsilon$ the Killing spinor in this gauge.
As shown in \cite{Gutowski:2004yv,Gutowski:2005id}, the Killing spinor $\varepsilon$ in this gauge is invariant under the supersymmetric Killing vector $\xi$, so we have
\begin{equation}
\label{spinor_charge_xi}
    0=\cL_\xi\varepsilon=\cL_\xi\Big(e^{-\frac{3\ii}2V_I\,\nu^I_a\,\cdot\,\phi}\:\varepsilon_{(a)}\Big)\quad\implies\quad c^{(a)}_\xi=\frac32\,V_I\,\xi\cdot\nu^I_a\:.
\end{equation}
We can combine \eqref{spinor_charge_V} and \eqref{spinor_charge_xi} to fully determine $c_K^{(a)}$,\footnote{Since $V^{a-1}$, $V^a$ and $\xi$ form a suitable basis for each $a=0,...,d$, one may express $K$ as the linear combination
$$
K = \frac{{\rm det}\left( K, V^{a}, \xi\right)}{{\rm det}\left( V^{a-1}, V^a, \xi\right)} V^{a-1} - \frac{{\rm det}\left( K, V^{a-1}, \xi\right)}{{\rm det}\left( V^{a-1}, V^a, \xi\right)} V^a + \frac{{\rm det}\left( K, V^{a-1}, V^a\right)}{{\rm det}\left( V^{a-1}, V^a, \xi\right)} \xi\,.
$$
Then, Eq.~\eqref{spinor_charge_general} follows by linearity of $c_K^{(a)}$ in $K$.}
\begin{equation}
\label{spinor_charge_general}
    c_K^{(a)}=\frac{3V_I\,\xi\cdot\nu^I_a\:\det(K,V^{a-1},V^a)+\det(K,\xi,V^a-V^{a-1})}{2\,\det(\xi,V^{a-1},V^a)}\:,\qquad a=0,\ldots,d\:,
\end{equation}
where by convention we use the same letter for a Killing vector and its $\bC^3$ vector of components with respect to the $\partial_{\phi_0},\partial_{\phi_1},\partial_{\phi_2}$ basis, and the above determinant formula should use the latter.

It is of particular interest the periodicity of the boundary Killing spinor $\varepsilon_{(0)}$ around the asymptotic $S^1$, for which \eqref{spinor_charge_general} gives
\begin{equation}
    c^{(0)}_{\partial_{\phi_0}}=\frac{3\kappa\,V_I\,\varphi^I-\omega_1-\omega_2}{4\pi\ii}\quad\implies\quad\varepsilon_{(0)}\big|_{\phi_0+2\pi}={\rm e}^{2\pi\ii\,c^{(0)}_{\partial_{\phi_0}}}\:\varepsilon_{(0)}\big|_{\phi_0}={\rm e}^{\frac12(3\kappa\,V_I\,\varphi^I-\omega_1-\omega_2)}\:\varepsilon_{(0)}\big|_{\phi_0}\:,
\end{equation}
where we have used the expressions \eqref{xi_explicit} and \eqref{bdy_patch} for $\xi$ and $\nu^I_0$. Since a well-defined spinor must be either periodic or antiperiodic around the asymptotic $S^1$, there must exist an integer $n_0\in\bZ$ such that
\begin{equation}
\label{n_0_sugra}
    3\kappa\,V_I\,\varphi^I-\omega_1-\omega_2=2\pi\ii\,n_0\:,
\end{equation}
and even values of $n_0$ correspond to periodic spinors, while odd values correspond to antiperiodic spinors. The value of $n_0$, modulo $2$, specifies the choice of supersymmetric boundary conditions for the Killing spinor. When this choice of boundary conditions is fixed, only a subset of the large gauge transformations that shift $\varphi^I$ by a multiple of $2\pi\ii$ is allowed.

Let us finally derive the constraint \eqref{thermodynamic_constraint_1}. From \eqref{spinor_charge_general}, \eqref{xi_explicit} and \eqref{bdy_patch} we find
\begin{equation}
\label{c^0_K}
    c^{(0)}_{K}=\frac12\big(n_0\,K_0-K_1-K_2\big)\:,
\end{equation}
for any Killing vector $K$ with components $K_i$, where $n_0$ is defined by \eqref{n_0_sugra}. Then we have
\begin{equation}
    -\frac12=c^{(a)}_{V^a}=c^{(0)}_{V^a}+\frac32\,V_I\,V^a\cdot(\nu^I_a-\nu^I_0)=\frac12\big(n_0\,V^a_0-V^a_1-V^a_2\big)+\frac{3\kappa\,V_I(\varphi^I_a-V^a_0\varphi^I)}{4\pi\ii}\:,
\end{equation}
where we have used \eqref{spinor_charge_gauge_shift}, \eqref{gauge_regularity} and \eqref{bdy_patch}. After substituting the definition \eqref{n_0_sugra} of $n_0$ the above equation gives the constraint \eqref{thermodynamic_constraint_1}.

To summarize, we have shown that the regularity of the Killing spinor leads to Eq.~\eqref{n_0_sugra}, which constrains the chemical potentials specifying the boundary conditions of the solution, and Eq.~\eqref{thermodynamic_constraint_1}, which also involves the discrete data characterizing the bulk topology and gauge fields. Combining these two constraints, we can obtain a relation involving only the discrete data,
\begin{equation}\label{eq:thermodynamic_int_constraint}
    V_0^a n_0 = 3\kappa V_I\,s^I_a + V_1^a + V_2^a -1\,,\qquad a= 1,...,d-1\,.
\end{equation}


\subsubsection{Gauge invariance}
\label{sec:gauge_invariance}

Beyond $\varphi^I$ and the integers $s_a^I$, the solution to the quantization and regularity conditions \eqref{orbifold_quantization} and \eqref{gauge_regularity}
has some residual ambiguity. In the examples below, we will parametrize this ambiguity by introducing certain integers, denoted by $\fkm^I_a$,\footnote{These correspond to the gauge choices denoted by $m_a^I$ in~\cite{Colombo:2025yqy}.} in the solution for the general gauge constants $\nu^I_a$.
Unlike in \cite{Colombo:2025yqy}, we will not take the $\fkm^I_a$ to be completely arbitrary:
the gauge invariance of the on shell action computed in \cite{Colombo:2025yqy} is equivalent to the statement that the on shell action does not
depend on the $\fkm^I_a$ modulo $2\pi\ii\,\bZ$, and it was proven by invoking the Chern-Simons level quantization condition $(\pi\kappa^3/24G_5)\,C_{IJK}\in\bZ$.
This quantization condition is, however, too restrictive for the purposes of this paper, but we can address this issue by imposing an additional condition on the 5D solution: that the 5D geometry $M$ can extend smoothly to a 6D manifold $\overline M$, with the 5D geometry $M$ contained in its boundary, and that the 5D gauge fields can be extended to 6D gauge fields without additional patches.
The interface terms in the on shell action computed in \cite{Colombo:2025yqy} were derived using a similar assumption.

We will discuss more in detail in section \ref{sec:CS_OSA} how the choice of $\overline M$ relates to the definition of Chern-Simons action.
Pragmatically, for the solutions of interest in this paper we can consider a 6D geometry with a single extra vector in the fan, which we will call
$W=(W_0,W_1,W_2)\in\bZ^3$. This corresponds to a choice of blow-up resolution equivalent to filling the orbits of $W$ with a disk.
We will then demand that all gauge patches are regular where the action of $W$ degenerates, and since the orbits of $W$ become contractible in each extended patch (and within their overlaps), smoothness of the 6D extension of $\wt A^I_{(a)}-\wt A^I_{(0)}=(\nu^I_0-\nu^I_a)\cdot\dd\phi$ requires 
\begin{equation}
\label{W_condition}
	W\cdot\nu^I_a=W\cdot\nu^I_0=\frac{\kappa\,W_0}{2\pi\ii}\,\varphi^I\:,\qquad\forall\,a\:,
\end{equation}
which relates the gauge ambiguity encoded in the integers $\fkm^I_a$ to the components of $W$ and the $s_a^I$. Relating the gauge ambiguity to a choice of blow-up resolution in 6D is similar to the construction of \cite{BenettiGenolini:2025icr,BenettiGenolini:2026cdw}.
We will also impose that the spin$^c$ structure of $M$ can be extended to $\overline M$.%
\footnote{This condition that we impose is weaker than the condition imposed in \cite{BenettiGenolini:2026cdw}, where they ask that $\overline M$ is a spin manifold, which also restricts $M$ to be spin. This is too restrictive for our purposes: in our setup, the condition for admitting a spin structure is translated into the existence of $\lambda\in\{0,1\}$ such that
$$
\lambda V^a_0 + V_1^a + V_2^a = 1 \mod 2\,,\quad \forall a=1,...,d-1\,.
$$
For the topological soliton geometries with a single $V^1=(0,n_1,n_2)$ bubble that we are interested in, a spin structure exists if and only if $n_1+n_2$ is odd, which never happens when we restrict to $n_1=n_2$ to match with field theory.}
In the language of section~\ref{sec:spinor_constraints}, this happens if and only if $c^{(a)}_W\in1/2+\bZ$ for all $a$, where $c^{(a)}_W$ can be determined from formula \eqref{spinor_charge_general}.
Using \eqref{spinor_charge_gauge_shift} and \eqref{W_condition} we have $c^{(a)}_W=c^{(0)}_W$ for all $a$, and $c^{(0)}_W$ can be found with \eqref{c^0_K}. Therefore, we find that the spin$^c$ structure of $M$ can be extended to $\overline M$ if and only if
\begin{equation}
\label{W_condition_n0}
    n_0\,W_0-W_1-W_2\,\in\,2\bZ+1\:.
\end{equation}
The result for the on-shell action is then gauge invariant if the dependence on $W\in\bZ^3$ drops out modulo $2\pi\ii\,\bZ$, after using \eqref{W_condition} and \eqref{W_condition_n0}.

When $M$ is a smooth manifold, for the examples that we consider in this paper we will find that the Chern-Simons level quantization compatible with the holographic dictionary with $\cN=4$ SYM, together with \eqref{W_condition} and \eqref{W_condition_n0}, ensures that the on-shell action is gauge invariant. When $M$ has orbifold singularities, the same is not automatically true. When we will discuss the holographic match with $\cN=4$ SYM in section \ref{sec:holographicmatch}, for the topological solitons we will find that field theory inputs resolve this ambiguity completely. For orbifolded black holes it is not so simple, we will comment on possible solutions to this puzzle in section \ref{sec:holographicmatch_OBH}.


\subsubsection{Orbifolded black holes}
\label{sec:gauge_OBH}

Let us now apply the general formalism above to our main examples. First, we consider the orbifolded black holes with fan
\begin{equation}
	V^0=(0,0,1)\:,\qquad V^1=(m,r_1,r_2)\:,\qquad V^2=(0,1,0)\:,
\end{equation}
whose topology was described in section \ref{sec:OBH topology}. From the $w^a$ vectors \eqref{OBH_w} we find the dual lattices $\Lambda_a^*$
required for the quantization of the gauge shifts:%
\footnote{A generic $y=(y_0,y_1,y_2)\in\Lambda_1^*$ is found by imposing $y\cdot V^0,\,y\cdot V^1,\,y\cdot w^1\in\bZ$.
	We can always expand $y$ as $y=\alpha\,(r_1,-m,0)+\beta\,(w^1_1,-w^1_0,0)+\gamma\,(0,0,1)$, and using \eqref{OBH_bezout}
	the conditions to be imposed read $\gamma\in\bZ$ and $\beta,\alpha\in\frac1{\text{gcd}(m,r_1)}\,\bZ$ respectively,
	leading to the expression for $\Lambda_1^*$ in \eqref{OBH_dual_lattices}. Then $\Lambda_2^*$ can be found in a similar way.}
\begin{equation}
\label{OBH_dual_lattices}
	\Lambda_1^*\,=\,\bZ^3+\big(w^1_1,-w^1_0,0\big)\frac1{\text{gcd}(m,r_1)}\,\bZ\:,\qquad
	\Lambda_2^*\,=\,\bZ^3+\big(w^2_2,0,-w^2_0\big)\frac1{\text{gcd}(m,r_2)}\,\bZ\:,
\end{equation}
where we recall that the coprime pairs of integers $w^1_0,w^1_1$ and $w^2_0,w^2_2$ are defined by \eqref{OBH_bezout},
and $\text{gcd}(m,r_1),\:\text{gcd}(m,r_2)$ are the orders of the orbifold singularity at $L_1$ and $L_2$.
Then, starting from the expression \eqref{bdy_patch} for the gauge in the boundary patch, we can determine the gauges in the other patches
by imposing the gauge shift quantization conditions \eqref{orbifold_quantization},
\begin{equation}
	\nu^I_1-\nu^I_0\:\in\:\kappa\,\Lambda_1^*\:,\qquad\nu^I_2-\nu^I_0\:\in\:\kappa\,\Lambda_2^*\:,
\end{equation}
together with the regularity conditions \eqref{gauge_regularity} rewritten in terms of the integer $s^I\,\equiv\,s_1^I$ given by \eqref{s_a_def},
\begin{equation}
	V^0\cdot\nu_1^I=V^2\cdot\nu^I_2=0\:,\qquad V^1\cdot\nu^I_1=V^1\cdot\nu^I_2=\frac{\kappa}{2\pi\ii}\big(m\,\varphi^I-2\pi\ii\,s^I\big)\:.
\end{equation}
We find the following general parametrization for the gauges in each patch:
\begin{equation}
\begin{aligned}
\label{OBH_nu}
	{}&\kappa^{-1}\,\nu^I_0=\Big(\frac{\varphi^I}{2\pi\ii},\,0\,,\,0\Big)\:,\\[1mm]
	{}&\kappa^{-1}\,\nu^I_1=\Big(\frac{\varphi^I}{2\pi\ii}-\frac{w^1_1\,s^I+r_1\,\fkm^I_1}{\text{gcd}(m,r_1)}\,,
		\:\frac{w^1_0\,s^I+m\,\fkm^I_1}{\text{gcd}(m,r_1)}\,,\:0\Big)\:,\\[1mm]
	{}&\kappa^{-1}\,\nu^I_2=\Big(\frac{\varphi^I}{2\pi\ii}-\frac{w^2_2\,s^I+r_2\,\fkm^I_2}{\text{gcd}(m,r_2)}\,,\:0\,,
		\:\frac{w^2_0\,s^I+m\,\fkm^I_2}{\text{gcd}(m,r_2)}\Big)\:,
\end{aligned}
\end{equation}
where the $\fkm^I_a\in\bZ$ are the gauge choice integers.
The $\fkm^I_a\in\bZ$ are then fixed by imposing the condition \eqref{W_condition} for the regularity of the gauges on the 6D manifold
with a blow-up resolution determined by the vector $W\in\bZ^3$:
\begin{equation}
	W\cdot\nu^I_1=W\cdot\nu^I_2=\frac{\kappa\,W_0}{2\pi\ii}\,\varphi^I\:,
\end{equation}
which leads to
\begin{equation}
\label{OBH_gauge_fixing}
	\fkm^I_1=\frac{w^1_1\,W_0-w^1_0\,W_1}{m\,W_1-r_1\,W_0}\:s^I\:,\qquad
		\fkm^I_2=\frac{w^2_2\,W_0-w^2_0\,W_2}{m\,W_2-r_2\,W_0}\:s^I\:,
\end{equation}
and for generic $s^I$ we have to impose that the above proportionality constants between, $\fkm^I_1,\fkm^I_2$ and $s^I$ are integers, which restricts the allowed choices of $W$.
We should also impose the condition \eqref{W_condition_n0} for the extension of the spin$^c$ structure in 6D,
\begin{equation}\label{eq:spincOBH}
    n_0\,W_0-W_1-W_2\,\in\,2\bZ+1\:,
\end{equation}
where $n_0$ even/odd corresponds to periodic/antiperiodic Killing spinor around the asymptotic $S^1$. The integer $n_0$ also enters the constraints \eqref{n_0_sugra} and \eqref{eq:thermodynamic_int_constraint}, which now read
\begin{equation}
\label{OBH_constraints}
    3\kappa\,V_I\,\varphi^I-\omega_1-\omega_2=2\pi\ii\,n_0\:,\qquad   3\kappa\,V_I\,s^I + r_1 + r_2 -1 = m\,n_0\:.
\end{equation}
Notice that, unlike the choice of $W\in\mathbb Z^3$ which parametrizes an ambiguity, the integers $s^I$ have a clear physical interpretation, which we will briefly explain.
The solution does not have any nontrivial two-cycles, so the $s^I$ cannot be magnetic fluxes. The fact that the solution has no two-cycles is tied to the fact that there are no non-trivial vanishing linear combinations of $V^0,V^1,V^2$. More pragmatically, one can observe that the solution interpolates between the branched lens space $\cD_1$ (discussed in section \ref{sec:OBH topology}) in the bulk and the boundary $S^1\times S^3$, and neither has nontrivial two-cycles. Rather, by the same logic as \eqref{discrete_flat_connection}, each $s^I$ modulo $m$ has the interpretation of a discrete flat connection parameter for the $A^I$ gauge field associated to the orbifold fundamental group $\pi_1(M)\cong \bZ_m$.

We finally notice that, in general, the constraints in Eq.~\eqref{OBH_constraints} do not impose a restriction on the integer $n_0$, provided that the integers $m,r_1,r_2,s^I$ can be suitably chosen. In particular, they allow for $n_0=0$, in which case the chemical potentials satisfy the constraint $3\kappa V_I\varphi^I-\omega_1-\omega_2=0$ and the boundary Killing spinor is periodic around the asymptotic $S^1$.\footnote{
We may then consider a supersymmetric black hole with the same fan as that originally studied in~\cite{Cabo-Bizet:2018ehj}, corresponding to $m=1$ and $r_1=r_2=0$, but with $n_0 =0$. This would require turning on the integers $s^I$ satisfying $3\kappa V_I s^I=1$. In the STU model, where $3\kappa V_I=1$ for $I=1,2,3$, this can be satisfied, e.g., by taking $s^3=1$ and $s^1=s^2=0$. In this example, the introduction of such integer can be understood as a large gauge transformation shifting the thermodynamical potential $\varphi^3$ as $\varphi^3\to\varphi^3+2\pi\ii$. Such a transformation changes the periodicity of the boundary Killing spinor, while leaving the underlying metric and field strengths unchanged. Nonetheless, when $s^I\ne 0$ for some values of $I$, the gauge fields may not extend as globally regular one-forms, and a patchwise description may therefore be required. 
}

\subsubsection{Topological solitons}
\label{sec:gauge_TS}

Let us now consider the topological solitons with fan
\begin{equation}
	V^0=(0,0,1)\:,\qquad V^1=(0,n_1,n_2)\:,\qquad V^2=(0,1,0)\:.
\end{equation}
We discussed the topology of these solutions in section \ref{sec:TS topology}. From the expression \eqref{TS_w} of the $w^a$,
we can derive the lattices $\Lambda_a=\text{span}_{\,\bZ}(V^{a-1},V^a,w^a)$,
\begin{equation}
	\Lambda_1=\bZ\times (n_1\,\bZ)\times\bZ\:,\qquad\Lambda_2=\bZ\times\bZ\times (n_2\,\bZ)\:,
\end{equation}
and their duals
\begin{equation}
	\Lambda_1^*=\bZ\times\frac1{n_1}\,\bZ\times\bZ\:,\qquad\Lambda_2^*=\bZ\times\bZ\times\frac1{n_2}\,\bZ\:.
\end{equation}
The dual lattices give the quantization conditions for gauge shifts,
\begin{equation}
	\nu^I_1-\nu^I_0\:\in\:\kappa\,\Lambda_1^*\:,\qquad\nu^I_2-\nu^I_0\:\in\:\kappa\,\Lambda_2^*\:.
\end{equation}
Using the expression \eqref{bdy_patch} for the gauge in the boundary patch, the above quantizations,
and the regularity conditions \eqref{gauge_regularity} rewritten in terms of the integer $s^I\,\equiv\,s_1^I$ given by \eqref{s_a_def}, 
\begin{equation}
	V^0\cdot\nu_1^I=V^2\cdot\nu^I_2=0\:,\qquad V^1\cdot\nu^I_1=V^1\cdot\nu^I_2=-\kappa\,s^I\:,
\end{equation}
we find in general the following solution for the gauge patches:
\begin{equation}
\label{TS_nu}
\begin{aligned}
	{}&\kappa^{-1}\,\nu^I_0=\Big(\frac{\varphi^I}{2\pi\ii},\,0\,,\,0\Big)\:,\\[1mm]
	{}&\kappa^{-1}\,\nu^I_1=\Big(\frac{\varphi^I}{2\pi\ii}-\fkm_1^I,\,-\frac{s^I}{n_1},\,0\Big)\:,\\[1mm]
	{}&\kappa^{-1}\,\nu^I_2=\Big(\frac{\varphi^I}{2\pi\ii}-\fkm_2^I,\,0\,,\,-\frac{s^I}{n_2}\,\Big)\:,
\end{aligned}
\end{equation}
where the $\fkm^I_a\in\bZ$ are gauge choice integers.

Now let us impose the condition \eqref{W_condition} for the regularity of the gauges on the 6D geometry with the additional fan vector $W\in\bZ^3$,
\begin{equation}
	W\cdot\nu^I_1=W\cdot\nu^I_2=\frac{\kappa\,W_0}{2\pi\ii}\,\varphi^I\:,
\end{equation}
which immediately fixes
\begin{equation}
	\fkm_1^I=-\frac{W_1}{W_0}\,\frac{s^I}{n_1}\:,\qquad\fkm_2^I=-\frac{W_2}{W_0}\,\frac{s^I}{n_2}\:.
\end{equation}
At general values of the fluxes $s^I$ we are forced to set $W_1$ and $W_2$ to be multiples of $n_1\,W_0$ and $n_2\,W_0$ respectively,
or equivalently
\begin{equation}
\label{TS_gauge_fixing}
	\fkm_a^I=-\wt W_a\,s^I\:,\qquad\wt W_a\equiv \frac{W_a}{W_0\,n_a}\in\bZ\:,\qquad a=1,2\:.
\end{equation}
If we further combine \eqref{TS_gauge_fixing} with the condition \eqref{W_condition_n0} for the extension of the spin$^c$ structure in 6D, we find that there are no solutions whenever $W_0$ is even, and that the periodicity of the Killing spinor around the time circle is tied to the values of $\wt W_i$ by
\begin{equation}
\label{TS_n_W}
	n_0=1+n_1\,\wt W_1+n_2\,\wt W_2\mod2\:,
\end{equation}
with the spinor being periodic with $n_0$ even and anti-periodic with $n_0$ odd. Furthermore, $n_0$ enters the constraint \eqref{n_0_sugra} as
\begin{equation}\label{TS_constraint1}
    3\kappa\,V_I\,\varphi^I-\omega_1-\omega_2=2\pi\ii\,n_0\:,
\end{equation}
but does not enter in the constraint \eqref{eq:thermodynamic_int_constraint} for the $s^I$, which simply reads
\begin{equation}\label{TS_constraint2}
    3\kappa\,V_I\,s^I = 1 - n_1 - n_2\:.
\end{equation}

Let us conclude by remarking that the integers $s^I$ are proportional to the magnetic fluxes of the solution. The bubble bolt $\cD_1$ has the geometry of $S^1\times\text{Spindle}$, and the spindle component of $\cD_1$ gives a non-contractible two-cycle. It is easy to show that the magnetic flux is given by%
\footnote{The orbit of the Killing vector with components $(0,x_1,x_2)\in\bZ^3$ generates the equator $\cC$ of the spindle if $x_{1,2}$ are chosen so that they satisfy $n_1x_2-n_2x_1=\text{gcd}(n_1,n_2)$. Then
$$
\int_{\text{Spindle}}\!\!\!F^I=\int_{\cC}(\wt A^I_{(2)}-\wt A^I_{(1)})=2\pi\,(0,x_1,x_2)\cdot\big(\nu^I_1-\nu^I_2\big)
=2\pi\kappa\,s^I\Big(\frac{x_2}{n_2}-\frac{x_1}{n_1}\Big)=2\pi\kappa\,\frac{\gcd(n_1,n_2)}{n_1n_2}\,s^I\,.
$$}
\begin{equation}
\label{spindle_flux}
    \frac1{2\pi\kappa}\int_{\text{Spindle}\:\subset\:\cD_1}F^I\,=\,\frac{\gcd(n_1,n_2)}{n_1n_2}\,s^I\,,
\end{equation}
which is a rational number when orbifold singularities are present and an integer otherwise.

\subsection{Localization of the on-shell action}\label{sec:localization}

In this section we localize the on-shell action of Euclidean 5D supersymmetric solutions. The result, given in \eqref{eq:localizedaction_final}, is a function of the potentials $\omega_i$, $\varphi^I$ that is entirely determined by the topological data of the spacetime manifold and the gauge fields that we discussed in the previous sections.

\subsubsection{On-shell action with Chern-Simons terms}
\label{sec:CS_OSA}

Since the bosonic Lagrangian ${\cal L}[g,X^I,A^I]$ given by \eqref{bosonic_action} contains Chern-Simons terms which are not locally gauge invariant, we need to discuss how to properly define the Chern-Simons part of the action in a gauge invariant way.
As already anticipated in section \ref{sec:gauge_invariance}, in this paper we will make use of a 6D manifold $\overline M$ that contains the 5D solution $M$ in its boundary, extend the gauge fields on $M$ to $\overline M$ and define the Chern-Simons action as
\begin{equation}
\label{CS_def}
    (\text{CS})\,\equiv\,-\frac{1}{16\pi\ii\,G_5}\,\frac16\,C_{IJK}\int_MA^I\wedge F^J\wedge F^K\,\equiv\,-\frac{1}{16\pi\ii\,G_5}\,\frac16\,C_{IJK}\int_{\overline M}\overline F^I\wedge \overline F^J\wedge \overline F^K\:,
\end{equation}
where $\overline F^I$ is the field strength of the gauge field extended to the 6D $\overline M$.
When $M$ is a smooth manifold this definition ensures that the Chern-Simons action is gauge invariant modulo integer multiples of $2\pi\ii$, provided that the appropriate Chern-Simons level quantization is imposed.%
\footnote{\label{boundary_caveat}There are subtleties related to the fact that $M$ has a boundary $\partial M$ and therefore $\overline M$ has an additional boundary component other than $M$. Since $F^I|_{\partial M}=0$ at the asymptotic boundary, we may choose the $\overline F^I$ to vanish at this additional boundary component, removing this issue. Then $M$ may be treated as effectively compact for the purpose of the Chern-Simons action.}
When $M$ has orbifold singularities, either a more restrictive quantization of Chern-Simons level is imposed or there is an ambiguity in the above definition, as will be clear when we discuss the examples later.

Let us be more precise about the way we extend the gauge fields into the 6D $\overline M$.
We will denote by $\overline A^I_{(a)}$ the extension to $\overline U_{(a)}$ of the smooth local one-forms \eqref{eq:gaugeforPawithk} on $U_{(a)}$, $\wt A^I_{(a)}=A^I_{(a)}-\kappa\,h_a\cdot\dd\phi$, with 
\begin{equation}
    U_{(a)}=\overline U_{(a)}\cap M\:,\qquad\wt A^I_{(a)}=\overline A^I_{(a)}\,\big|_{U_{(a)}}\:,\qquad \overline F^I=\dd\overline A^I_{(a)}\:.
\end{equation}
We make some simplifying assumptions about the 6D geometry. First, following the same conventions as \cite{Colombo:2025yqy}, let us denote as $U_{(a,a+1)}$ the 4D interface between the patches $U_{(a)}$ and $U_{(a+1)}$ (appearing as a red dashed line in figure \ref{fig:patches}), which all intersect in the 3D locus $U_{(0,\ldots,d)}$ (corresponding to the red dot in the center of figure \ref{fig:patches}).
We choose the orientation of these interfaces so that
\begin{equation}
\label{5D_interfaces}
    \partial U_{(a)}= U_{(a,\,a+1)}-U_{(a-1,\,a)}+\delta_{a,0}\,\partial M\:,\qquad\partial U_{(a,\,a+1)}=U_{(0,\ldots,d)}\:.
\end{equation}
Then we will assume that the 6D patches $\overline U_{(a)}$ can be chosen so that $\overline M=\bigcup_{a=0}^d\overline U_{(a)}$ and%
\footnote{$\partial U_{(a)}$ should contain the additional boundary component of $\overline M$, whose contribution we can ignore as we argued in footnote \ref{boundary_caveat}.}
\begin{equation}
\label{6D_interfaces}
    \partial \overline U_{(a)}= U_{(a)}-\big(\overline U_{(a,\,a+1)}-\overline U_{(a-1,\,a)}\big)\:,\quad\partial\overline U_{(a,\,a+1)}=U_{(a,\,a+1)}-\overline U_{(0,\ldots,d)}\:,\quad\partial\overline U_{(0,\ldots,d)}=U_{(0,\ldots,d)}\:.
\end{equation}
When we choose the 6D manifold $\overline M$ to be the blow-up resolution of the cone over $M$ associated to the addition of a single vector $W\in\bZ^3$ in the fan, as done in section \ref{sec:gauge_invariance} and the examples \ref{sec:gauge_OBH} and \ref{sec:gauge_TS}, then the smoothness of the fields $\overline A_{(a)}^I$ in the patches $\overline U_{(a)}$ chosen as above requires the condition \eqref{W_condition} to be verified.

Given \eqref{5D_interfaces} and \eqref{6D_interfaces}, we may rewrite the Chern-Simons action \eqref{CS_def} in terms of 5D data exclusively by starting from
\begin{equation}
    \int_{\overline M}\overline F^I\wedge \overline F^J\wedge \overline F^K=
        \sum_{a=0}^d\int_{\overline U_{(a)}}\!\!\!\dd\Big(\overline A^I\wedge \overline F^J\wedge \overline F^K\Big)\:,
\end{equation}
and then repeatedly applying Stokes theorem, arriving at
\begin{equation}
\begin{aligned}
    (\text{CS})=-\frac{1}{16\pi\ii\,G_5}\,\frac16\,C_{IJK}\sum_{a=0}^d\Bigg[{}&\int_{U_{(a)}}\!\!\!\wt A^I_{(a)}\wedge F^J\wedge F^K+\int_{U_{(a,\,a+1)}}\!\!\!\!\wt A^I_{(a)}\wedge\wt A_{(a+1)}^J\wedge F^K\\
    {}&-\int_{U_{(0,\ldots,d)}}\!\!\!\!\wt A^I_{(0)}\wedge\wt A^J_{(a)}\wedge\wt A_{(a+1)}^K\Bigg]\:.
\end{aligned}
\end{equation}
The intermediate steps are essentially the same as in \cite{Colombo:2025yqy}, to which we refer for more details.
Using the above expression we can give a more precise formulation of the schematic expression \eqref{eq:renormalizedOSA} for the on-shell action,
\begin{equation}
\begin{aligned}
\label{OSA_explicit}
    I=\frac{1}{16\pi\ii\,G_5}\sum_{a=0}^d\Bigg[{}&\int_{U_{(a)}}\!\!\!\cL\left[g,X^I,\wt A^I_{(a)}\right]-\frac16\,C_{IJK}\int_{U_{(a,\,a+1)}}\!\!\!\!\wt A^I_{(a)}\wedge\wt A_{(a+1)}^J\wedge F^K\\
    {}&+\frac16\,C_{IJK}\int_{U_{(0,\ldots,d)}}\!\!\!\!\wt A^I_{(0)}\wedge\wt A^J_{(a)}\wedge\wt A_{(a+1)}^K\Bigg]+\,I_{\partial M} \,-\,I_{\rm AdS}\:,
\end{aligned}
\end{equation}
where we recall that $\cL[g,X^I,A^I]$ denotes the Lagrangian, $I_{\partial M}$ denote boundary terms as the Gibbons-Hawking-York terms and counterterms, while $-I_{\text{AdS}}$ denotes the fact that we are renormalizing the on-shell action via background subtraction.

We can borrow one of the main results of \cite{Colombo:2025yqy} to write the on-shell Lagrangian as
\begin{equation}
    \cL\left[g,X^I,\wt A^I_{(a)}\right]\,=\,\frac16\,C_{IJK}\:\eta_{(a)}^I\wedge\dd\eta^J\wedge\dd\eta^K+\dd\alpha_{(a)}\:,
\end{equation}
where $\eta^I_{(a)}$ is the smooth one-form on $U_{(a)}$ defined by \eqref{eta_def} and $\alpha_{(a)}$ is a four-form given by
\begin{equation}
    \alpha_{(a)}=-f^{-2}X_I\,e^0\wedge*_{\mathbb B}\,\dd\left(fX^I\right)+\frac16C_{IJK}X^Ie^0\wedge\eta^J_{(a)}\wedge\dd\left(X^Ke^0-2\eta_{(a)}^K\right)\:,
\end{equation}
with $*_{\mathbb B}$ denoting the Hodge star of the 4D K\"ahler base $\mathbb B$. Using the above expression for the on-shell Lagrangian we can rewrite the on-shell action \eqref{OSA_explicit} as 
\begin{equation}
\begin{aligned}
\label{OSA_for_localization}
    I=\frac{1}{16\pi\ii\,G_5}\,\frac16\,C_{IJK}\sum_{a=0}^d\Bigg[{}&\int_{U_{(a)}}\!\!\!\eta_{(a)}^I\wedge\dd\eta^J\wedge\dd\eta^K+\int_{U_{(a,\,a+1)}}\!\!\!\!\eta^I_{(a)}\wedge\eta_{(a+1)}^J\wedge\dd\eta^K\\
    {}&-\int_{U_{(0,\ldots,d)}}\!\!\!\!\!\eta^I_{(0)}\wedge\eta^J_{(a)}\wedge\eta_{(a+1)}^K\Bigg]+\int_{\partial M}\frac{\alpha_{(0)}}{16\pi\ii\,G_5}+\,I_{\partial M} \,-\,I_{\rm AdS}\:.
\end{aligned}
\end{equation}
Notice that the above is a Chern-Simons action where the  potentials $\eta^I_{(a)}$ have taken the place of $\wt A^I_{(a)}$.
Written in this form, the on-shell action is ready to be localized.

\subsubsection{Patchwise localization}

Let us discuss how the localization formula of \cite{Goertsches:2015vga,Colombo:2025ihp} can be applied to our setup that includes orbifold singularities.
Let $\Phi_4+\Phi_2+\Phi_0$ be a basic $\bT$-invariant polyform on $U_{(a)}$, that is $\Phi_{2k}$ is a $\bT$-invariant $2k$-form on $U_{(a)}$ satisfying $\iota_\xi\Phi_{2k}=0$. Let $K$ be an arbitrary Killing vector that is not proportional to $\xi$, and let us assume that the polyform is equivariantly closed with respect to $K$, or in other words it satisfies the condition
\begin{equation}
\label{equivariantly_colsed}
    (\dd-\iota_K)(\Phi_4+\Phi_2+\Phi_0)=0\:.
\end{equation}
Let us also assume that $\eta$ is a one-form on $U_{(a)}$ that satisfies
\begin{equation}
\label{eta_condition}
    \iota_\xi\dd\eta=0\:.
\end{equation}
If the forms $\eta$, $\Phi_{2k}$ admit smooth lifts on the $d_a$-fold cover $\wt U_{(a)}$ of $U_{(a)}$, then we can express the integral of $\eta\wedge\Phi_4$ in terms of an integral of smooth forms on $\wt U_{(a)}$,
\begin{equation}
\label{patch_vs_cover_integral}
    \int_{U_{(a)}}\eta\wedge\Phi_4=\frac1{d_a}\int_{\wt U_{(a)}}\eta\wedge\Phi_4\:,
\end{equation}
where we are denoting the smooth lifts of $\eta$, $\Phi_4$ with the same letter, and the integral on the right hand side can be computed with the localization formula of \cite{Goertsches:2015vga,Colombo:2025ihp} as the sum of a contribution localized at $\wt L_a$ plus a term on the boundary $\partial\wt U_{(a)}$ :
\begin{equation}
\label{localization_on_cover}
    \int_{\wt U_{(a)}}\eta\wedge\Phi_4=\frac{(2\pi)^2\,\left(\Phi_0\big|_{\wt L_a}\right)\,\int_{\wt L_a}\eta}{\prod_{i=1,2}\Big(\frac{K^0_a}{\xi^0_a}\,\xi^i_a-K^i_a\Big)}\,+\,\int_{\partial\wt U_{(a)}}\!\!\!\eta\wedge\Theta\wedge(\Phi_2-\Phi_0\,\dd\Theta)\:.
\end{equation}
Here $\xi^i_a$ and $K^i_a$ are the components of the Killing vectors $\xi$, $K$ in the basis of angles defined in \eqref{adapted_coordinates},
\begin{equation}
    \xi=\sum_{i=0,1,2}\xi^i_a\,\partial_{\phi^i_a}\:,\qquad K=\sum_{i=0,1,2}K^i_a\,\partial_{\phi^i_a}\:,
\end{equation}
while $\Theta$ is an arbitrary $\bT$-invariant smooth one-form on $\partial\wt U_{(a)}$ satisfying $\iota_\xi\Theta=0$, $\iota_K\Theta=1$.

The localized contribution at $\wt L_a$ in \eqref{localization_on_cover} can be simplified a bit using the same logic of \cite{Colombo:2025ihp}.
First, if one further assumes that $\cL_\xi\eta=0$, as will be the case for the application of the formula that we are interested in, we have that $\iota_\xi\eta$ must be a constant on $\wt U_{(a)}$ and
\begin{equation}
    \int_{\wt L_a}\eta\,=\frac{2\pi\,\iota_\xi\eta}{\xi^0_a}=-\,\frac{2\pi\,d_a\,\iota_\xi\eta}{\det(\xi,V^{a-1},V^a)}\:,
\end{equation}
since $\wt L_a$ can be parametrized by $\phi^0_a$, and in the last step we have used \eqref{adapted_coordinates}.
Using \eqref{adapted_coordinates} and a determinant identity we also find that%
\footnote{For example, after substituting \eqref{adapted_coordinates} the first one reads
$$
    \frac{K_a^0}{\xi_a^0}\,\xi_a^1-K_a^1=\frac{\det(K,V^{a-1},V^a)\det(\xi,V^a,w^a)-\det(\xi,V^{a-1},V^a)\det(K,V^a,w^a)}{d_a\,\det(\xi,V^{a-1},V^a)}\:.
$$
Then the result follows from the algebraic determinant identity
$$
    \det(K,V^{a-1},V^a)\det(\xi,V^a,w^a)-\det(\xi,V^{a-1},V^a)\det(K,V^a,w^a)=-\det(\xi,K,V^{a})\det(w^a,V^{a-1},V^a)
$$
together with \eqref{w^a_def}.}
\begin{equation}
	\frac{K_a^0}{\xi_a^0}\,\xi_a^1-K_a^1=-\frac{\det(\xi,K,V^a)}{\det(\xi,V^{a-1},V^a)}\:,\qquad
		\frac{K_a^0}{\xi_a^0}\,\xi_a^2-K_a^2=\frac{\det(\xi,K,V^{a-1})}{\det(\xi,V^{a-1},V^a)}\:.
\end{equation}
Putting everything together the integral \eqref{patch_vs_cover_integral} on the orbifolded patch $U_{(a)}$ can be written as
\begin{equation}
\label{localization_on_patch}
    \int_{U_{(a)}}\eta\wedge\Phi_4=\frac{(2\pi)^3\det(\xi,V^{a-1},V^a)\,\left(\Phi_0\big|_{\wt L_a}\right)\,\iota_\xi\eta}{\det(\xi,K,V^{a-1})\det(\xi,K,V^{a})}\,+\,\int_{\partial U_{(a)}}\!\!\!\eta\wedge\Theta\wedge(\Phi_2-\Phi_0\,\dd\Theta)\:.
\end{equation}
Let us observe that this formula is formally the same as one that is valid in the absence of orbifold singularities: the only difference is that $V^{a-1},V^a$ can take values in a larger subset of $\bZ^3$ when we allow for orbifold singularities and lift the associated smoothness conditions.

Now let us discuss how the localization of the on-shell action \eqref{OSA_for_localization} is set-up, following the same strategy as \cite{Colombo:2025yqy}. We apply the localization formula \eqref{localization_on_patch} to the integral of $\eta^I_{(a)}\wedge\dd\eta^J\wedge\dd\eta^K$ in each patch $U_{(a)}$.
The form $\eta^I_{(a)}$ will play the role of one-form $\eta$ in \eqref{localization_on_patch}, which is possible since \eqref{eta_condition} matches \eqref{SUSY_constraints_on_ddeta}. The polyform will be chosen as follows:
\begin{equation}
    \Phi_4+\Phi_2+\Phi_0=(\dd\eta^J-\iota_K\wt\eta^J)\wedge(\dd\eta^K-\iota_K\wt\eta^K)\:,
\end{equation}
where $\wt\eta^I$ was defined implicitly by the requirements \eqref{wteta_def}. The above polyform is by construction $\bT$-invariant, satisfies $\iota_\xi\Phi_{2k}=0$, and can be easily shown to be equivariantly closed since $(\dd-\iota_K)^2=-\cL_K$ and thus \eqref{equivariantly_colsed} follows immediately. By construction, the form $\eta^I_{(a)}$ has a smooth lift on the cover $\wt U_{(a)}$, and by extension so do $\dd\eta^I$ and $\Phi_{2k}$. All the requirements are then satisfied, and the localization formula \eqref{localization_on_patch} can be applied.

As a consequence of the observation below \eqref{localization_on_patch}, in the orbifold case the result of applying the localization formula \eqref{localization_on_patch} to $\eta^I_{(a)}\wedge\dd\eta^J\wedge\dd\eta^K$ in each patch $U_{(a)}$ is formally the same as the smooth manifold case.
Therefore, the rest of the computation proceeds in the exact same way as in \cite{Colombo:2025yqy}, with essentially no modifications. In particular, as in~\cite{Colombo:2025yqy}, the contributions at boundaries of the patches arising from~\eqref{localization_on_patch} combine with the terms supported at the interfaces in~\eqref{OSA_for_localization}, while also the contributions at the conformal boundary combine and cancel upon performing the background subtraction. We will not reproduce all the steps here, the final result has the exact same form as the main result of \cite{Colombo:2025yqy}, which we may express as
\begin{equation}
\label{eq:localizedaction_final}
\begin{aligned}
    I=\frac{\ii\pi^2}{12G_5}\,C_{IJK}\sum_{a=0}^d\Bigg[{}&\frac{\kappa^2}{(2\pi)^2}\;\xi\cdot(\nu^I_a+\nu^I_{a+1})\bigg(\frac{\xi_{a-1,\,a+1}\,\varphi^J_a\,\varphi^K_a}{\xi_{a-1,\,a}\,\xi_{a,\,a+1}}-\frac{\varphi^J_{a-1}\,\varphi^K_{a}}{\xi_{a-1,\,a}}-\frac{\varphi^J_{a}\,\varphi^K_{a+1}}{\xi_{a,\,a+1}}\bigg)\\
        {}&+\frac{\ii\kappa}{2\pi}\:(\xi\cdot\nu^I_a)\,(\xi\cdot\nu^J_{a+1})\:\frac{\varphi^K_a\,\det(V^{a-1},V^a,V^{a+1})}{\xi_{a-1,\,a}\,\xi_{a,\,a+1}}+\det\big(\nu^I_0,\nu^J_a,\nu^K_{a+1}\big)\Bigg]\:,
\end{aligned}
\end{equation}
where for simplicity we have introduced the following shorthand:
\begin{equation}
    \xi_{a,b}=\det(\xi,V^a,V^b)\:.
\end{equation}
Beyond the fact that the vectors $V^a$ can take more general values when the 5D geometry has orbifold singularities, the only other notable difference between the orbifold case and the smooth manifold case is that the gauge constants $\nu^I_a$ obey a more general quantization condition, namely \eqref{orbifold_quantization}.

\subsubsection{Orbifolded black holes}
\label{sec:actionBH}

In this section we provide the formula for the on-shell action for the orbifolded black holes whose geometry and gauge data were discussed in sections \ref{sec:OBH topology} and \ref{sec:gauge_OBH}, respectively.

The localization formula \eqref{eq:localizedaction_final}, together with the expression \eqref{OBH_nu} for the $\nu^I_a$ and $\varphi^I_1=m\,\varphi^I-2\pi\ii\,s^I$ from \eqref{s_a_def}, gives us the following result for the renormalized on-shell action of the orbifolded black holes:
\begin{equation}
\begin{aligned}
\label{eq:BH_OSA_with_m}
	I={}&\frac{\pi\kappa^3}{24G_5}\,C_{IJK}\,\frac{(m\,\varphi^I-2\pi\ii\,s^I)(m\,\varphi^J-2\pi\ii\,s^J)(m\,\varphi^K-2\pi\ii\,s^K)}
		{m\,(m\,\omega_1+2\pi\ii\,r_1)(m\,\omega_2+2\pi\ii\,r_2)}\\[1mm]
	{}&+\frac{\ii\pi^2\kappa^3}{12G_5}\,C_{IJK}\,\frac{\frac{w^1_0w^2_0}{m}\,s^Is^Js^K+s^I\big(m\,\fkm^J_1\fkm^K_2+w^1_0\,s^J\fkm^K_2+w^2_0\,s^J\fkm^K_1\big)}{\text{gcd}(m,r_1)\text{gcd}(m,r_2)}\:.
\end{aligned}
\end{equation}
Only the first line of the above equation gives the contribution that depends on the chemical potentials, while the terms in the second line specify the phase of $\exp(-I)$.
In the rest of this section we will discuss this phase term in further detail.\footnote{The action for asymptotically flat orbifolded black holes considered in Eqs.~(2.45)-(2.46) of~\cite{Cassani:2026njv} is recovered from \eqref{eq:BH_OSA_with_m} (in the ungauged limit) by choosing the gauge integers as $\fkm_1^I=-\frac{w_0^1w_1^1}{\gcd(m,r_1)}s^I$ and $\fkm_2^I=0$, under the identifications $(w_i^a)_{\rm there}=w_i^a/\gcd(m,r_a)$, $(n)_{\rm there}=m$, $(p)_{\rm there}=r_2$ and $(1-n-p)_{\rm there}=r_1$. It is indeed always possible to choose the integers $w_{0,1}^1$ solving \eqref{OBH_bezout} such that $\fkm_1^I\in\mathbb Z$.}

Equation \eqref{OBH_gauge_fixing} relates the gauge choice integers $\fkm^I_a$ to the fluxes $s^I$ and the choice of blow-up vector $W$ for the 6D geometry as
\begin{equation}
\label{x_int_def}
	\fkm^I_a=x_a\,s^I\:,\qquad x_a=\frac{w^a_a\,W_0-w^a_0\,W_a}{m\,W_a-r_a\,W_0}\in\bZ\:,\qquad a=1,2\:,
\end{equation}
where we recall that the integers $w_{0,1,2}^{1}$ and $w^{2}_{0,1,2}$ are determined by the B\'ezout identity \eqref{OBH_bezout}.
If we plug the above identification in \eqref{eq:BH_OSA_with_m} and use \eqref{OBH_bezout}, we find a simpler expression for the phase term,
\begin{equation}
\label{eq:BH_OSA}
\begin{aligned}
	I={}&\frac{\pi\kappa^3}{24G_5}\,C_{IJK}\,\frac{(m\,\varphi^I-2\pi\ii\,s^I)(m\,\varphi^J-2\pi\ii\,s^J)(m\,\varphi^K-2\pi\ii\,s^K)}
		{m\,(m\,\omega_1+2\pi\ii\,r_1)(m\,\omega_2+2\pi\ii\,r_2)}\,+\\[1mm]
	{}&+\frac{\ii\pi^2\kappa^3}{12G_5}\,\frac{(C_{IJK}\,s^Is^Js^K)\:W_0^2}{m\,(m\,W_1-r_1\,W_0)(m\,W_2-r_2\,W_0)}\:.
\end{aligned}
\end{equation}
Here, the ambiguity in the choice of the integers $w^{1,2}\in\mathbb Z^3$ and $\fkm^I_{1,2}$ has been replaced by the ambiguity in the choice of $W\in\mathbb Z^3$. Such vectors are constrained by the requirement that the $x_{1,2}$ in \eqref{x_int_def} be integers, as well as by \eqref{eq:spincOBH}.

We will now restrict to the case where the solution is uplifted to type IIB supergravity on $S^5$, which is holographically dual to ${\cal N}=4$ SYM (see section \ref{sec:uplift} for more details on the uplift). To this end, we take the supergravity model to be the STU model, for which $C_{IJK}=|\epsilon_{IJK}|$, $3\kappa V_I=1$ (with $I = 1,2,3$), and assume the quantization condition $\pi\kappa^3/(2G_5)\in\bZ$, which uses the holographic dictionary \eqref{eq:holodictionary1} and $\kappa=\ell$.

When such a solution has orbifold singularities we find that the terms in the second line of \eqref{eq:BH_OSA} are \emph{not} $W$-independent modulo $2\pi\ii$, so the phase of $\exp(-I)$ is ambiguous. We will comment on the possible meaning or resolutions of this ambiguity in section \ref{sec:holographicmatch_OBH}. We expect that this puzzle should be solved using input from the field theory side rather than only from the gravity side. Indeed, in the case of the topological solitons a similar ambiguity does show up on the gravity side, but when matching with the field theory side in section \ref{sec:holographicmatch_TS} it is resolved by field theory data.

On the other hand, when such a solution does not have orbifold singularities, 
its on-shell action \eqref{eq:BH_OSA} can be shown to be $W$-independent modulo $2\pi\ii$.
Indeed, the terms in the second line of \eqref{eq:BH_OSA_with_m} together with \eqref{x_int_def} can be written as
\begin{equation}
\label{OBH_smooth_phase1}
    2\pi\ii\,\frac{\pi\kappa^3}{4G_5}\,s^1s^2s^3\Big(\frac{w^1_0w^2_0}m+mx_1x_2+w^1_0x_2+w^2_0x_1\Big)\mod2\pi\ii\:,
\end{equation}
and we need to show that when the $s^I$ are all odd, $mx_1x_2+w^1_0x_2+w^2_0x_1\mod2$ is independent of $W$, despite the fact that the definition \eqref{x_int_def} of the integers $x_{1,2}$ involves $W$. When all the $s^I$ are odd, the constraint \eqref{OBH_constraints} implies that $r_1+r_2=mn_0\mod2$. We can rewrite \eqref{x_int_def} as
\begin{equation}
\label{x_int_def_rewritten}
    W_a(mx_a+w^a_0)=W_0(r_ax_a+w^a_a)\:,
\end{equation}
and we will make use of the fact that $(mx_a+w^a_0)$ and $(r_ax_a+w^a_a)$ are coprime%
\footnote{\label{W_coprimality}This follows from $m(r_ax_a+w^a_a)-r_a(mx_a+w^a_0)=mw^a_a-r_aw^a_0=\text{gcd}(m,r_a)=1$, where we have used \eqref{OBH_bezout} and the fact that we are assuming no orbifold singularities.}
and that the $W_i$ cannot be all even without violating \eqref{W_condition_n0}. We distinguish two cases.
\begin{itemize}
\item When $m$ is even, by the conditions $mw^a_a-r_aw^a_0=\text{gcd}(m,r_a)=1$ we have that both $r_a$ and $w^a_0$ are odd. In particular $(mx_a+w^a_0)$ is odd, so using \eqref{x_int_def_rewritten} and the observations below it we find that $W_0$ is odd, and thus $W_a=r_ax_a+w^a_a\mod2=x_a+w^a_a\mod2$. The condition \eqref{W_condition_n0} is then equivalent to $x_1+x_2=1+n_0+w^1_1+w^2_2\mod2$, and since $m$ is even and $w^a_0$ is odd we have
\begin{equation}
    mx_1x_2+w^1_0x_2+w^2_0x_1\:=\:x_1+x_2\mod2\:=\:1+n_0+w^1_1+w^2_2\mod2\:,
\end{equation}
which is $W$-independent as we wanted to show.
\item When $m$ is odd, $(mx_1+w^1_0)(mx_2+w^2_0)$ must be even. Indeed, if both $(mx_1+w^1_0)$ and $(mx_2+w^2_0)$ were odd, the identity in footnote \ref{W_coprimality} would imply $r_ax_a+w^a_a=1+r_a\mod2$, and identity \eqref{x_int_def_rewritten} modulo 2 would read $W_a=W_0(1+r_a)\mod2=1+r_a\mod2$, where in the second step we have used that $W_0$ odd would be forced to avoid all $W_i$ even. The condition \eqref{W_condition_n0} then would give that $n_0+r_1+r_2$ is odd, which is in contradiction with the condition $r_1+r_2=mn_0\mod2$ that we wrote above \eqref{x_int_def_rewritten}, therefore $(mx_1+w^1_0)(mx_2+w^2_0)$ must be even. Then since $m$ is odd we have
\begin{equation}
    mx_1x_2+w^1_0x_2+w^2_0x_1\:=\:(mx_1+w^1_0)(mx_2+w^2_0)-w^1_0w^2_0\mod2\:=\:w^1_0w^2_0\mod2\:,
\end{equation}
which again is $W$-independent.
\end{itemize}
In summary, for solutions without orbifold singularities 
the phase \eqref{OBH_smooth_phase1} reads
\begin{equation}
\label{OBH_smooth_phase2}
    2\pi\ii\,\frac{\pi\kappa^3}{4G_5}\,s^1s^2s^3\,(m+1)\Big(\frac{w^1_0w^2_0}m+n_0+w^1_1+w^2_2\Big)\mod2\pi\ii\:,\qquad\frac{\pi\kappa^3}{4G_5}\in\frac12\,\bZ\:,
\end{equation}
which is manifestly $W$-independent, and can easily be shown to be independent of the choice of $w^a$ satisfying \eqref{OBH_bezout},%
\footnote{Under the redefinition $(w^1_0,w^1_1)\to(w^1_0+m,w^1_1+r_1)$ it changes by $2\pi\ii\,\frac{\pi\kappa^3}{4G_5}\,s^1s^2s^3\,(m+1)(w_0^2+r_1)\mod2\pi\ii\:=\:0\mod2\pi\ii$, since $w_0^2,r_1$ are both odd when $m$ is even. So the result is independent of any redefinition of $(w^1_0,w^1_1)$, and the same holds for redefinitions of $(w^2_0,w^2_2)$.}
so the result for $\exp(-I)$ does not have any phase ambiguities.

\subsubsection{Topological solitons}
\label{sec:actionTS}

In this section we provide the formula for the on-shell action for the horizonless topological solitons whose geometry was discussed in section \ref{sec:TS topology} and whose gauge field data was given in section \ref{sec:gauge_TS}.

The localization formula \eqref{eq:localizedaction_final}, together with the expression \eqref{TS_nu} for the $\nu^I_a$ and $\varphi^I_1=-2\pi\ii\,s^I$ from \eqref{s_a_def}, gives us the following result for the renormalized on-shell action of the topological solitons:
\begin{equation}
\label{Soliton_OSA_with_m}
	I=\frac{\pi\kappa^3}{24G_5}\,C_{IJK}\,\frac{s^Is^J}{n_1n_2}\,\bigg(3\,\varphi^K+s^K\Big(\frac{\omega_1}{n_1}+\frac{\omega_2}{n_2}\Big)
		-2\pi\ii\,\big(\fkm_1^K+\fkm^K_2\big)\bigg)\:.
\end{equation}
The on shell action of the topological solitons is linear in $\varphi^I$, $\omega_i$, which makes these topological solitons the prime candidate for the gravitational dual of the large-$m$ limit of the Hong-Liu solutions that we computed in section \ref{sec:large-m}. We will show that this is the case in section \ref{sec:holographicmatch_TS}, in the rest of this section we will make some comments on the phase of $\exp(-I)$.

We observe that one could also have obtained \eqref{Soliton_OSA_with_m} by taking a formal $m\to 0$ limit from \eqref{eq:BH_OSA_with_m}, extending the observation of~\cite{Cassani:2026njv} relating five-dimensional asymptotically flat black holes and topological solitons. To show this, we first notice that for $m=0$ one has ${\rm gcd}(0,r_{1,2}) = |r_{1,2}|$ and, consequently, $w_0^{1,2} = -{\rm sgn}(r_{1,2})$. Plugging these values in \eqref{eq:BH_OSA_with_m} and taking a formal expansion for $m\to 0$, one finds that the first line gives
\begin{equation}
\label{eq:limitmto01}
\begin{aligned}
   & \frac{\pi\kappa^3}{24G_5}\,C_{IJK}\,\frac{(m\,\varphi^I-2\pi\ii\,s^I)(m\,\varphi^J-2\pi\ii\,s^J)(m\,\varphi^K-2\pi\ii\,s^K)}
		{m\,(m\,\omega_1+2\pi\ii\,r_1)(m\,\omega_2+2\pi\ii\,r_2)} \\[1mm]
        &\qquad= - \frac{\ii\pi^2 \kappa^3}{12 G_5}C_{IJK}\frac{s^I s^J s^K}{m r_1 r_2} + \frac{\pi\kappa^3}{24 G_5}C_{IJK}\frac{s^Is^J}{r_1 r_2}\Biggl[3\varphi^K + s^K \Biggl(\frac{\omega_1}{r_1}  + \frac{\omega_2}{r_2} \Biggr) \Biggr] + {\cal O}(m)\,,
\end{aligned}
\end{equation}
while the second line yields
\begin{equation}
\label{eq:limitmto02}
\begin{aligned}
&\frac{\ii\pi^2\kappa^3}{12G_5}\,C_{IJK}\,\frac{\frac{w^1_0w^2_0}{m}\,s^Is^Js^K+s^I\big(m\,\fkm^J_1\fkm^K_2+w^1_0\,s^J\fkm^K_2+w^2_0\,s^J\fkm^K_1\big)}{\text{gcd}(m,r_1)\text{gcd}(m,r_2)} \\[1mm]
&\qquad= \frac{\ii\pi^2 \kappa^3}{12 G_5}C_{IJK}\frac{s^I s^J }{r_1 r_2}\Biggl[ \frac{s^K}{m}- \left({\rm sgn}(r_1)\,\fkm^K_1 + {\rm sgn}(r_2)\,\fkm^K_2\right)\Biggr] + {\cal O}(m)\,. 
\end{aligned}
\end{equation}
Although both terms are divergent in the $m\to 0$ limit, a finite result is obtained after combining \eqref{eq:limitmto01} and \eqref{eq:limitmto02}. This precisely reproduces \eqref{Soliton_OSA_with_m} by identifying
\begin{equation}\label{eq:mapBHtoTS}
    s^I \to s^I\,,\qquad {\rm sgn}(r_{1,2})\,\fkm^I_{1,2} \to \fkm^I_{1,2}\,,\qquad r_{1,2} \to n_{1,2}\,.
\end{equation}
Notice that also the constraints \eqref{OBH_constraints} reproduce \eqref{TS_constraint1} and \eqref{TS_constraint2} in this limit. 

Going back to the on-shell action \eqref{Soliton_OSA_with_m}, we may rewrite the phase term depending on $\fkm^I_1+\fkm^I_2$ using \eqref{TS_gauge_fixing} as
\begin{equation}
\label{Soliton_OSA}
	I=\frac{\pi\kappa^3}{24G_5}\,C_{IJK}\,\frac{s^Is^J}{n_1n_2}\,\bigg(3\,\varphi^K+s^K\Big(\frac{\omega_1}{n_1}+\frac{\omega_2}{n_2}\Big)
		\bigg)+\frac{\ii\pi^2\kappa^3}{12G_5}\,\frac{C_{IJK}\,s^Is^Js^K}{n_1n_2}\big(\wt W_1+\wt W_2\big)\:,
\end{equation}
where the integers $\wt W_i$ are related to $n_0$ by the condition \eqref{TS_n_W} and are otherwise arbitrary.
Restricting, as in the previous section, to the setup consistent with an uplift to AdS$_5\times S^5$, when $|n_1|>1$ or $|n_2|>1$, the topological soliton has orbifold singularities and we find that generically the above on-shell action is \emph{not} independent of $\wt W_i$ modulo $2\pi\ii$, so the phase of $\exp(-I)$ is ambiguous. However, when we will discuss the holographic matching with the field theory side in section \ref{sec:holographicmatch_TS}, we will show that the divisibility condition \eqref{eq:divisibility} that comes naturally from the field theory analysis solves this problem.

On the other hand, when $|n_1|=|n_2|=1$, the topological soliton does not have orbifold singularities, under the conditions $C_{IJK}=|\epsilon_{IJK}|$, $3\kappa V_I=1$ with $\pi\kappa^3/(2G_5)\in\bZ$, 
we find that the phase of $\exp(-I)$ is independent of $W$ and has no ambiguities. Indeed, the condition \eqref{TS_n_W} is equivalent to $\wt W_1+\wt W_2=1+n_0\mod2$ and it leads to the following rewriting of the term proportional to $\wt W_1+\wt W_2$ :
\begin{equation}
    2\pi\ii\,\frac{\pi\kappa^3}{4G_5}\,s^1s^2s^3(n_0+1)\mod2\pi\ii\:,\qquad\frac{\pi\kappa^3}{4G_5}\in\frac12\,\bZ\:,
\end{equation}
where $n_0$ determines the periodicity of the Killing spinor along the time circle and can also be written as a linear combination of $\varphi^I$ and $\omega_i$ using \eqref{n_0_sugra}.


\section{Uplift to type IIB supergravity}
\label{sec:uplift}

In this section we discuss how the supersymmetric Euclidean solutions of 5D gauged supergravity of section \ref{sec:5D_gravity} can be uplifted to asymptotically AdS$_5\times S^5$ solutions of type IIB supergravity. 
The supergravity models we considered in section \ref{sec:5D_gravity} have an arbitrary number of vector multiplets; now we will specialize to the STU model with 2 vector multiplets, $C_{IJK}=|\epsilon_{IJK}|$ and $V_I=(3\ell)^{-1}$ so that we can uplift on $S^5$.
We will need to be especially careful about the fact that the 5D solutions of interest have gauge fields defined in patches, and we will show how local uplifts glue together into a single cohesive 10D geometry, of which we will study the codimension-two bolts and the Killing vectors vanishing at each bolt.
Then in subsection \ref{sec:10D_orbifold} we will discuss the orbifold singularities of the 10D geometry, and at last we will consider the concrete examples of orbifolded black holes and topological solitons in sections \ref{OBH_uplift} and \ref{TS_uplift} respectively.

We write $S^5=\big\{(z_1,z_2,z_3)\in\bC^3\;\,\big|\;\,|z_1|^2+|z_2|^2+|z_3|^2=1\big\}$ and use coordinates $(\rho_I,\psi_I)_{I=1}^3$ such that $z_I=\rho_I\,{\rm e}^{\ii\psi_I}$, with $\sum_{I=1}^3\rho_I^2=1$.
Since the STU model is a consistent truncation of type IIB supergravity on $S^5$, locally every supersymmetric solution of STU gives a supersymmetric solution of type IIB with metric given by \cite{Cvetic:1999xp}
\begin{equation}
\label{local_uplift}
    \dd s^2_{10}\,=\,\Omega^{1/2}\,\dd s^2_5\,+\,\ell^2\,\Omega^{-1/2}\sum_{I=1}^3\frac1{X^I}\bigg[\dd\rho_I^2+\rho_I^2\,\big(\dd\psi_I+\ell^{-1}A^I\big)^2\bigg],\qquad \Omega=\sum_{I=1}^3X^I\rho_I^2.
\end{equation}
The uplifted 10D solution also involves a nonzero five-form $F_5$, whose explicit formula in terms of the 5D fields can also be found in \cite{Cvetic:1999xp}; we will not write the formula for $F_5$ since we will not need it.

The uplift formula \eqref{local_uplift} gives a local expression for the 10D metric valid on $U\ltimes S^5$ whenever the gauge fields $A^I$ are globally defined in the subset $U\subset M$ of the 5D geometry. For the 5D Euclidean saddles that we are interested in, the gauge fields generically take different values $A^I_{(a)}$ in the patches $U_{(a)}\subset M$, where we recall that the disposition of the patches is as in figure \ref{fig:patches}.
Therefore we need to uplift the 5D solution patch-by-patch:
\begin{equation}
\label{patch_uplift}
    \dd s^2_{10}\,\big|_{U_{(a)}\ltimes S^5}\,=\,\Omega^{1/2}\,\dd s^2_5\,\big|_{U_{(a)}}+\,\ell^2\,\Omega^{-1/2}\sum_{I=1}^3\frac1{X^I}\bigg[\dd\rho_I^2+\rho_I^2\,\big(\dd\psi^{(a)}_I+\ell^{-1}A_{(a)}^I\big)^2\bigg],
\end{equation}
where the angular coordinates $\psi^{(a)}_I$ are not the same for each subset $U_{(a)}\ltimes S^5$ of the 10D geometry, with $a=0,\ldots,d$.
In the place where $U_{(a)}\ltimes S^5$ transitions to $U_{(a-1)}\ltimes S^5$, we must impose that there is a well defined change of coordinates between $\psi^{(a-1)}_I$ and $\psi^{(a)}_I$, which might also involve the coordinates on $M$, and this change of coordinates must be such that
\begin{equation}
\label{same_fiber}
    \dd\psi^{(a)}_I+\ell^{-1}A_{(a)}^I\,=\,\dd\psi^{(a-1)}_I+\ell^{-1}A_{(a-1)}^I\:.
\end{equation}
Using \eqref{eta_def} and \eqref{eta_vs_wteta}, we find that the change of coordinates is
\begin{equation}
	\psi_I^{(a)}=\psi_I^{(a-1)}+\ell^{-1}\Big((\nu^I_{a}-\kappa\,h_{a}^I)-(\nu^I_{a-1}-\kappa\,h_{a-1}^I)\Big)\cdot\phi\:,
\end{equation}
which gives a well defined SL($6,\bZ$) coordinate transformation between $(\psi_1^{(a)},\psi_2^{(a)},\psi_3^{(a)},\phi_0,\phi_1,\phi_2)$ and $(\psi_1^{(a-1)},\psi_2^{(a-1)},\psi_3^{(a-1)},\phi_0,\phi_1,\phi_2)$ if and only if
\begin{equation}
    \ell^{-1}\Big((\nu^I_{a}-\kappa\,h_{a}^I)-(\nu^I_{a-1}-\kappa\,h_{a-1}^I)\Big)\,\in\,\bZ^3\:,
\end{equation}
which is precisely the condition \eqref{proper_gauge_shift} for the quantization of the gauge shifts that we imposed in 5D provided that we identify
\begin{equation}
    \kappa=\ell\:.
\end{equation}
Notice that we could have argued that $\kappa=\ell$ simply by noticing that \eqref{patch_uplift} requires that $\ell^{-1}A_{(a)}^I$ is a U(1) connection, while we normalized $A^I_{(a)}$ so that $\kappa^{-1}A^I_{(a)}$ is a U(1) connection; nonetheless, we found it useful to be more explicit.

The geometry of the 10D solution is a fibration $M\ltimes S^5$, with $M$ being the base and $S^5$ the fiber. In order to describe the 10D geometry, let us follow a similar approach to what we did in 5D and describe the codimension-two bolts and the Killing vectors that vanish at each bolt. We choose $(\partial_{\psi^{(0)}_I})_{I=1}^3$ as a basis for the generators of the symmetry $\bT_{S^5}=\,$U(1)$^3$ of $S^5$, which immediately leads to three bolts $M\ltimes \Sigma_I$ for the 10D geometry, where
\begin{equation}
    \Sigma_I\,\equiv\,\big\{\big(\rho_1\,{\rm e}^{\ii\psi_1^{(0)}},\,\rho_2\,{\rm e}^{\ii\psi_2^{(0)}},\,\rho_3\,{\rm e}^{\ii\psi_3^{(0)}}\big)\in S^5\;\,\big|\;\,\rho_I=0\big\}\:\quad\implies\quad\big\lVert\partial_{\psi^{(0)}_I}\big\rVert^2\:\big|_{M\ltimes \Sigma_I}=0\:.
\end{equation}
More nontrivial information is gathered by determining which Killing vectors with components on the $\partial_{\phi_i}$ angles in $M$ vanish somewhere. Since the 10D norm can only vanish if the 5D norm of the components on $M$ vanishes as well, we find that the other bolts of the 10D geometry have the form $\cD_a\ltimes S^5$, and the Killing vector that vanishes at this bolt must be of the form $V^a+\fkt^a_I\,\partial_{\psi^{(0)}_I}$ for some $\fkt^a_I$. We can determine the $\fkt^a_I$ by computing
\begin{equation}
\label{10D_norm}
    0=\big\lVert V^a+\fkt^a_I\,\partial_{\psi^{(0)}_I}\big\rVert^2\:\big|_{\cD_a\ltimes S^5}=\ell^2\,\Omega^{-1/2}\sum_{I=1}^3\frac{\rho_I^2}{X^I}\Big(\fkt^a_I+\ell^{-1}V^a\cdot\big(\nu^I_a-\kappa h^I_a-\nu^I_0\big)+\ell^{-1}\iota_{V^a}A^I_{(a)}\big|_{\cD_a}\Big)^2\:,
\end{equation}
where we have used \eqref{same_fiber} to compute $\iota_{\partial_{\psi^{(0)}_I}}\dd\psi^{(a)}_I$. Then we have
\begin{equation}
    \ell^{-1}V^a\cdot\big(\nu^I_a-\kappa h^I_a-\nu^I_0\big)+\ell^{-1}\iota_{V^a}A^I_{(a)}\big|_{\cD_a}=\ell^{-1}V^a\cdot\big(\nu^I_a-\nu^I_0\big)=\frac{\varphi^I_a-V^a_0\,\varphi^I}{2\pi\ii}=-s^I_a\:,
\end{equation}
where in the first step we have used \eqref{gauge_filed_regularity} together with $\kappa=\ell$, while in the second step we have used \eqref{gauge_regularity} and \eqref{bdy_patch}, and lastly the final step used the definition \eqref{s_a_def}.%
\footnote{Note that $s^I_0,s^I_d$ are not defined in \eqref{s_a_def}. This equation holds for $a=0,d$ if we define $s^I_0=0=s^I_d$, which will always be implicit from now on.}
If we substitute the above in \eqref{10D_norm} we find that $\fkt^a_I=s^I_a$. In summary, the 10D Killing vectors vanishing at the respective codimension-two bolts are
\begin{equation}
\begin{aligned}
    V^a+s^I_a\,\partial_{\psi^{(0)}_I}\::\qquad{}&\text{vanishes on }\:\cD_a\ltimes S^5\:,\qquad{}&&a=0,\ldots,d\:,\\
    \partial_{\psi^{(0)}_I}\::\qquad{}&\text{vanishes on }\:M\ltimes \Sigma_I\:,\qquad{}&&I=1,2,3\:.
\end{aligned}
\end{equation}
In particular we find that the integers $s^I_a$ are responsible for determining the topological data of the fibration of $S^5$ over $M$.

\subsection{Orbifold singularities in the 10D geometry}
\label{sec:10D_orbifold}

In this section we discuss the orbifold singularities of the 10D geometry. The uplift to 10D often resolves the 5D orbifold singularities, but not always.
We discuss how the orders of orbifold singularity are computed in 10D, determine the precise conditions on the $V^a$ and $s^I_a$ that make the 10D geometry $M\ltimes S^5$ a smooth manifold. We also argue that $M\ltimes S^5$ never has codimension-two orbifold singularities, which generalizes an observation made in \cite{Aharony:2021zkr} for the orbifolded black hole.\footnote{Indeed orbifold singularities of codimension two are incompatible with supersymmetry in type IIB string theory (see e.g.~\cite{Headrick:2004hz}).} 

The subset $U_{(a)}\ltimes S^5$ of the 10D geometry $M\ltimes S^5$ admits the $d_a$-fold cover $\wt U_{(a)}\times S^5$, where $\wt U_{(a)}$ is the same as the one constructed in section \ref{sec:orbifold_singularity}. The metric on $\wt U_{(a)}\times S^5$ is found from \eqref{patch_uplift} by making the replacement $\phi\to\wt\phi$ inside $\dd s^2_5$ and $A^I_{(a)}$. Then we write
\begin{equation}
    \text{On }\,\wt U_{(a)}\times S^5\::\qquad\dd\psi^{(a)}_I+\ell^{-1}A_{(a)}^I=\dd\psi^{(a)}_I+\ell^{-1}\wt A_{(a)}^I+h_a^I\cdot\dd\wt\phi=\dd\chi^{(a)}_I+\ell^{-1}\wt A_{(a)}^I\:,
\end{equation}
where we used \eqref{eq:gaugeforPawithk} and have defined $\chi^{(a)}_I=\psi^{(a)}_I+h_a^I\cdot\wt\phi$. The coordinates $\chi^{(a)}_I$ are also $2\pi$-periodic, since shifting $\wt\phi$ by an element of $2\pi\Lambda_a$ only leads to a shift in $2\pi\bZ$ for $\chi^{(a)}_I$, considering that $h^I_a\in\Lambda_a^*$ and thus $h_a^I\cdot2\pi\Lambda_a\subset2\pi\bZ$.
Notice that the relation between $\chi^{(a)}_I$ and $\psi^{(a)}_I$ is the same as the one between $\chi$ and $\psi$ in the discussion of section \ref{sec:regular_gauge}. Since $\wt A_{(a)}^I$ is smooth, the metric on $\wt U_{(a)}\times S^5$, where the angles in $S^5$ are parametrized by the coordinates $\chi_I^{(a)}$, is manifestly smooth, and by the same logic as section \ref{sec:regular_gauge} we have that
\begin{equation}
    U_{(a)}\ltimes S^5=\Big(\wt U_{(a)}\times S^5\Big)/\Gamma_a\:,
\end{equation}
where $\Gamma_a$ acts as follows: for any $[u]=[(u_0,u_1,u_2)]\in\Gamma_a=\bZ^3/\Lambda_a$, $[u]$ acts on $\wt U_{(a)}$ by shifting $\wt\phi\to\wt\phi+2\pi\,u$, while its action on a point of $S^5$ is
\begin{equation}
\label{Gamma_on_S^5}
    [u]\cdot\big(\rho_1\,{\rm e}^{\ii\chi^{(a)}_1},\,\rho_2\,{\rm e}^{\ii\chi^{(a)}_2},\,\rho_3\,{\rm e}^{\ii\chi^{(a)}_3}\big)=\big(\rho_1\,{\rm e}^{\ii\chi^{(a)}_1+2\pi\ii\,u\cdot h^1_a},\,\rho_2\,{\rm e}^{\ii\chi^{(a)}_2+2\pi\ii\,u\cdot h^2_a},\,\rho_3\,{\rm e}^{\ii\chi^{(a)}_3+2\pi\ii\,u\cdot h^3_a}\big)\:.
\end{equation}
Notice that by construction the $\Gamma_a$ action leaves the coordinates $\psi^{(a)}_I=\chi^{(a)}_I-h_a^I\cdot\wt\phi$ invariant, but in order to discuss orbifold singularities it is more convenient to work with the $\chi^{(a)}_I$ coordinates instead, since the metric on $\wt U_{(a)}\times S^5$ is manifestly smooth only using the latter.

In section \ref{sec:orbifold_singularity} we argued that the action of $\Gamma_a$ on $\wt U_{(a)}$ has isotropy subgroups of orders $d_{\cD_{a-1}},d_{\cD_a},d_a$ on $\wt\cD_{a-1},\wt\cD_{a},\wt L_{a}$ respectively, and this implied that the orders of the orbifold singularities of the 5D geometry $M$ at $\cD_{a-1},\cD_{a},L_{a}$ are $d_{\cD_{a-1}},d_{\cD_a},d_a$ respectively.
We now turn our attention to the orders of the orbifold singularities of the 10D geometry $M\ltimes S^5$, which are found with a similar logic: they are equal to the orders of the isotropy subgroups of the action of $\Gamma_a$ on $\wt U_{(a)}\times S^5$.
For any point $(P,P')\in\wt U_{(a)}\times S^5$, $[u]\in\Gamma_a$ is an element of the isotropy subgroup at $(P,P')$ if and only if the action of $[u]$ leaves both $P$ and $P'$ invariant.
Therefore, the isotropy of the action of $\Gamma_a$ on $\wt U_{(a)}\times S^5$ at $(P,P')$ is the particular subgroup of the isotropy of the action of $\Gamma_a$ on $\wt U_{(a)}$ at $P$ that also leaves $P'$ invariant. The order of this isotropy subgroup equals the order of the orbifold singularity of the image of $(P,P')$ on the quotient $U_{(a)}\ltimes S^5$. This rule is sufficient to compute the orders of orbifold singularities at any point of the 10D geometry, however in the rest of this section we will focus on the two most important cases: we show that there are never codimension-two orbifold singularities, and we compute the orders of the (codimension-eight) orbifold singularities at the loci $L_a\ltimes(\Sigma_J\cap\Sigma_K)$, with $J\ne K$, which is sufficient to determine whether $M\ltimes S^5$ is a smooth manifold or not.

\paragraph{Absence of codimension-two singularities.}

For the uplifted geometry, codimension-two orbifold singularities can only be present at a generic point of $\cD_a\ltimes S^5$. Let $(P,P')\in\wt\cD_a\times S^5$ be a point with $\rho_I\ne0$ for all $I$. The $\bZ_{d_{\cD_a}}$ isotropy of the action of $\Gamma_a$ on $\wt\cD_a$ corresponds to elements $[k\,\widehat V^a]\in\Gamma_a$ for $k\in\bZ_{d_{\cD_a}}$, where $\widehat V^a$ denotes the primitive vector, such that $V^a = d_{\cD_a}\widehat V^a$, as in section \ref{sec:5Dgeometry}.
Since the action of the elements of $\Gamma_a$ on the coordinates of $S^5$ is given in \eqref{Gamma_on_S^5}, these leave $P'\in S^5$ invariant if and only if $k\,\widehat V^a\cdot h^I_a\in\bZ$ for all $I=1,2,3$. Using \eqref{proper_gauge_shift}, we can choose, modulo $\bZ^3$, $h^I_a=\ell^{-1}(\nu^I_a-\nu^I_0)$, from which we find $\widehat V^a\cdot h^I_a=(d_{\cD_a})^{-1}\,V^a\cdot h^I_a=-s^I_a/d_{\cD_a}$. Therefore the elements of the isotropy subgroup at $(P,P')$ are in one to one correspondence with $k\in\bZ_{d_{\cD_a}}$ such that 
\begin{equation}
    k\,s^I_a = 0\mod d_{\cD a}\,,\qquad I =1,2,3\,.
\end{equation}
The order of this isotropy subgroup is therefore gcd$(d_{\cD_a},s^1_a,s^2_a,s^3_a)$. However, the constraint \eqref{eq:thermodynamic_int_constraint} can be written as
\begin{equation}
\label{s_a_constraint_S5}
    s^1_a+s^2_a+s^3_a-n_0V^a_0+V^a_1+V^a_2=1\:,
\end{equation}
and since the left hand side is a multiple of $\text{gcd}(d_{\cD_a},s^1_a,s^2_a,s^3_a)=\text{gcd}(V^a_0,V^a_1,V^a_2,s^1_a,s^2_a,s^3_a)$, we conclude that gcd$(d_{\cD_a},s^1_a,s^2_a,s^3_a)=1$, or in other words on a generic point of $\cD_a\ltimes S^5$ there are no orbifold singularities, and in particular $M\ltimes S^5$ has no codimension-two orbifold singularities.

\paragraph{Conditions for a smooth ten-dimensional uplift.} Let us consider a point $(P,P')$ with $P\in\wt L_a$ and $P'\in\Sigma_J\cap\Sigma_K$, with $J\ne K$. Since every element of $\Gamma_a$ leaves $P$ fixed, the isotropy subgroup of the action $\Gamma_a$ at $(P,P')$ will be given by the elements of $\Gamma_a$ that leave \eqref{Gamma_on_S^5} invariant when $\rho_J=0=\rho_K$. 
These correspond to the kernel of the map $\Gamma_a\ni[u]\mapsto\exp(2\pi\ii\,u\cdot h^I_a)\in\,$U(1), where $I\in\{1,2,3\}$ is such that $I\ne J$ and $I\ne K$.
Since $d_ah^I_a\in\bZ^3$,%
\footnote{\label{d_ah^I_a_integers}The components of $d_ah^I_a$ are $d_a(h^I_a)_i=h_a^I\cdot(d_a e_i)$, with $(e_i)_j=\delta_{ij}$, and we have that $h_a^I\cdot(d_a e_i)\in\bZ$ since $h^I_a\in\Lambda_a^*$ and $d_ae_i\in\Lambda_a$. The latter follows from the identity 
$$
    d_ae_i=\det(V^{a-1},V^a,w^a)\,e_i=\det(e_i,V^a,w^a)\,V^{a-1}-\det(e_i,V^{a-1},w^a)\,V^a+\det(e_i,V^{a-1},V^a)\,w^a\:.
$$}
we have that 
\begin{equation}
    d_ah^I_a\cdot\bZ^3=\text{gcd}_{\,i\,=\,0,1,2\,}\big(d_a(h^I_a)_i\big)\cdot\bZ\:.
\end{equation}
We can then use the fact that for any integers $k_1$ and $k_2>0$ the set $(\frac{k_1}{k_2}\bZ)/\bZ$ has $k_2/$gcd$(k_1,k_2)$ elements, to conclude that  $(h^I_a\cdot\bZ^3)/\bZ$ has $d_a/\text{gcd}_{\,i\,=\,0,1,2\,}(d_a,\,d_a(h^I_a)_i)$ elements, each one corresponding to a distinct element of the image of $\Gamma_a\ni[u]\mapsto\exp(2\pi\ii\,u\cdot h^I_a)$.
Since $|\Gamma_a|=d_a$, the order of the kernel of this map is then $\text{gcd}_{\,i\,=\,0,1,2\,}(d_a,\,d_a(h^I_a)_i)$, and thus the order of the orbifold singularity at $L_a\ltimes (\Sigma_J\cap\Sigma_K)$, which we denote as $d_{a,I}$, is given by
\begin{equation}
\label{10D_singularity_h}
    d_{a,I}\,=\,\text{gcd}_{\,i\,=\,0,1,2\,}\big(d_a,\,d_a(h^I_a)_i\big)\:.
\end{equation}
The above formula can be rewritten in a more explicit form as follows:
\begin{equation}
\label{10D_singularity}
    d_{a,I}\,=\,\text{gcd}_{\,i\,=\,0,1,2\,}\big(d_a,\,V^{a-1}_i\,s^I_a-V^a_i\,s^I_{a-1}\big)\:,
\end{equation}
which only depends on the data specifying the ten-dimensional Killing vectors with contractible orbits.
In order to show that this is the case, let us first observe that modulo $\bZ^3$ we can choose $h^I_a=\ell^{-1}(\nu^I_a-\nu^I_0)$, where we have used \eqref{proper_gauge_shift}.
Then we have $V^{a-1}\cdot h^I_a=-s^I_{a-1}$ and $V^{a}\cdot h^I_a=-s^I_a$, and we can write
\begin{equation}
    V^{a-1}_j\,s^I_a-V^a_j\,s^I_{a-1}=\sum_{i=0,1,2} d_a(h^I_{a})_i\:\frac{V^{a-1}_iV^a_j-V^a_iV^{a-1}_j}{d_a}\:,
\end{equation}
where $(V^{a-1}_iV^a_j-V^a_iV^{a-1}_j)/d_a$ are integers, since they are either zero or $\pm\det(V^{a-1},V^a,e_k)/d_a$, which is an integer using \eqref{order_orbifold_singularity}.
This means that $d_a$ and $\{V^{a-1}_i\,s^I_a-V^a_i\,s^I_{a-1}\}_{i=0}^2$ can be written as sums of integer multiples of $d_a$ and $\{d_a(h^I_a)_i\}_{i=0}^2$, which implies that $\text{gcd}_{\,i\,=\,0,1,2\,}\big(d_a,\,V^{a-1}_i\,s^I_a-V^a_i\,s^I_{a-1}\big)$ is a multiple of $\text{gcd}_{\,i\,=\,0,1,2\,}\big(d_a,\,d_a(h^I_a)_i\big)$. The vice versa is also true, as can be easily seen by contracting the identity in footnote \ref{d_ah^I_a_integers} with $h^I_a$. Therefore the right hand sides of \eqref{10D_singularity_h} and \eqref{10D_singularity} are the same number.

The 10D geometry may have orbifold singularities only where one or more Killing vector vanish. At the loci $L_a\ltimes (\Sigma_J\cap\Sigma_K)$ four Killing vectors vanish simultaneously, and the $d_{a,I}$ are multiples of the orders of orbifold singularity of each locus where a subset of these four Killing vector vanishes. Therefore, if all the $d_{a,I}$ are equal to $1$ no locus where four or less Killing vectors vanish has an orbifold singularity, and there are no loci in $M\ltimes S^5$ where five or more Killing vectors vanish, so we conclude that
\begin{equation}
\label{10D_smoothness}
    M\ltimes S^5\:\text{ is a smooth manifold}\quad\Longleftrightarrow\quad d_{a,I}=1\qquad\forall\:a=1,\ldots,d\:,\quad\forall\:I=1,2,3\:.
\end{equation}


\subsection{Orbifolded black holes}
\label{OBH_uplift}

In this section we describe the uplift of the 5D orbifolded black holes whose geometry was discussed in section \ref{sec:OBH topology} and whose gauge field data was given in section \ref{sec:gauge_OBH}. These orbifolded black holes were first constructed in \cite{Aharony:2021zkr} directly in 10D, the construction given in this paper is equivalent to theirs after the uplift.

The three-dimensional bolts $\cD_a$ of the 5D geometry $M$ are uplifted to bolts $\cD_a\ltimes S^5$ of the 10D geometry $M\ltimes S^5$, and the Killing vectors vanishing at each one of these bolts are
\begin{equation}
\begin{aligned}
\label{OBH_10D_fan}
    \cD_0\ltimes S^5\::{}&\qquad\partial_{\phi_2}\:,\\
    \cD_1\ltimes S^5\::{}&\qquad m\,\partial_{\phi_0}+r_1\,\partial_{\phi_1}+r_2\,\partial_{\phi_2}+s^1\,\partial_{\psi_1}+s^2\,\partial_{\psi_2}+s^3\,\partial_{\psi_3}\:,\\
    \cD_2\ltimes S^5\::{}&\qquad\partial_{\phi_1}\:,
\end{aligned}
\end{equation}
where $\psi_I\,\equiv\,\psi^{(0)}_I$ are the $2\pi$-periodic angles of the $S^5$ at the asymptotic boundary, and all the components of the above vectors are integers. There are additionally three bolts  where $\partial_{\psi_I}$ vanishes:
\begin{equation}
    M\ltimes\Sigma_I\::\qquad\partial_{\psi_I}\:,\qquad I=1,2,3\:.
\end{equation}
The integers $s^I$, which from the perspective of the 5D geometries determine the discrete flat connections for the gauge fields $A^I$, in 10D specify the data of the fibration $M\ltimes S^5$. They are effectively only defined modulo $m$, since there is always a SL($6,\bZ$) redefinition of the angles $\phi_i,\psi_I$ that shifts each $s^I$ by an integer multiple of $m$ and does not change the fact that the Killing vectors that vanish at the poles of the $S^3$ in the boundary are $\partial_{\phi_1}$ and $\partial_{\phi_2}$. These coordinate changes are the 10D analogue of the 5D large gauge transformations that shift the $\varphi^I$ by integer multiples of $2\pi\ii$. The $s^I$ obey the constraint \eqref{s_a_constraint_S5}, which reads
\begin{equation}
    s^1+s^2+s^3=1+n_0\,m-r_1-r_2\:,
\end{equation}
for some integer $n_0$, which determines whether the Killing spinor is periodic/antiperiodic along the asymptotic $S^1$ generated by $\partial_{\phi_0}$ depending on whether $n_0$ is even/odd, according to the discussion of section \ref{sec:spinor_constraints}.

The orders $d_{a,I}$ of the orbifold singularities at the $\bT$-invariant two-dimensional loci $L_a\ltimes(\Sigma_J\cap\Sigma_K)$, with $J\ne K\ne I\ne J$, can be read from formula \eqref{10D_singularity}%
\footnote{With $s^I_1\,\equiv\,s^I$ and $s_0^I=0=s^I_2$.}
and they are given by
\begin{equation}
\label{10D_OBH_singularities}
    d_{1,I}=\text{gcd}(m,r_1,s^I)\:,\qquad d_{2,I}=\text{gcd}(m,r_2,s^I)\:,\qquad I=1,2,3\:.
\end{equation}
By \eqref{10D_smoothness}, the 10D orbifolded black hole solution is a smooth manifold if and only if the above numbers are all equal to $1$.

\subsection{Topological solitons}
\label{TS_uplift}

We now describe the uplift of the topological solitons (see section \ref{sec:TS topology} for a description of the five-dimensional geometry and section \ref{sec:gauge_TS} for its gauge topology).

The Killing vectors vanishing at the bolts $\cD_a\ltimes S^5$ of the 10D geometry $M\ltimes S^5$ are
\begin{equation}
\begin{aligned}
\label{TS_10D_fan}
    \cD_0\ltimes S^5\::{}&\qquad\partial_{\phi_2}\:,\\
    \cD_1\ltimes S^5\::{}&\qquad n_1\,\partial_{\phi_1}+n_2\,\partial_{\phi_2}+s^1\,\partial_{\psi_1}+s^2\,\partial_{\psi_2}+s^3\,\partial_{\psi_3}\:,\\
    \cD_2\ltimes S^5\::{}&\qquad\partial_{\phi_1}\:,
\end{aligned}
\end{equation}
where $\psi_I\,\equiv\,\psi^{(0)}_I$ are the $2\pi$-periodic angles of the $S^5$ at the asymptotic boundary, and there are also three bolts where $\partial_{\psi_I}$ vanishes:
\begin{equation}
    M\ltimes\Sigma_I\::\qquad\partial_{\psi_I}\:,\qquad I=1,2,3\:.
\end{equation}
In 5D the integers $s^I$ determine the magnetic fluxes of the gauge fields $A^I$ over the spindle in $\cD_1\cong S^1\times\text{Spindle}$, see equation \eqref{spindle_flux}, while in 10D they characterize the fibration $M\ltimes S^5$. There is no SL($6,\bZ$) transformation of the angles $\phi_i,\psi_I$ that leaves $\partial_{\phi_1}$, $\partial_{\phi_2}$ invariant and changes the components of the Killing vector that vanishes at $\cD_1\ltimes S^5$; in particular the value of the $s^I$ cannot be redefined, unlike the $s^I$ of the black holes of section \ref{OBH_uplift}.

Notice that \eqref{TS_10D_fan} can formally be obtained from \eqref{OBH_10D_fan} by sending $m\to0$ and $r_{1,2}\to n_{1,2}$, and it is easy to check that the same is true for the other relevant formulas, such as the constraint\footnote{The constraint~\eqref{eq:constraint10DTS} reduces, for $n_1=n_2=1$, to the condition previously discussed for smooth topological solitons in~\cite{Cassani:2015upa,Durgut:2021bpk}. In particular, it reproduces the obstruction identified in~\cite{Cassani:2015upa} to uplifting smooth topological solitons of minimal gauged supergravity to type IIB supergravity on $S^5$. Indeed, setting $s^1=s^2=s^3\equiv s$ gives $3s+1=0$, which admits no integer solutions. The situation changes when orbifold singularities are allowed in five dimensions (or when $n_{1,2}$ are allowed to be negative): for general $n_{1,2}$, the same constraint admits integer solutions whenever $n_1+n_2=1\mod3$.}
\begin{equation}\label{eq:constraint10DTS}
    s^1+s^2+s^3=1-n_1-n_2\:,
\end{equation}
and the orders $d_{a,I}$ of the orbifold singularities at $L_a\ltimes(\Sigma_J\cap\Sigma_K)$,
\begin{equation}\label{eq:smoothness10DTS}
    d_{1,I}=\text{gcd}(n_1,s^I)\:,\qquad d_{2,I}=\text{gcd}(n_2,s^I)\:,\qquad I=1,2,3\:.
\end{equation}
By \eqref{10D_smoothness}, the 10D topological soliton solution is a smooth manifold if and only if $d_{1,I}=d_{2,I}=1$ for $I=1,2,3$.


\section{Holographic match}
\label{sec:holographicmatch}

We finally match the on-shell actions of the orbifolded black holes and topological solitons derived in sections \ref{sec:actionBH} and \ref{sec:actionTS} with the predictions from the superconformal index of ${\cal N}=4$ SYM. To do so, we focus on the STU model with
\begin{equation}
\label{eq:holodictionary0}
     \frac{\pi\ell^3}{2G_5}=N^2\,,\qquad C_{IJK} = |\epsilon_{IJK}|\,,\qquad \kappa = \ell\,, \qquad 3\ell \,V_I = 1\,,\quad I =1,2,3\,,
\end{equation}
so that the 5D black holes and solitons may be uplifted to supersymmetric asymptotically AdS$_5 \times S^5$ solutions.
Since the CFT analysis of section \ref{sec:fieldtheory} was carried out for equal angular chemical potentials, $\tau = \sigma$, in this section we impose the corresponding restriction on the gravitational chemical potentials, i.e. $\omega_1 = \omega_2$. The map between the gravitational and CFT chemical potentials, then, reads
\begin{equation}\label{eq:chempotmap}
   \varphi^I = 2\pi \ii \Delta_I\,,\qquad  \omega_1 = \omega_2 = 2\pi \ii \tau\,.
\end{equation}
Under this map, the field-theoretic constraint \eqref{eq:constraintN=4SYM} is mapped onto the gravitational constraint \eqref{n_0_sugra}, where the choice of $n_0$ specifies the periodicity of the Killing spinor around the Euclidean time circle.

In section \ref{sec:holographicmatch_OBH} we will review the holographic match between orbifolded black holes and $\{m,N/m,r\}$ Hong-Liu solutions with finite $m,r$ established in \cite{Benini:2018ywd,Aharony:2021zkr}, and make some additional considerations about phase terms.
Then, in section \ref{sec:holographicmatch_TS} we match the on-shell action of the topological solitons with the contribution of $\{N/n,n,r\}$ Hong-Liu solutions to the superconformal index at finite $n,r$.

\subsection{Orbifolded black holes}
\label{sec:holographicmatch_OBH}

We first consider orbifolded black holes. We computed the large-$N$ limit of the $\{m,N/m,r\}$ Hong-Liu solutions at finite $m,r$ in section \ref{sec:orbifoldblackholesN=4}, their contribution to the logarithm of the superconformal index is given by \eqref{eq:orbifoldblackholesN=4}, which at the leading $\cO(N^2)$ order reads
\begin{equation}
    \log {\cal I}_{\{m,N/m,r\}} = - \frac{\ii\pi N^2}{m}\frac{\left[ m\Delta_1\right]_{m\tau+r}\left[ m\Delta_2\right]_{m\tau+r}\left[ m\Delta_3\right]_{m\tau+r}}{(m\tau+r)^2}+o(N^2)\:,
\end{equation}
where we have also substituted the definition \eqref{wt_tau_def} of $\wt\tau$ and set the $\delta$ defined in \eqref{eq:constraint02} to zero.%
\footnote{For the case $\delta=1$, the leading-order holographic match requires only minor changes: in $\log {\cal I}_{\{m,N/m,r\}}$ one would need to make the change $\left[ m\Delta_I\right]_{m\tau+r}\to\left[ m\Delta_I\right]'_{m\tau+r}\equiv\left[ m\Delta_I\right]_{m\tau+r}+1$, and the holographic dictionary would then be $(m)_{\text{CFT}}=-(m)_{\text{grav}}$, $(r)_{\text{CFT}}=-(r)_{\text{grav}}$, $(s_I)_{\text{CFT}}=1-(s^I)_{\text{grav}}$, $\varphi^I_1=-2\pi\ii\left[m\Delta_I\right]'_{m\tau+r}$.}
This leading order expression is valid for all finite $m,r$ and generic values of the chemical potentials.
Let us recall the definition \eqref{s_I_def_black_hole} for the field theory integers $s_I$,
\begin{equation}
\label{s_I_def_recall}
    s_I = m\Delta_I - \left[m\Delta_I\right]_{m\tau+r}\:,
\end{equation}
which we can use to rewrite the leading order of the $\{m,N/m,r\}$ contribution to the index as
\begin{equation}
    \log {\cal I}_{\{m,N/m,r\}} = - \frac{\ii\pi N^2}{m}\frac{\left( m\Delta_1-s_1\right)\left( m\Delta_2-s_2\right)\left( m\Delta_3-s_3\right)}{(m\tau+r)^2}+o(N^2)\:.
\end{equation}
We can compare the above with the supergravity result \eqref{eq:BH_OSA} for the on-shell action $I$, after setting $r_1=r_2\equiv r$ and substituting \eqref{eq:holodictionary0} and \eqref{eq:chempotmap} in the latter. 
For the moment, we focus on the terms depending on the chemical potentials, neglecting the phase terms in the second line of~\eqref{eq:BH_OSA}.
Indeed, while formally proportional to $N^2$, such phase terms can sometimes be equivalently regarded as subleading modulo $2\pi\ii$ (and viceversa), which makes the order of the phase ambiguous. Therefore it cannot be matched in general by a comparison valid only up to $o(N^2)$ corrections. For the leading-order terms, neglecting the phase, we, then, find
\begin{equation}
    \log {\cal I}_{\{m,N/m,r\}} = -I + o(N^2) \mod 2\pi\ii\,,
\end{equation}
under the following identifications that are obvious since we have been using matching notation between field theory and gravity already:
\begin{equation}
    (m)_{\text{CFT}}=(m)_{\text{grav}}\:,\qquad(r)_{\text{CFT}}=(r)_{\text{grav}}\:,\qquad(s_I)_{\text{CFT}}=(s^I)_{\text{grav}}\:.
\end{equation}
The first two identifications state that the $m,r$ parameters of the Hong-Liu solutions, in the large-$N$ limit where they are fixed, match the components of the Killing vector that vanishes in the bulk of the dual 5D geometry. Under this map, the integers are then constrained by
\begin{equation}\label{eq:integerconstraintholomatch}
    s^1 + s^2 + s^3 + 2r = 1 + mn_0\,,
\end{equation}
which is consistent with both \eqref{eq:constraintBHfromFT} and \eqref{OBH_constraints}.
The last identification, if we compare \eqref{s_I_def_recall}, \eqref{eq:chempotmap} and \eqref{s_a_def}, can be restated as
\begin{equation}
    \varphi^I_1=2\pi\ii\left[m\Delta_I\right]_{m\tau+r}\:.
\end{equation}
The field theory relation \eqref{eq:constraint02} then perfectly matches the supergravity constraint \eqref{thermodynamic_constraint_1} on the $\varphi^I_1$ provided that we set $\delta=0$ in the former, as mentioned before.

\paragraph{Comments on the phase terms.}

We now revisit the phase terms neglected in the previous comparison.
We focus on the particular case when gcd$(m,r,s_I)=1$ for all $I=1,2,3$, which using \eqref{10D_OBH_singularities} corresponds to the absence of orbifold singularities in the 10D black hole geometry. Then the field theory expression \eqref{eq:orbifoldblackholesN=4} is also valid up to exponentially suppressed terms:
\begin{equation}
\label{OBH_field_theory_up_to_logN}
    \log {\cal I}_{\{m,N/m,r\}} = -\frac{\ii\pi N^2}{m}\frac{\left( m\Delta_1-s_1\right)\left( m\Delta_2-s_2\right)\left( m\Delta_3-s_3\right)}{(m\tau+r)^2}+\log N + \,(\text{$N$-independent})\:.
\end{equation}
%
In particular, in the field-theory result there are no purely imaginary terms that depends on $N$. We should compare this prediction with the terms in the second line of the on-shell action \eqref{eq:BH_OSA}.

Let us first consider the case where gcd$(m,r)=1$, which on the supergravity side is equivalent to the demand that there are no orbifold singularities in the 5D geometry. Then the supergravity on-shell action, compared to the field-theory results, contains the additional phase term given by \eqref{OBH_smooth_phase2}, which using \eqref{eq:holodictionary0} we can rewrite as
\begin{equation}
     \pi\ii\,\frac{N^2}{m^2}\,s^1s^2s^3\,m(m+1)\Big(w^1_0w^2_0+m(n_0+w^1_1+w^2_2)\Big)\mod2\pi\ii\:,
\end{equation}
where the $w^a_i$ are any integers that satisfy $mw^1_1-rw^1_0=mw^2_2-rw^2_0=\text{gcd}(m,r)$. Using the fact that in the field-theory analysis $N$ is a multiple of $m$, the above phase is then zero modulo $2\pi\ii$, since $m(m+1)$ is always even and all the other terms other than the $\pi\ii$ factor are integers. We therefore find a perfect match between field theory and gravity,
\begin{equation}
    \log {\cal I}_{\{m,N/m,r\}} = -I +\log N + \,(\text{$N$-independent})  \mod 2\pi\ii\,,\qquad\text{if\: gcd}(m,r)=1\:,
\end{equation}
where the equality holds up to exponentially suppressed terms.

At last, let us comment on the gcd$(m,r) > 1$ case. Compared to the field theory result \eqref{OBH_field_theory_up_to_logN}, the on-shell action \eqref{eq:BH_OSA} contains additional phase terms in its second line, whose value depends on the choice of vector $W$ that specifies the blow-up resolution for the 6D extension used to define the Chern-Simons terms.
One could then think that the analysis on the supergravity side is incomplete, and that some additional ingredient is required to fix the ambiguous phase.
A similar ambiguity arises for the topological solitons discussed in the next section, where it is resolved by imposing the divisibility condition $N/n^2\in\mathbb Z$, derived in the dual field-theory analysis around \eqref{eq:divisibility} to avoid cancellations among competing BA contributions. This suggests that an analogous condition might resolve the phase ambiguity also for orbifolded black holes. We, indeed, already observed that, even when ${\rm gcd}(m,r)=1$, the field-theory input $N/m\in\mathbb Z$ plays an important role in matching the phase terms between field theory and gravity. 
To investigate this possibility, let us rewrite the second line of~\eqref{eq:BH_OSA} with $r_1=r_2\equiv r$ as
\begin{equation}\label{eq:phaseOSABHgeneral}
    \ii\pi\Biggl( \frac{N}{m\,{\rm gcd}(m,r)}\Biggr)^2 m\,s^1 s^2 s^3\left(mx_1 + w_0^1\right)\left( mx_2 + w_0^2\right)\,,
\end{equation}
where we used the identity
\begin{equation}\label{eq:auxiliarystep}
    \frac{W_0}{m W_{1,2} - r W_0} = \frac{m x_{1,2} + w_0^{1,2}}{{\rm gcd}(m,r)}\,,
\end{equation}
which follows from the definition of $x_{1,2}$ in \eqref{x_int_def} and the identities $m w_a^a-rw_0^a={\rm gcd}(m,r)$, $a=1,2$. We find that this phase belongs to $2\pi \ii \mathbb Z$ provided we impose 
\begin{equation}
    \frac{N}{m\,{\rm gcd}(m,r)}\in\mathbb Z\,.
\end{equation}
Indeed, under this assumption,~\eqref{eq:phaseOSABHgeneral} immediately belongs to $2\pi\ii\bZ$ whenever $m$ is even or at least one of the $s^I$ is even. When $m$ and all three $s^I$ are odd, the constraint \eqref{eq:integerconstraintholomatch}, together with the spin$^c$ condition \eqref{eq:spincOBH}, implies that $\left(mx_1 + w_0^1\right)\left( mx_2 + w_0^2\right)\in 2\mathbb Z$.\footnote{Eq.~\eqref{eq:integerconstraintholomatch} implies $n_0\in2\mathbb Z$ when $m$ and all $s^I$ are odd. The spin$^c$ condition~\eqref{eq:spincOBH}, then, gives $W_1+W_2=1\mod2$. Consequently, the two integers $(mW_a-rW_0)$, with $a=1,2$, are necessarily one odd and one even, since $\sum_{a=1,2}(mW_a-rW_0)= 1\mod 2$. On the other hand,~\eqref{eq:auxiliarystep} implies $(mx_1+w_0^1)(mW_1-rW_0)=(mx_2+w_0^2)(mW_2-rW_0)=gW_0$.
Since one of the factors $mW_a-rW_0$ is even and the other is odd, this identity requires at least one of the integers $mx_a+w_0^a$ to be even, thereby proving the claim.}
Thus, this divisibility condition is sufficient to eliminate the phase ambiguity for orbifolded black holes, modulo $2\pi\ii$. Although we have not been able to establish a first-principles justification for this condition, one may wonder whether a mechanism analogous to the one discussed around \eqref{eq:divisibility}, possibly involving configurations beyond those considered in this paper, may also be at work here. We leave this possibility for future investigation.


\subsection{Topological solitons}
\label{sec:holographicmatch_TS}

We finally show that the on-shell action for the horizonless orbifold geometries, derived in section \ref{sec:actionTS}, reproduces the large-$N$ prediction from the dual superconformal index, obtained in \eqref{eq:largeNlogIfinal}. 
Using \eqref{eq:holodictionary0} and \eqref{eq:chempotmap}, we first rewrite on shell action \eqref{Soliton_OSA} for the soliton with $n_1=n_2\equiv \epsilon\,n$, where $\epsilon^2=1$ and $n>0$, which then reads
\begin{equation}\label{eq:action_TS0}
	I=2\pi\ii\,\frac{N^2}{n^2}\bigg(\frac1{4}\:|\epsilon^{IJK}|\:\Delta_I\,s_J\,s_K+\frac\epsilon n\,s_1\,s_2\,s_3\:\tau
		\bigg)+\pi\ii\,\frac{N^2}{n^2}\,s_1\,s_2\,s_3\,\big(\wt W_1+\wt W_2\big)\:,
\end{equation}
where we have lowered the index $s^I\to s_I$ for ease of notation and raised the indices of $\epsilon_{IJK}$ using $\delta^{IJ}$. 

We can now rewrite the field-theory result \eqref{eq:largeNlogIfinal} in the same form. Recall that in general we have the following leading-order expression
\begin{equation}
\begin{aligned}
\label{TS_field_theory_matchable1}
\log {\cal I}_{\{N/n,n,r\}} ={}& \sum_{I=1}^3 {\cal P}_I\,\Delta_I + {\cal J}\,\tau +o(N^2)\,,\\[1mm]
{\cal P}_I ={}& -2\pi \ii\,\frac{N^2}{n^2}\:\frac{p_I\left(p_I-1\right)}{2}\,,
\\[1mm]
{\cal J} ={}& 2\pi \ii \,\frac{N^2}{n^3}\:\frac{n\left(1-n^2\right) + \sum_{I=1}^3 p_I \left( p_I-1\right) \left( 2p_I -1+3n\right)}{6}\,.
\end{aligned}
\end{equation}
where also recall that the integers $p_I$ are defined by \eqref{eq:pdelta}, namely
\begin{equation}
    p_I=\Bigl\lfloor n\,\frac{{\rm Im}\Delta_I}{{\rm Im}\tau}\Bigr\rfloor -n +1\:,
\end{equation}
and obey the constraint \eqref{eq:intconstraintN=4SYM}. 
As above, we first focus on the terms depending on the chemical potentials, momentarily neglecting the phase terms on both sides of the duality. 
We will return to their match below. 

\paragraph{Matching leading-order terms.}

In order to compare the field-theory expression in \eqref{TS_field_theory_matchable1} with the gravitational result, we first need to specify the map between the integers $p_I$ and the gravitational fluxes $s_I$. We find that the identification
\begin{equation}\label{eq:mapsIpI}
    s_I=\epsilon\,(p_J+p_K-1)\:,\qquad\text{for }J,K\:\text{ such that }\:|\epsilon_{IJK}|=1\:,
\end{equation}
satisfies all the requirements and leads to a perfect match.
First, using \eqref{eq:intconstraintN=4SYM}, we can express \eqref{eq:mapsIpI} as
\begin{equation}\label{eq:mapsIpI2}
    s_I = \frac{1+\epsilon}{2}-\epsilon\left( p_I +n\right)\,,
\end{equation}
which also implies
\begin{equation}
    \sum_{I=1}^3s_I=2\epsilon\sum_{I=1}^3p_I-3\epsilon=1-2\epsilon n\:.
\end{equation}
This exactly reproduces the gravitational constraint that the soliton fluxes $s_I$ obey \eqref{TS_constraint2}. 
Furthermore, we find
\begin{equation}
\label{flux_quadratic}
    s^Js^K=(p_I+p_J-1)(p_I+p_K-1)=p_I(p_I-1)+\mu=-\frac{2n^2\,\cP_I}{2\pi\ii\,N^2}+\mu\:,
\end{equation}
where $I,J,K$ are such that $|\epsilon_{IJK}|=1$ and for convenience we have defined an integer $\mu$ as
\begin{equation}\label{def:mu}
    \mu\,\equiv\,1-\sum_{I=1}^3p_I+\sum_{I<J}^3p_I\,p_J\:.
\end{equation}
Similarly, simple algebraic manipulations give
\begin{equation}
\label{flux_cubic}
	\epsilon\,s_1\,s_2\,s_3=-\frac{n^3\,\cJ}{2\pi\ii\,N^2}-n\mu-\frac16\underbrace{\big(n-2+\textstyle\sum_{I=1}^3p_I\big)\big(n-1+\textstyle\sum_{I=1}^3p_I\big)}_{=\,0}\big(n+3-2\textstyle\sum_{I=1}^3p_I\big)\:,
\end{equation}
where either $(n-2+\sum_{I=1}^3p_I)$ or $(n-1+\sum_{I=1}^3p_I)$ must vanish as a consequence of the constraint \eqref{eq:intconstraintN=4SYM}.
Combining \eqref{flux_quadratic} and \eqref{flux_cubic}, we can rewrite the following combination as
\begin{equation}
\label{PD_Jtau}
    \sum_{I=1}^3 {\cal P}_I\,\Delta_I + {\cal J}\,\tau=-2\pi\ii\,\frac{N^2}{n^2}
        \bigg(\frac1{4}\:|\epsilon^{IJK}|\:\Delta_I\,s_J\,s_K+\frac\epsilon n\,s_1\,s_2\,s_3\:\tau\bigg)
        +\pi\ii\,\frac{N^2}{n^2}\,\mu\,\underbrace{\big(\Delta_1+\Delta_2+\Delta_3-2\tau\big)}_{=\,n_0}\:.
\end{equation}
Again, 
we neglect for the moment the above phase term $\pi\ii(N/n)^2n_0\mu$, together with the other phase terms. We, therefore, obtain
\begin{equation}
    \log {\cal I}_{\{N/n,n,r\}} = -2\pi\ii\,\frac{N^2}{n^2}
        \bigg(\frac1{4}\:|\epsilon^{IJK}|\:\Delta_I\,s_J\,s_K+\frac\epsilon n\,s_1\,s_2\,s_3\:\tau\bigg) + o(N^2)\mod 2\pi \ii\,.
\end{equation}
Comparison with the gravitational result \eqref{eq:action_TS0} then gives
\begin{equation}
    \log {\cal I}_{\{N/n,n,r\}} = -I + o(N^2) \mod 2\pi \ii\,.
\end{equation}

Before turning to the analysis of the phase terms, let us discuss a further consistency check on the identification \eqref{eq:mapsIpI}. As discussed around \eqref{eq:mapBHtoTS}, the gravitational on-shell action of the topological solitons can also be obtained from the action of the orbifolded black holes in the formal limit $m\to 0$. We now discuss whether the holographic expressions for the integers $s^I$ are consistent with this limit. Using \eqref{eq:mapsIpI2}, the integer $s^I$ for the topological soliton can be written in field-theory variables as
\begin{equation}\label{eq:sITS}
    s^I = \frac{1-\epsilon}{2} - \epsilon \Bigl\lfloor n\,\frac{{\rm Im}\Delta_I}{{\rm Im}\tau}\Bigr\rfloor\,,
\end{equation}
with $n{\rm Im}\Delta_I/{\rm Im}\tau\notin\mathbb Z$.
Recall that the integers $s_{\text{BH}}^I$ corresponding to the orbifolded black holes were instead defined using field theory variables in \eqref{s_I_def_black_hole} as
\begin{equation}\label{eq:sIBH}
    s^I_{\text{BH}} =1 + \Biggl\lfloor m_{\text{BH}} \frac{{\rm Im}\tau{\rm Re}\Delta_I - {\rm Re}\tau {\rm Im}\Delta_I}{{\rm Im}\tau}-r_{\text{BH}} \,\frac{{\rm Im}\Delta_I}{{\rm Im\tau}}\Biggr\rfloor \,.
\end{equation}
Notice that here we are using the subscript ``BH'' to distinguish between the values of the integers in the two separate regimes. Taking the formal $m_{\text{BH}}\to 0$ limit, together with the identification $r_{\text{BH}} \to \epsilon n$ (following from \eqref{eq:mapBHtoTS}), gives
\begin{equation}
    s^I_{\text{BH}} \to 1 + \Bigl\lfloor-\epsilon n \,\frac{{\rm Im}\Delta_I}{{\rm Im\tau}}\Bigr\rfloor  = \frac{1-\epsilon}{2}-\epsilon\Bigl\lfloor n \,\frac{{\rm Im}\Delta_I}{{\rm Im\tau}}\Bigr\rfloor \,,
\end{equation}
which exactly reproduces \eqref{eq:sITS}. Thus, the holographic identification of the soliton fluxes \eqref{eq:mapsIpI} is consistent with the formal $m\to0$ limit of the corresponding black hole integers. 

We finally observe that the identification \eqref{eq:sITS} implies that, although more general configurations can be considered on the supergravity side, the gravitational fluxes captured by the HL configurations \eqref{eq:largeNTS} within the domain \eqref{eq:convergencedomain} are restricted to
\begin{equation}
\label{eq:rangesITS}
\begin{aligned}
    &1-2n\leq s^I\leq 0 \,,\qquad \sum_{I=1}^3s^I +2n =1\,,\quad \text{with}\quad \epsilon =1\,,
    \\[1mm]
    &1\leq s^I\leq 2n-1 \,,\qquad \sum_{I=1}^3s^I -2n =1\,,\quad \text{with}\quad \epsilon =-1\,.
    \end{aligned}
\end{equation}
Nonetheless, we observe that the holographic match described here formally works even when the superconformal index is analytically continued outside its domain of convergence \eqref{eq:convergencedomain}. 

\paragraph{Matching the phase terms.} 

We now focus on the phase terms scaling with $N$ neglected in the previous analysis. Their matching requires keeping track of the subleading contributions to the field-theory expansion (see around \eqref{eq:largeNphase}). To this end, we restrict to the coprimality condition \eqref{eq:gcdcond0}, under which the perturbative large-$N$ expansion of the HL solutions was derived. 
Using \eqref{eq:mapsIpI2}, the condition \eqref{eq:gcdcond0} corresponds to
\begin{equation}\label{eq:gcd_cond_sI}
    {\rm gcd}\left(s_I,n\right) =1\,,\qquad I=1,2,3\,.
\end{equation}
As argued in section \ref{sec:uplift}, this is also the condition ensuring that the corresponding ten-dimensional uplifts are smooth (see~\eqref{eq:smoothness10DTS}). We therefore restrict the following analysis to this class of solutions. 

A main feature of the field-theory results obtained in section \ref{sec:largeNTS} is that the integer $r$ of the $\{N/n,n,r\}$ HL solutions enters only through a non-trivial phase at subleading order. Therefore, we can consider the sum over HL solutions with different values of $r$, which schematically gives using \eqref{eq:logIfinal}
\begin{equation}
    \sum_{r=0}^{n-1}{\cal I}_{\{N/n,n,r\}} = {\cal I}_{\{N/n,n,0\}}\Biggl[ \sum_{r=0}^{n-1}{\rm e}^{2\pi\ii r \,\frac{N}{n^2} \,\mathtt j_{(n,p_I)}} +{\cal O}({\rm e}^{-N})\Biggr]\,,
\end{equation}
where the integer $\mathtt j_{(n,p_I)}$ was defined in \eqref{eq:mathttj}. As shown around \eqref{eq:sumrphases}, this sum vanishes (at all perturbative orders captured by our calculation), unless the divisibility condition
\begin{equation}
    \label{eq:divisibility_grav}
    \frac{N}{n^2}\in\mathbb Z\,
\end{equation}
is satisfied. When this holds, the sum gives 
\begin{equation}\label{eq:indexrresummed}
    \sum_{r=0}^{n-1}{\cal I}_{\{N/n,n,r\}} = {\cal I}_{\{N/n,n,0\}}\Bigl[ n +{\cal O}({\rm e}^{-N})\Bigr] \,. 
\end{equation}
We will henceforth impose both the coprimality condition \eqref{eq:gcd_cond_sI} and the divisibility \eqref{eq:divisibility_grav}. As we will see, the latter not only prevents the cancellations among the different HL solutions, but also eliminates the dependence of the gravitational phase on the auxiliary vector $\wt W$, which parametrizes the residual gauge ambiguity in the final on-shell action \eqref{Soliton_OSA}. We now show that, under these assumptions, the field-theory and gravitational phases agree.   

On the field-theory side, evaluating the sum in \eqref{eq:indexrresummed} amounts to computing ${\cal I}_{\{N/n,n,0\}}$, up to an ${\cal O}(1)$ prefactor. We do so, by specializing \eqref{eq:logIfinal} to $r=0$:
\begin{equation}
\begin{aligned}
\label{TS_field_theory_matchable2}
\log {\cal I}_{\{N/n,n,0\}} ={}& \sum_{I=1}^3 {\cal P}_I\,\Delta_I + {\cal J}\,\tau + \Psi+\log N + \,(\text{$N$-independent}) \mod 2\pi \ii\,,\\[1mm]
\Psi={}&\pi\ii\,\frac{N^2}{n^2}\:\frac{n\left(n+ \epsilon -2\right) + \sum_{I=1}^3 p_I\left(p_I -1\right)}{2}\:\,,
\end{aligned}
\end{equation}
where ${\cal P}_I$ and ${\cal J}$ were given in \eqref{TS_field_theory_matchable1}. 
Using the definition of $\mu$ in \eqref{def:mu}, we find
\begin{equation}
    \sum_{I=1}^3p_I(p_I-1)=-2\mu+\big(\textstyle\sum_{I=1}^3p_I-1\big)\big(\textstyle\sum_{I=1}^3p_I-2\big)=
        -2\mu+\left(n-\frac{\epsilon+1}2\right)\left(n-\frac{\epsilon-1}2\right)\:,
\end{equation}
where the second step follows from the constraint \eqref{eq:intconstraintN=4SYM}. Substituting this into $\Psi$, we obtain
\begin{equation}
    \Psi=\pi\ii\,\frac{N^2}{n^2}\,\big(n(n-1)-\mu\big)=-\pi\ii\,\frac{N^2}{n^2}\,\mu\mod2\pi\ii\,
\end{equation}
where we have used the fact that $n(n-1)$ is even and $N/n \in \mathbb Z$.
Combining this expression with the phase neglected from \eqref{PD_Jtau}, we obtain the total field-theory phase
\begin{equation}\label{eq:N=4FTphase}
 \Psi + \pi \ii \,\frac{N^2}{n^2}\,n_0\mu =    \pi\ii\,\frac{N^2}{n^2}\,\mu\,\big(n_0-1\big)\mod2\pi\ii\:.
\end{equation}
This should be compared with the gravitational phase appearing in~\eqref{eq:action_TS0}. To simplify this, we recall the condition on the auxiliary vector \eqref{TS_n_W}, which implies
\begin{equation}
\label{gravity_soliton_phase_N4SYM}
     \pi\ii\,\frac{N^2}{n^2}\,s_1\,s_2\,s_3\,\big(\wt W_1+\wt W_2\big)=\pi\ii\,\frac{N^2}{n^2}\,s_1\,s_2\,s_3\,\big(n_0+1\big)\mod2\pi\ii\qquad\text{for }\frac N{n^2}\in\bZ\:.
 \end{equation}
This shows explicitly that the divisibility condition emerging from the field-theory analysis is sufficient to remove the residual gauge ambiguity of the gravitational action.
The matching with the gravitational phase \eqref{gravity_soliton_phase_N4SYM} now follows from the observation that
\begin{equation}
\label{mu_mod2}
    \mu=s_1\,s_2\,s_3\mod2\:,
\end{equation}
where $\mu$ was defined in \eqref{def:mu}.
Indeed, if we start from the polynomial identity
\begin{equation}
    (x+p_1)(x+p_2)(x+p_3)=x^3+x^2\sum_{I=1}^3p_I+x\sum_{I<J}p_I\,p_J+p_1\,p_2\,p_3
\end{equation}
and plug $x=1-\sum_{I=1}^3p_I$, on the left hand side we get $-\epsilon\,s_1\,s_2\,s_3$, which modulo $2$
is the same as $s_1\,s_2\,s_3$. On the right hand side, modulo $2$ we can ignore all exponents and minus signs,
and since $(1+\sum_{I=1}^3p_I)\sum_{I=1}^3p_I$ is even we get
\begin{equation}
\begin{aligned}
    s_1\,s_2\,s_3={}&\big(\textstyle\sum_{I=1}^3p_I+1\big)+\big(\textstyle\sum_{I=1}^3p_I+1\big)\sum_{I<J}p_I\,p_J+p_1\,p_2\,p_3\mod2=\\
    ={}&\mu+\big(\textstyle\sum_{I=1}^3p_I\big)\big(\textstyle\sum_{I=1}^3\sum_{I<J}p_I\,p_J\big)+p_1\,p_2\,p_3\mod2\:.
\end{aligned}
\end{equation}
If we expand $\big(\textstyle\sum_{I=1}^3p_I\big)\big(\textstyle\sum_{I=1}^3\sum_{I<J}p_I\,p_J\big)+p_1\,p_2\,p_3$ and drop all the exponents
it is easy to see that all its coefficients are even, which then proves \eqref{mu_mod2}. 

We can therefore rewrite the phase \eqref{eq:N=4FTphase} as
\begin{equation}
\begin{aligned}
    \Psi + \pi \ii \,\frac{N^2}{n^2}\,n_0\mu &= \pi \ii\, \frac{N^2}{n^2}\,s_1\,s_2\,s_3\left(n_0-1\right) \mod 2\pi \ii
    \\[1mm]
    &=- \pi \ii\, \frac{N^2}{n^2}\,s_1\,s_2\,s_3\left(n_0+1\right) \mod 2\pi \ii\,,
    \end{aligned}
\end{equation}
which is precisely minus the gravitational phase \eqref{gravity_soliton_phase_N4SYM}. This completes our holographic match for the case when \eqref{eq:gcd_cond_sI} and \eqref{eq:divisibility_grav} are satisfied,
\begin{equation}
    \log {\cal I}_{\{N/n,n,r\}}=\log {\cal I}_{\{N/n,n,0\}} = -I + \log N + \,(\text{$N$-independent})\mod 2\pi \ii\,,
\end{equation}
with all identifications being valid up to exponentially suppressed terms.


\section{Discussion}\label{sec:discussion}

The superconformal index of four-dimensional ${\cal N}=4$ SYM at large $N$ displays an intricate structure of complex saddles. In this work, we have shown that one can identify a family of large-$N$ contributions which reproduce the gravitational on-shell actions of horizonless topological solitons of five-dimensional ${\cal N}=2$ gauged supergravity. 

We first studied the superconformal index using the Bethe-Ansatz formalism, revisiting the analysis of the well-known Hong-Liu (HL) solutions, denoted by $\{m,n,r\}$. 
Unlike previous analyses, which considered a large-$N$ regime with $n$ of order $N$ and $m$, $r$ fixed, 
we especially focused on the regime in which $m$ is of order $N$, with $n$ and $r$ fixed. We found that the leading large-$N$ contribution is linear in the chemical potentials refining the index and depends on the integers $n$ and $p_I$, introduced in \eqref{eq:pdelta}, but not on $r$. By studying the subleading terms in the large-$N$ expansion, we were able to keep track of the non-trivial phase terms needed to obtain a precise holographic match. Furthermore, we found that the integer $r$, which only appears through a phase term at subleading order, plays a non-trivial role. Indeed, the sum over HL solutions with different $r$ vanishes (at all orders captured by our analysis) unless the divisibility condition $m/n\in\mathbb Z$ is imposed. 
Our results concerning the subleading terms at large $N$, however, hold under the coprimality condition \eqref{eq:gcdcond0}, which was imposed in appendix \ref{app:Jacobian} to simplify the computation of the Jacobian. We recall that this was later interpreted as a smoothness condition for the ten-dimensional uplift to type IIB supergravity on $S^5$ for the dual gravitational geometries. It should be possible to extend the computation of the Jacobian relaxing the coprimality restriction, and then revisit the divisibility condition.

We then turned our attention to five-dimensional gauged supergravity. The holographic match of section \ref{sec:holographicmatch} requires computing the on-shell action of certain AdS$_5$ solutions with U$(1)^3$ isometry group and with orbifold singularities, which were not considered in previous literature. 
To this end, we performed a general analysis of the asymptotically AdS$_5$ orbifold geometries with U$(1)^3$ isometry, thereby extending the results of~\cite{Colombo:2025ihp,Colombo:2025yqy}. First, we revisited the regularity conditions for the gauge fields and the resulting quantization conditions for the gauges, as discussed in section \ref{sec:gauge_fields}; second, we obtained the localization formula for the on-shell action, presented in Eq.~\eqref{eq:localizedaction_final}. The final formula turns out to be a simple extension of the one already appearing in~\cite{Colombo:2025yqy}; however, the different quantization conditions associated with the orbifold data introduce further subtleties related to the gauge invariance of the Chern-Simons action that we discussed, especially in the treatment of the phase terms in the on-shell action.

We finally focused on configurations with a single compact bolt, describing either orbifolds of supersymmetric AdS$_5$ black holes (also considered in~\cite{Aharony:2021zkr}), or horizonless topological solitons with orbifold singularities, generalizing those studied e.g.~in~\cite{Chong:2005hr,Cassani:2015upa,Durgut:2021bpk}. 
The on-shell action of the latter turns out to be linear in the chemical potentials, and we were able to establish a precise holographic match between the leading large-$N$ contribution to the index and the gravitational on-shell action, including the phase terms. Matching these phases required imposing the divisibility condition \eqref{eq:divisibility}.  Interestingly, we observed that this condition, once imposed, also removes the dependence of the phase terms of the gravitational action on the auxiliary vector used to define the Chern-Simons action through a six-dimensional filling, suggesting a possible connection with the global consistency of the Chern-Simons terms. We also revisited the holographic match for the orbifolded black holes, including the treatment of the subtle phase terms. This match revealed a puzzle, that can be also solved by assuming a suitable divisibility condition. It would be interesting to develop a purely gravitational understanding of the origin of the divisibility conditions.
It should be also possible to push the holographic match further beyond the order we considered. This would require studying more the ${\cal O}(1)$ contributions to \eqref{eq:logIfinal}, possibly adapting the approach of~\cite{GonzalezLezcano:2020yeb,Mamroud:2022msu} to the present setup.

\paragraph{Extensions and open questions: supergravity side.} 

Our results suggest that asymptotically AdS$_5$ horizonless orbifolds contribute to the gravitational path integral computed by the dual superconformal index. This is consistent with the recent findings of~\cite{Cassani:2026njv,Lee:2026xzq} identifying contributions from horizonless $({\rm AdS}_3 \times S^3)/\mathbb Z_k$ geometries to the polar sector of the D1-D5 elliptic genus. From the gravitational perspective, different criteria have been proposed to assess the admissibility of complex gravitational solutions as saddles of the gravitational path integral, including the KSW criterion~\cite{Witten:2021nzp} (recently applied to supersymmetric AdS$_5$ black holes in~\cite{BenettiGenolini:2026raa,Krishna:2026rma,Billiato:2026ksz}), the D-brane stability criterion~\cite{Aharony:2021zkr} (see \cite{BenettiGenolini:2026hmz,BenettiGenolini:2026ojt} for the localization of the action of probe branes), and the analysis of the gravitational integration contours using Picard-Lefschetz theory (recently also explored for AdS$_5$ black holes in~\cite{Kolanowski:2026ylt}). A relevant question is whether the (Euclidean) topological solitons indeed satisfy these conditions, as our analysis would suggest. Perhaps, one could start by applying these criteria to solitons for which an explicit metric is known, such as those studied in~\cite{Chong:2005hr,Cassani:2015upa,Durgut:2021bpk}. This might also shed light on the gravitational origin of the quantization, divisibility conditions and the allowed ranges of the integer parameters (see e.g.~\eqref{eq:rangesITS}), currently imported from the field-theory analysis.

While we have derived the on-shell action by starting from AdS$_5$ solutions of five-dimensional supergravity, it should be possible to reproduce our results through a calculation performed directly in the ten-dimensional, asymptotically AdS$_5\times S^5$ setup. Since the structure of the singular loci changes upon uplifting the solutions to 10D, it would be interesting to understand how the subtleties in the five-dimensional computation are reflected in, or possibly resolved by, the ten-dimensional approach. To this end, one possibility would be to apply equivariant localization in type IIB supergravity~\cite{Couzens:2026xmi}. 

Finally, it would be interesting to investigate whether the saddle degeneracies studied in~\cite{Cassani:2026cqp} have an analogue for the horizonless configurations considered here.

\paragraph{Extensions and open questions: field-theory side.} 

While the supergravity analysis allows for independent angular chemical potentials $\omega_{1,2}$, the field-theory analysis was restricted to $\tau = \sigma$, corresponding to $\omega_1 = \omega_2$, which considerably simplifies the Bethe Ansatz formula. Extending the analysis to $\tau \neq \sigma$ should be possible, for instance, along the lines of~\cite{Colombo:2021kbb,Aharony:2024ntg}.

The HL solutions provide a universal family of solutions to the Bethe-Ansatz Equations for four-dimensional ${\cal N}=1$ toric quiver gauge theories. The same large-$m$ limit considered here can therefore be applied in more general theories, where we expect analogous large-$N$ contributions linear in the chemical potentials. The analysis of the subleading terms, nevertheless, may differ. 

The discussion in section \ref{secis:modular} revealed that a modular transformation can generate a family of black hole HL solutions from one corresponding to a horizonless orbifold geometry.
An interesting question is whether this connection can suggest a reorganization principle for the Bethe-Ansatz formula for ${\cal N}=4$ SYM analogous to the one underlying the Farey-tail expansion in AdS$_3$/CFT$_2$ holography~\cite{Dijkgraaf:2000fq}, where the black hole contributions are entirely included via modular transformations from a finite set of polar contributions. Related comments highlighting the role of modularity for the superconformal index have also previously appeared e.g. in~\cite{Cabo-Bizet:2019eaf,Jejjala:2021hlt} (see also~\cite{Hong:2021bzg}).

Finally, we hope that our results may help develop a holographic interpretation of the microscopic states dual to (the Lorentzian counterparts of) the horizonless configurations considered here.
To this end, a way forward may be offered by the conjecture advanced in a series of papers, including~\cite{Choi:2023znd,Choi:2023vdm,Chang:2024zqi}, which distinguishes between monotone and fortuitous BPS states. According to this proposal, (a subset of) monotone states are expected to correspond to smooth horizonless geometries, while fortuitous states are conjectured to account for typical black hole microstates. It would be interesting to investigate whether our results can provide complementary insights into the holographic interpretation of monotone states in the large-$N$ regime.


\subsection*{Acknowledgments}

We thank Martí Rosselló for discussions. We thank Davide Cassani, Vasil Dimitrov, Dario Martelli, Alejandro Ruipérez and Alberto Zaffaroni for collaboration on related topics. This work is supported by the National Research Foundation of Korea under the grants: RS-2025-00518906 (E.C., E.T.), RS-2025-25441170 (E.C.). We acknowledge the use of AI, both ChatGPT and Claude. In particular, AI was used to assist with some particularly technical derivations, especially the one presented in appendix~\ref{app:Jacobian}, and to check most of the formulas appearing in this work, identifying many typos and minor inaccuracies that the authors have then corrected.


\appendix

\section{Properties of special functions}
\label{app:specialfunctions}

In this appendix, we collect some useful properties of the theta functions and elliptic gamma functions that are used in the main text. 

\paragraph{Theta functions.}

We consider the theta functions defined as 
\begin{equation}
\label{eq:elliptictheta}
\begin{aligned}
\theta_0\left( u; \tau\right) &\equiv \left( \mathsf z; \mathsf q\right)_\infty\left(\mathsf z^{-1}\mathsf q; \mathsf q\right)_\infty\,,
\\[1mm]
&= \left( 1- {\rm e}^{2\pi \ii u}\right) \prod_{k=1}^\infty\left( 1 - {\rm e}^{2\pi \ii \left( u + k\tau\right)}\right) \left( 1 - {\rm e}^{2\pi \ii \left( - u + k\tau\right)}\right)
\,,\qquad \mathsf z = {\rm e}^{2\pi \ii u}\,,\quad \mathsf q = {\rm e}^{2\pi\ii \tau}\,,
\end{aligned}
\end{equation}
with ${\rm Im}\tau >0$. This function satisfies the following identities
\begin{itemize}
    \item Reflection: 
    \begin{equation}
\label{eq:ellipticflip}
\theta_0\left( -u; \tau\right) = - {\rm e}^{-2\pi \ii u}\theta_0\left( u; \tau\right)\,.
\end{equation}
\item Quasi-periodicity: 
\begin{equation}
\label{eq:ellipticperiodicity}
\theta_0\left( u + k_1 + k_2 \tau; \tau\right) = \left( -1\right)^{k_2} {\rm e}^{-2\pi \ii k_2 \left( u + \left( k_2 -1\right)\frac{\tau}{2}\right)}\theta_0\left(u; \tau\right)\,,\qquad \forall\, k_{1,2} \in \mathbb Z\,.
\end{equation}
\item Modular property: 
\begin{equation}
\label{eq:ellipticmodularity}
\theta_0\left( \frac u\tau;- \frac{1}{\tau}\right) = -\ii \,{\rm e}^{\frac{\ii\pi}{\tau}\left(u^2 + u + \frac16\right) - \ii\pi u + \frac{\ii\pi}{6}\tau}\,\theta_0\left(u; \tau\right)\,.
\end{equation}
\item Shift invariance: 
\begin{equation}
\label{eq:ellipticinvariance}
\theta_0\left(u; \tau\right) = \theta_0\left( u; \tau+r\right) \,,\qquad r\in \mathbb Z\,.
\end{equation}
\item Product identity: 
\begin{equation}
\label{eq:ellipticproducts}
\begin{aligned}
\prod_{j_1=0}^{m-1}\prod_{j_2=0}^{n-1}\theta_0\left( \frac{j_1}{m} + \frac{j_2}{n}\omega + u; \omega\right) &= \theta_0\left( mu; \frac{m}{n}\omega\right)\,,\qquad m,\,n \in \mathbb Z_{>0}\,.
\end{aligned}
\end{equation}
\end{itemize}

\paragraph{Elliptic gamma functions.}

The elliptic gamma function is defined by the infinite product
\begin{equation}
\label{eq:defGfunc}
\Gamma\left(u;\tau,\sigma\right) = \prod_{j,k=0}^{\infty} \frac{1- \exp\left[ 2\pi \ii \Bigl(\left( 1+j \right) \tau + \left( 1+k \right) \sigma - u \Bigr)\right]}{1-\exp\left[2\pi \ii \Bigl( j \tau + k \sigma + u\Bigr)\right] }\,,
\end{equation}
which defines a meromorphic function for ${\rm Im} \tau >0$ and ${\rm Im } \sigma >0$. The function has poles at $ u= l -j \tau -k \sigma $ (with $l\in\mathbb Z$ and $j,k\in\mathbb Z_{\geq 0}$), while its zeros are located at $u = l + \left( 1+j\right) \tau + \left( 1+k\right) \sigma$.

This function satisfies the following properties:
\begin{itemize}
    \item Symmetry under exchange:
    \begin{equation}
\label{eq:gamma_sym}
\Gamma\left(u; \tau ,\sigma\right) = \Gamma\left(u; \sigma ,\tau\right) \,.
\end{equation}
\item Reflection:
\begin{equation}
\label{eq:gamma_reflection}
\Gamma\left(u; \tau ,\sigma\right) = \Gamma\left(-u+\sigma+\tau; \tau , \sigma\right)^{-1} \,.
\end{equation}
\item Shift invariance:
\begin{equation}
\label{eq:gamma_shift}
\Gamma\left(u; \tau ,\sigma\right) = \Gamma\left(u+r; \tau ,\sigma\right) = \Gamma\left(u; \tau+r ,\sigma\right) = \Gamma\left(u; \tau ,\sigma+r\right) \,,\qquad r\in \mathbb Z\,.
\end{equation}
\item Quasi-periodicity:
\begin{equation}
\label{eq:gamma_period}
\Gamma\left(u + \tau; \tau ,\sigma\right) = \theta_0\left(u;\sigma\right) \Gamma\left(u; \tau,\sigma\right)\,.
\end{equation}
\item Product identity:
\begin{equation}
\label{eq:gamma_prod}
\prod_{j_1=0}^{m-1} \prod_{j_2=0}^{n-1}\Gamma\left(u + \frac{j_1}{m} + \frac{j_2}{n}\tau; \tau ,\sigma\right) = \Gamma\left( m u; \frac{m}{n}\tau,m\sigma\right)\,,\qquad n,m\in\mathbb Z_{>0}\,.
\end{equation}
\end{itemize}


\subsection{Asymptotic expansions}

In this section, we consider the asymptotic expansion of the elliptic gamma function in the two distinct large-$N$ scaling regimes discussed in the main text.

\subsubsection{Large-$n$ limit}
\label{app:rains}

The logarithm of the elliptic gamma function $\log \Gamma\left(z; c_1 \tau, c_2 \tau\right)$ admits an asymptotic expansion as $\tau \to 0$ (with $c_{1,2}$ fixed and positive) in terms of multiple Bernoulli polynomials. In particular, we will need the $(3,3)$ Bernoulli polynomial
\begin{equation}
\begin{aligned}
B_{3,3}\left(z; \omega_1 ,\omega_2,\omega_3\right) &= \frac{1}{8\omega_1\omega_2\omega_3}
\left(2z-\sum_{i=1}^3 \omega_i\right)\Biggl[\left(2z-\sum_{i=1}^3 \omega_i\right)^2 - \sum_{i=1}^3 \omega_i^2\Biggr]\,.
\end{aligned}
\end{equation}
For $\omega_{1,2} = c_{1,2}\tau$ and $\omega_3 =-1$, this can be expressed in terms of the ordinary Bernoulli polynomial
\begin{equation}\label{eq:standardBernoulli}
B_1\left(z\right) = z-\frac{1}{2}\,,\qquad B_3\left(z\right) = z\left( z-1\right) \left( z- \frac{1}{2}\right)\,.
\end{equation}
as
\begin{equation}
B_{3,3} \left( z;c_1 \tau, c_2 \tau, -1\right) = - \frac{1}{c_1\,c_2\,\tau^2} B_3\left( z- \frac{c_1+c_2}{2}\tau + 1\right) + \frac{c_1^2+c_2^2}{4c_1c_2}B_1\left( z+1 - \frac{c_1+c_2}{2}\tau\right)\,.
\end{equation}
The asymptotic formula for the elliptic gamma function, derived by Rains in~\cite{rains2009limits}, applies when its argument lies within a suitable domain. To specify this domain, it is convenient to introduce the discontinuous function\footnote{The domain reported in the statement of the theorem 2.11 of~\cite{rains2009limits} differs from the one in~\eqref{eq:bracket_fnc} by $z\to-z$.}
\begin{equation}
\label{eq:bracket_fnc}
\left[ z\right]_\tau \,\equiv\, z \,\,\, \text {mod}\,\,1\quad {\rm s.t.}\quad {\rm Im}\left( -\frac{1}{\tau}\right) > {\rm Im} \left( \frac{\left[ z\right]_\tau}{\tau}\right) >0\,\,,\quad {\rm Im}\left( \frac{z}{\tau}\right) \notin \mathbb Z \times {\rm Im}\left( \frac{1}{\tau}\right)\,.
\end{equation} 
This function shifts $z$ by an integer so that it lies within the fundamental domain in which the asymptotic expansion can be applied. The discontinuous function satisfies the following properties:
\begin{equation}\label{eq:prop_discfunction}
\left[z + n + c \tau\right]_\tau = \left[ z\right]_\tau + c\tau\,,\quad n\in \mathbb Z\,,\quad c\in\mathbb R\,,\qquad \left[-z\right]_\tau = -\left[ z\right]_\tau -1\,.
\end{equation}
In full generality, let $z = \chi + \upsilon \tau$, for some real numbers $\chi,\upsilon$, such that $\chi\notin \mathbb Z$. The discontinuous function then takes the form
\begin{equation}\label{eq:prop_discfunction2}
\left[z\right]_\tau = \{\chi\} -1 + \upsilon \tau = z - \lfloor \chi \rfloor - 1\,,
\end{equation}
where $\{\chi\} \equiv \chi- \lfloor \chi \rfloor \in (0;1)$ denotes the fractional part of $\chi$, and $\lfloor \chi \rfloor\in \mathbb Z$ its integer part. 

Moreover, Eq.~\eqref{eq:gamma_shift} implies 
\begin{equation}
\Gamma\left( z; c_1 \tau, c_2\tau\right) = \Gamma\left( \left[z\right]_\tau; c_1 \tau,c_2\tau\right) \,.
\end{equation}

We can finally state the asymptotic expansion of the elliptic gamma function as $\tau \to 0$:
\begin{equation}
\label{eq:RAINS}
\begin{aligned}
&\log \Gamma\left(z; c_1 \tau,c_2\tau\right) = \frac{\ii\pi}{3}B_{3,3} \left( \left[z\right]_\tau; c_1\tau,c_2\tau,-1\right) 
\\[1mm]
&\qquad = - \frac{\ii\pi}{3c_1c_2\tau^2}B_3\left(\left[z\right]_\tau +1 - \frac{c_1+c_2}{2}\tau\right) + \frac{\ii\pi}{12c_1c_2}\left(c_1^2 + c_2^2\right)B_1\left( \left[z\right]_\tau +1 - \frac{c_1+c_2}{2}\tau\right)\,.
\end{aligned}
\end{equation}
modulo $2\pi \ii$ and up to exponentially suppressed terms in the limit.

\subsubsection{Large-$m$ limit}
\label{app:largemlimit}

We now consider the large-$m$ asymptotic expansion of
\begin{equation}\label{eq:Gamma_buildingblock}
\log  \Gamma\left( m z + c; m \omega + d, m\omega +d \right) \,,
\end{equation}
with $z, \omega \in \mathbb C$, $c,d\in\mathbb R$, and $m\in\mathbb Z_{>0}$. We take the limit $m\to +\infty$, keeping the remaining parameters fixed, and also assume ${\rm Im}\omega >0$. 
Using the definition \eqref{eq:defGfunc}, we may express the above function as
\begin{equation}
\label{eq:Gamma_buildingblock2}
\begin{aligned}
&\log \Gamma\left( m z + c; m \omega + d, m\omega +d \right) 
\\[1mm]
&= \sum_{l=0}^{+\infty} \left( l+1\right) \Bigl[ L\Bigl((l+2) (m\omega +d) - (mz+c)\Bigr) - L\Bigl( mz + c + l (m\omega + d)\Bigr)\Bigr]\,,
\end{aligned}
\end{equation}
where we introduced the function
\begin{equation}\label{eq:funcL}
L(x) \equiv \log\left( 1 - {\rm exp}\left[ 2\pi \ii x\right] \right)\,.
\end{equation}
To evaluate the large-$m$ limit of \eqref{eq:Gamma_buildingblock}, we first determine the asymptotic behaviour of $L(m\alpha + \beta)$, with $\alpha \in \mathbb C$ and $\beta \in \mathbb R$. For ${\rm Im}\alpha >0$, $L(m\alpha + \beta)$ is exponentially suppressed as ${\cal O}( {\rm e}^{-2\pi m\, {\rm Im}\alpha})$. For ${\rm Im}\alpha <0$, instead, one finds
\begin{equation}
L(m\alpha + \beta) = 2\pi \ii \left( m \alpha + \beta\right) + \ii \pi + {\cal O}(e^{-2\pi m |{\rm Im}\alpha|})\,,
\end{equation} 
where these expressions are understood modulo $2\pi \ii$. In particular, the leading ${\cal O}(m)$ turns out to be independent of $\beta$. We can now apply these expansions to the terms appearing in \eqref{eq:Gamma_buildingblock2}. To this end, we first introduce the ratio
\begin{equation}
\Theta \equiv \frac{{\rm Im} z}{{\rm Im}\omega}\,,
\end{equation}
which we assume to be non-integer. Neglecting the exponentially suppressed terms, then, the first term in the sum gives 
\begin{equation}
    L\Bigl((l+2) (m\omega +d) - (mz+c)\Bigr) = 2\pi \ii m\left( (l+2) \omega -z\right) + \ii\pi \left( 1 + 2\left( \left( l+2\right) d-c\right)\right) \,,
\end{equation}
for $\Theta > l+2$. Similarly, the second term yields
\begin{equation}
L\Bigl((mz+c) + l(m\omega +d) \Bigr) = 2\pi \ii m\left( l \omega + z\right) + \ii\pi\left( 1 + 2\left(ld +c\right)\right)  \,,
\end{equation}
when $\Theta < -l$. 

Consequently, Eq.~\eqref{eq:Gamma_buildingblock2} reduces to the sums
\begin{equation}
\label{eq:Gamma_buildingblock3}
\begin{aligned}
&\log \Gamma\left( m z + c; m \omega + d, m\omega +d \right) 
\\[1mm]
&= 2\pi \ii m \Biggl[\sum_{0 \leq l \leq \Theta -2} \left( l+1\right) \left( \left( l+2\right) \omega - z\right) - \sum_{0 \leq l \leq - \Theta} \left( l+1\right) \left( z + l \omega\right) \Biggr]
\\[1mm]
&\quad + \ii \pi \Biggl[\sum_{0 \leq l \leq \Theta -2} \left( l+1\right) \left(1+ 2\left(\left( l+2\right) d- c\right)\right) - \sum_{0 \leq l \leq - \Theta} \left( l+1\right) \left( 1 +2\left(c + l d\right)\right) \Biggr]
\end{aligned}
\end{equation}
Notice that both sums contain only finitely many terms and that the resulting leading-order expression is linear in the complex variables $z$ and $\omega$. We may distinguish three relevant regions according to the value of $\Theta$: 
$$
(i) \,\,\,\Theta <0\,,\qquad (ii) \, \,\,0 < \Theta < 2 \,,\qquad (iii) \,\,\,\Theta >2\,.
$$
In region $(i)$, the first sum in \eqref{eq:Gamma_buildingblock3} does not contribute, while the second one evaluates to $\sum_{l=0}^{s-1} \left( l+1\right) \left( z + l\omega\right) = s \left( s+1\right) (z/2) + s(s^2-1)(\omega/3)$, where $s = -\lfloor \Theta\rfloor$. On the other hand, in region $(iii)$, the second sum in \eqref{eq:Gamma_buildingblock3} does not contribute, while the first one gives $\sum_{l=0}^{s-1} \left( l+1\right) \left( \left( l+2\right) \omega - z\right) = -s (s+1) (z/2) + s(s+1)(s+2) (\omega/3)$, with $s = \lfloor\Theta \rfloor -1$. Finally, in the case $(ii)$, both sums in \eqref{eq:Gamma_buildingblock3} vanish. Combining these results, we find that the large-$m$ limit of \eqref{eq:Gamma_buildingblock} can be expressed as
\begin{equation}\label{eq:Gamma_buildingblockfinal}
\begin{aligned}
&\log  \Gamma\left( m z + c; m \omega + d, m\omega +d \right) 
\\[1mm]
&=
2\pi \ii m\Biggl[
-\Bigl\lfloor \frac{{\rm Im}z}{{\rm Im}\omega}\Bigr\rfloor \left(\Bigl\lfloor \frac{{\rm Im}z}{{\rm Im}\omega}\Bigr\rfloor -1\right) \frac{z}{2} + \Bigl\lfloor \frac{{\rm Im}z}{{\rm Im}\omega}\Bigr\rfloor \left( \Bigl\lfloor \frac{{\rm Im}z}{{\rm Im}\omega}\Bigr\rfloor ^2 -1\right) \frac{\omega}{3}\Biggr]
\\[1mm]
&\quad + \ii \pi \Biggl[
\frac12\Bigl\lfloor \frac{{\rm Im}z}{{\rm Im}\omega}\Bigr\rfloor \left(\Bigl\lfloor \frac{{\rm Im}z}{{\rm Im}\omega}\Bigr\rfloor -1\right)\left( 1 - 2c\right) + \Bigl\lfloor \frac{{\rm Im}z}{{\rm Im}\omega}\Bigr\rfloor \left( \Bigl\lfloor \frac{{\rm Im}z}{{\rm Im}\omega}\Bigr\rfloor ^2 -1\right) \frac{2d}{3}\Biggr]\,,
\end{aligned}
\end{equation}
modulo $2\pi \ii$ and up to exponentially suppressed terms. This expression holds in all three regions considered above. In particular, it vanishes identically for $0<\frac{{\rm Im}z}{{\rm Im}\omega}<2$, where $\Bigl\lfloor \frac{{\rm Im}z}{{\rm Im}\omega}\Bigr\rfloor\in\{0,1\}$. 


\section{The Jacobian $H$ at all perturbative orders in $1/N$}\label{app:Jacobian}

In this section, we compute the Jacobian $H$ appearing in \eqref{eq:BAEindex} for ${\cal N}=4$ SYM
\begin{equation}
\label{eq:JacobianN=4SYM}
H = {\rm det}\Biggl[ \frac{1}{2\pi \ii} \frac{\partial \log \widehat {\mathsf Q}_i}{\partial u_j}\Biggr]= {\rm det}\left( {\cal A}_{ij}\right)\,,\qquad i,j=1,...,N-1\,.
\end{equation}
As shown in~\cite{Aharony:2021zkr,Mamroud:2022msu}, the $(N-1)\times (N-1)$ matrix ${\cal A}_{ij}$ can be written as
\begin{equation}\label{eq:matrixA}
{\cal A}_{ij} = N\,b_N\,{\cal B}_{ij} + {\cal C}_{ij} \,,
\end{equation}
where
\begin{equation}
\label{eq:appBfuncs}
\begin{aligned}
b_N &= -4 + \frac{1}{\widetilde \tau}\sum_{I = 1}^3 \Biggl[ 2m\Delta_I + 1 + {\cal G}\left( 0; \frac{N \Delta_I}{\widetilde\tau}; - \frac{n}{\widetilde\tau}\right) \Biggr]= -1 + \frac1N \sum_{I=1}^3 \sum_{l=0}^{N-1}{\cal G}\left( u_i - u_l, \Delta_I; \tau\right)\,,
\\[1mm]
{\cal B}_{ij} &= 1 + \delta_{ij} \,,
\\[1mm]
{\cal C}_{ij} &= \sum_{I=1}^3 \Biggl[ {\cal G}\left( u_i - u_0, \Delta_I; \tau\right) + {\cal G}\left( u_j - u_0, \Delta_I; \tau\right) - {\cal G}\left( u_i - u_j, \Delta_I; \tau\right) - {\cal G}\left( 0, \Delta_I; \tau\right)  \Biggr]\,,
\end{aligned}
\end{equation}
where $\widetilde\tau = m \tau+r$ and the function ${\cal G}\left(u,\Delta; \omega\right)$ is defined as
\begin{equation}\label{eq:functionGABMM}
{\cal G}\left(u,\Delta; \omega\right) \equiv \frac{1}{2\pi \ii}\partial_u  \log \Biggl(  \frac{\theta_0 \left( \Delta -u; \omega\right)}{\theta_0\left( \Delta + u; \omega\right)}\Biggr)\,.
\end{equation}
We now evaluate the determinant \eqref{eq:JacobianN=4SYM} through a sequence of steps. 

\paragraph{Step 1: rewrite the Jacobian as a product over eigenvalues.}

We begin by introducing the $N\times N$ matrix
\begin{equation}
    \mathsf D_{ij} = \varpi\left(u_i - u_j\right) + \delta_{ij}\,N b_N\,,\qquad i,j=0,...,N-1\,,
\end{equation}
where
\begin{equation}
    \varpi(u) = 1-\sum_{I=1}^3{\cal G}\left(u, \Delta_I; \tau\right)\,.
\end{equation}
This function satisfies 
\begin{equation}
    \varpi(u) = \varpi(-u) = \varpi(u+1)= \varpi (u+\tau)\,.
\end{equation} 
Using these definitions, the matrix ${\cal A}_{ij}$ in \eqref{eq:matrixA} can be written as
\begin{equation}\label{eq:DtoA}
    {\cal A}_{ij} = \mathsf D_{ij} - \mathsf D_{i0}- \mathsf D_{0j} + \mathsf D_{00}\,,\qquad i,j = 1,...,N-1\,.
\end{equation}
Our aim is to express ${\rm det} {\cal A}$ as a product over the eigenvalues of $\mathsf D$. To this end, we introduce the functions
\begin{equation}
    v_{\alpha\beta}(i)= \frac{1}{\sqrt{N}}{\rm e}^{2\pi \ii \left(\frac{\alpha}{m}i_1 + \frac{m\beta + \alpha r}{N}i_2 \right)}\,,\quad \alpha = 0,...,m-1\,,\,\,\beta = 0,...,n-1\,,
\end{equation}
where $u_i\equiv u_{i_1i_2}$ denotes a $\{m,n,r\}$ HL solution.\footnote{Notice that these functions satisfy
$$
\sum_{i=0}^{N-1}v_{\alpha\beta}(i) = \sqrt{N} \delta_{\alpha,0}\delta_{\beta,0}\,.
$$} These form a basis that diagonalizes $\mathsf D_{ij}$, namely
\begin{equation}\label{eq:lambdaD}
   \sum_{j=0}^{N-1} \mathsf D_{ij}\,v_{\alpha\beta}(j) = \lambda_{\alpha\beta}\,v_{\alpha\beta}(i)\,,
\end{equation}
with eigenvalues
\begin{equation}\label{eq:lambdaD2}
    \lambda_{\alpha\beta} = N\,b_N +\sqrt{N}\, \sum_{h=0}^{N-1}\varpi(u_h-\bar u)\,v_{\alpha\beta}(h)\,.
\end{equation}
To show this, we first use the identity $v_{\alpha\beta}(j) =\sqrt{N}\, v_{\alpha\beta}(j-i) v_{\alpha\beta}(i)$. 
Then, we observe that for fixed $i$, the sum over $j$ can then be relabelled in terms of $h = h_1 + m h_2$ where
$$
h_2 = j_2 - i_2 - k_{(j_2)} n \,,\qquad h_1 = j_1 - i_1 - s_{(j_1j_2)}\,m + k_{(j_2)}r \,,
$$
for integers $k_{j_2},s_{(j_1,j_2)}$ chosen so that $h_1 \in [0;m)$ and $h_2 \in [0;n)$. Therefore, using the properties of $\varpi(u)$ listed above, we obtain $\varpi(u_i - u_j) = \varpi(u_h - \bar u)$, and consequently 
\begin{equation}
\begin{aligned}
    \sum_{j=0}^{N-1}\varpi\left(u_i - u_j\right) v_{\alpha\beta}(j-i)= \sum_{h=0}^{N-1}\varpi\left(u_h-\bar u\right)v_{\alpha\beta}(h)\,
    \end{aligned}
\end{equation}
and after putting the pieces together we obtain \eqref{eq:lambdaD2}.
The eigenvalue for the mode $v_{00}(u_i) = N^{-1/2}$, vanishes, i.e. $\lambda_{00} = 0$, since\footnote{The expressions obtained so far are closely related to those considered in appendix B.2 of~\cite{Mamroud:2022msu}. In particular
$$
(\lambda)_{\rm there} = \lambda_{\alpha\beta}-Nb_N \,,\qquad (\alpha,\beta)\neq 0\,,
$$
and $(v_i)_{\rm there} = v_{\alpha\beta}(i)$ for $i = 1,...,N-1\,,\,\,\, (\alpha,\beta) \neq 0$.} 
\begin{equation}
    Nb_N = -\sum_{l=0}^{N-1}\varpi\left(u_i-u_l\right)\,,
\end{equation}
by its definition in \eqref{eq:appBfuncs}. 
The matrix $\mathsf D$, then, admits the decomposition
\begin{equation}
    \mathsf D_{ij} = \sum_{\alpha\beta} \lambda_{\alpha\beta} \,v_{\alpha\beta}(i)v_{\alpha\beta}^*(j)\,.
\end{equation}
Substituting this decomposition into \eqref{eq:DtoA}, we obtain
\begin{equation}
    {\cal A}_{ij} = \sum_{(\alpha,\beta)\neq (0,0)}\lambda_{\alpha\beta}V_{i,\alpha\beta}V^\dagger_{\alpha\beta,j}\,,\qquad V_{i,\alpha\beta}= v_{\alpha\beta}(i) - v_{\alpha\beta} (0)\,.
\end{equation}
The $(\alpha,\beta) = (0,0)$ mode drops out since $V_{i,00} =0$. Let us observe that the matrix $(VV^\dagger)_{ij}= \sum_{(\alpha,\beta)\neq (0,0)}V_{i,\alpha\beta}V^\dagger_{\alpha\beta,j}$ is equal to $(VV^\dagger)_{ij}= \delta_{ij} - \delta_{i0} - \delta_{0j} + \delta_{00} = 1 + \delta_{ij}$, with determinant ${\rm det}(VV^\dagger)_{ij} = N$. We then obtain the identity 
\begin{equation}
    {\rm det} {\cal A}= N \prod_{\alpha\beta\neq (0,0)} \lambda_{\alpha\beta}\,.
\end{equation}
The computation of the Jacobian is thus reduced to determining the eigenvalues $\lambda_{\alpha\beta}$ in the large-$m$ limit. For this purpose, it is convenient to expand the function $\varpi(u)$ as
\begin{equation}\label{eq:varpiexpansion}
    \varpi\left(x + \frac{h_2}{n}\tau\right) = \sum_{q\in\mathbb Z}a_q(h_2)\mathsf t^q\,,\qquad \mathsf t = {\rm e}^{2\pi \ii x}\,,\quad x\in\mathbb R\,.
\end{equation}
Indeed, substituting this expansion into \eqref{eq:lambdaD2}, we find
\begin{equation}
    \lambda_{\alpha\beta}= N b_N + \sum_{h_1=0}^{m-1}\sum_{h_2=0}^{n-1}\sum_{q\in\mathbb Z}a_q(h_2)\,{\rm e}^{\frac{2\pi \ii}{m} h_1\left(q+\alpha\right)}{\rm e}^{\frac{2\pi \ii}{N}h_2 r(q+\alpha)}{\rm e}^{\frac{2\pi \ii}{n}\beta h_2}\,.
\end{equation}
Thanks to this expansion, the sum over $h_1$ can now be performed easily, using the identity
\begin{equation}
\sum_{h_1=0}^{m-1}{\rm e}^{\frac{2\pi \ii}{m}\left( q+\alpha\right)h_1}= \begin{cases} m\,,& q+\alpha \in m\mathbb Z\,,
\\[1mm]
0 \,,& q+\alpha \notin m\mathbb Z\,.
\end{cases}
\end{equation}
Therefore, only the modes with $q = -\alpha + lm$, where $l\in\mathbb Z$, contribute. The eigenvalues consequently reduce to
\begin{equation}\label{eq:lambdaexpansion}
    \lambda_{\alpha\beta}= N b_N + m \sum_{l\in\mathbb Z}\sum_{h_2=0}^{n-1}a_{lm-\alpha}(h_2)\,{\rm e}^{\frac{2\pi \ii}{n}h_2(\beta + l r)}\,.
\end{equation}
This expression is exact at finite $N$ (whenever the expansion \eqref{eq:varpiexpansion} converges) providing the starting point for the large-$N$ analysis. 

\paragraph{Step 2: determine the coefficients $a_q(h_2)$.}

We now turn to the computation of the coefficients $a_q(h_2)$ in \eqref{eq:varpiexpansion}. Let us first introduce the auxiliary function
\begin{equation}
    \phi_{\cal G}(u; \tau)= \frac{1}{2\pi i}\theta_0\left(u;\tau\right)^{-1}\frac{\partial}{\partial u}\theta_0(u;\tau)\,,
    \label{eq:phi_definition}
\end{equation}
in terms of which ${\mathcal G}$ can be expressed as
\begin{equation}\label{eq:phi_G}
    \mathcal G(u,\Delta;\tau)  =-\phi_{\cal G}(\Delta-u; \tau)-\phi_{\cal G}(\Delta+u;\tau)\,.
\end{equation}
Consequently, one also finds
\begin{equation}\label{eq:f_phi}
    \varpi(u)=1+\sum_{I=1}^3   \big[ \phi_{\cal G}(\Delta_I+u;\tau)+\phi_{\cal G}(\Delta_I-u;\tau) \big].
\end{equation}
To determine the expansion of $\phi_{\cal G}$, we recall the Fourier expansion of ${\cal G}(u,\Delta;\tau)$ given in appendix C of~\cite{Mamroud:2022msu},
\begin{equation}\label{eq:Gexpansion}
    {\cal G}\left(u,\Delta;\tau\right) = \sum_{q\geq 1}\left( \mathsf z^q + \mathsf z^{-q}\right)\frac{\mathsf y^q- (\mathsf q\,\mathsf y^{-1})^q}{1-\mathsf q^q}\,,\qquad \mathsf z= {\rm e}^{2\pi \ii u}\,,\quad \mathsf y = {\rm e}^{2\pi \ii \Delta}\,,\quad \mathsf q = {\rm e}^{2\pi \ii \tau}\,.
\end{equation}
We may rewrite it as follows
\begin{equation}\label{eq:Gexpansion2}
    {\cal G}\left(u,\Delta_I;\tau\right) = \sum_{q\geq 1}\Biggl[\frac{{\rm e}^{2\pi \ii q\left(\Delta_I + u\right)}- \mathsf q^q\,{\rm e}^{-2\pi\ii q\left(\Delta_I +u\right)}}{1-\mathsf q^q}  + \frac{{\rm e}^{2\pi \ii q\left(\Delta_I - u\right)}- \mathsf q^q\,{\rm e}^{-2\pi\ii q\left(\Delta_I -u\right)}}{1-\mathsf q^q}\Biggr]\,.
\end{equation}
Comparing \eqref{eq:Gexpansion2} with \eqref{eq:phi_G}, consistent with the definition \eqref{eq:phi_definition}, we obtain
\begin{equation}
    \phi_{\cal G}(u;\tau)=-\sum_{q=1}^{\infty} \frac{e^{2\pi \ii qu}-\mathsf q^q\,e^{-2\pi \ii qu} }{1-\mathsf q^q}\,.
    \label{eq:phi_Fourier}
\end{equation}
This expression converges within the fundamental domain
\begin{equation}\label{eq:fundstripapp}
    0<{\rm Im}\,u<{\rm Im}\tau.
\end{equation}
However, the arguments $\Delta_I \pm u$ appearing in \eqref{eq:phi_G} do not necessarily lie within this domain. To bring them into the required domain, we exploit the relation 
\begin{equation}
    \phi_{\cal G}\left(u-\left\lfloor \frac{{\rm Im}\,u}{{\rm Im}\tau}\right\rfloor\tau;\tau\right)=\phi_{\cal G}(u;\tau)+\left\lfloor\frac{{\rm Im}\,u}{{\rm Im}\tau}\right\rfloor,
    \label{eq:phi_quasiperiodicity}
\end{equation}
which follows from \eqref{eq:ellipticflip} and \eqref{eq:ellipticperiodicity}. 

Indeed, defining the shifted argument as $u' = u-\left\lfloor \frac{{\rm Im}\,u}{{\rm Im}\tau}\right\rfloor\tau$, we obtain
$$
\frac{{\rm Im}\,u'}{{\rm Im}\tau} = \Biggl\{ \frac{{\rm Im}\,u}{{\rm Im}\tau}\Biggr\} \in (0;1)\,.
$$
Thus, $u'$ belongs to the fundamental strip. 
We now apply this observation to \eqref{eq:f_phi}, assuming ${\rm Im}\Delta_I/{\rm Im}\tau \notin \mathbb Z/n$. 
Introducing the integers\footnote{\label{q_pm_explicit}These integers can also be written explicitly. One finds
$$
q_I^+(h_2) = \begin{cases}
\Bigl\lfloor \frac{{\rm Im}\Delta_I}{{\rm Im}\tau}\Bigr\rfloor \,,& 0\leq h_2 < n-\Bigl\lfloor n\Bigl\{ \frac{{\rm Im}\Delta_I}{{\rm Im}\tau}\Bigr\} \Bigr\rfloor\,,
\\[2mm]
\Bigl\lfloor \frac{{\rm Im}\Delta_I}{{\rm Im}\tau}\Bigr\rfloor + 1 \,,& n-\Bigl\lfloor n\Bigl\{ \frac{{\rm Im}\Delta_I}{{\rm Im}\tau}\Bigr\} \Bigr\rfloor \leq h_2 < n\,,
\end{cases}
$$
and
$$
q_I^-(h_2) = \begin{cases}
\Bigl\lfloor \frac{{\rm Im}\Delta_I}{{\rm Im}\tau}\Bigr\rfloor \,,& 0\leq h_2 \leq \Bigl\lfloor n\Bigl\{ \frac{{\rm Im}\Delta_I}{{\rm Im}\tau}\Bigr\} \Bigr\rfloor\,,
\\[2mm]
\Bigl\lfloor \frac{{\rm Im}\Delta_I}{{\rm Im}\tau}\Bigr\rfloor - 1 \,,& \Bigl\lfloor n\Bigl\{ \frac{{\rm Im}\Delta_I}{{\rm Im}\tau}\Bigr\} \Bigr\rfloor < h_2 < n\,,
\end{cases}
$$
}
\begin{equation}
    q^\pm_I(h_2)=\left\lfloor  \frac{{\rm Im}\Delta_I}{{\rm Im}\tau}\pm\frac{h_2}{n} \right\rfloor \,,
    \label{eq:strip_indices}
\end{equation}
and the shifted arguments
\begin{equation}
    u_{I}^\pm(h_2) = \Delta_I \pm h_2\frac{\tau}{n} - q_I^\pm(h_2)\,\tau\,,
\end{equation}
we have, by construction, $0< {\rm Im}\,u_I^\pm(h_2)<{\rm Im}\tau$. In particular, for any $x\in\mathbb R$, these relations give
\begin{equation}
    \phi_{\cal G}\left( \Delta_I \pm x  \pm h_2\frac{\tau}{n}; \tau\right) = \phi_{\cal G}\left(u_I^\pm(h_2) \pm x;\tau\right) - q_I^\pm(h_2)\,,\qquad x\in\mathbb R\,.
\end{equation}
Substituting \eqref{eq:phi_Fourier} into \eqref{eq:f_phi}, using the shifted arguments defined above, and collecting terms with the same Fourier phase, we obtain
\begin{equation}
\begin{aligned}
    \varpi\left( x + h_2\frac\tau n\right) &=1 - \sum_{I=1}^3\left[ q_I^+(h_2) + q_I^-(h_2)\right] - \sum_{I=1}^3\sum_{q>0}\frac{{\rm e}^{2\pi \ii qu^+_I(h_2)}\mathsf t^q- {\rm e}^{-2\pi \ii q u_I^+(h_2)}\mathsf q^q\mathsf t^{-q}}{1-\mathsf q^q}
    \\[1mm]
    &-\sum_{I=1}^3\sum_{q>0}\frac{{\rm e}^{2\pi \ii qu_I^-(h_2)}\mathsf t^{-q} - {\rm e}^{-2\pi \ii qu_I^-(h_2)}\mathsf q^q\mathsf t^q}{1-\mathsf q^q}= \sum_{q\in\mathbb Z}a_q(h_2)\,\mathsf t^q\,,\qquad \mathsf t = {\rm e}^{2\pi \ii x}\,.
    \end{aligned}
\end{equation}
We can now determine the coefficients $a_q(h_2)$. 
The constant coefficient $a_0(h_2)$ receives contributions only from the integer shifts, yielding
\begin{equation}\label{eq:coeffa0}
    a_0(h_2)= 1 - \sum_{I=1}^3\left[ q_I^+(h_2) + q_I^-(h_2)\right]\,.
\end{equation}
For modes with $q>0$, we obtain\footnote{Notice that since $u_I^\pm (h_2 +n) = u_I^\pm(h_2)$, one also finds $a_q(h_2 +n) = a_q(h_2)$.}
\begin{equation}\label{eq:coeffaq}
    a_q(h_2) = \frac{1}{1-{\rm e}^{2\pi \ii q \tau}}\sum_{I=1}^3 \left[-{\rm e}^{2\pi \ii q u_I^+(h_2)} +\mathsf q^q\,{\rm e}^{-2\pi \ii q u_I^-(h_2)} \right]\,,\qquad q>0
\end{equation}
while the other ones are
\begin{equation}
    a_{-q}(h_2) = \frac{1}{1-{\rm e}^{2\pi \ii q\tau}}\sum_{I=1}^3 \left[ \mathsf q^q\,{\rm e}^{-2\pi \ii q  u_I^+(h_2)} - {\rm e}^{2\pi \ii q u_I^-(h_2)}\right] = a_{q}(-h_2)\,,\qquad q>0\,.
\end{equation}
Since the shifted arguments $u_I^\pm(h_2)$ belong to the fundamental domain \eqref{eq:fundstripapp}, they satisfy
\begin{equation}\label{eq:modulusbounds}
    \big|{\rm e}^{2\pi \ii u_I^\pm(h_2)}\big|<1\,,\qquad \big|\mathsf q\,{\rm e}^{-2\pi \ii  u_I(h_2)^\pm}\big|<1\,.
\end{equation}
For fixed $n$, there therefore exists a constant real number $\varrho_n>0$, such that all the moduli appearing in \eqref{eq:modulusbounds} are bounded by ${\rm e}^{-\varrho_n} <1$. It follows that
\begin{equation}\label{eq:aqbound}
    |a_{\pm q}(h_2)| \leq \frac{6}{1-|\mathsf q|}\,{\rm e}^{-q \varrho_n}\,,\qquad q>0\,.
\end{equation}
We conclude that the coefficients $a_q(h_2)$ are suppressed as $|q| \gg 1$. 

\paragraph{Step 3: determine $b_N$ in the large-$m$ limit.}
Recall that $b_N$ is related to $\varpi$ by
\begin{equation}
   N b_N=-\sum_{l=0}^{N-1} \varpi(u_i-u_l)\,,
    \label{eq:bN_definition}
\end{equation}
where this sum turns out to be independent of ``$i$'', as follows from the relabeling discussed in Step 1. Relating the summation indices and substituting the expansion derived above, we obtain
\begin{equation}
\begin{aligned}
    N b_N &=- \sum_{h_1=0}^{m-1}\sum_{h_2=0}^{n-1}\varpi\left( \frac{h_1}{m}+\frac{h_2}{n}\left(\tau+\frac{r}{m}\right)   \right) = -\sum_{h_1=0}^{m-1}\sum_{h_2=0}^{n-1}\sum_{q\in\mathbb Z} a_q(h_2){\rm e}^{2\pi \ii q \left(\frac{h_1}{m} + \frac{h_2}{N}r\right) }
    \\[1mm]
    &= -m \sum_{h_2=0}^{n-1}\sum_{l\in\mathbb Z}a_{ml}(h_2){\rm e}^{\frac{2\pi \ii}{n} r\,l\, h_2}\,,
    \end{aligned}
\end{equation}
where in the last equality we performed the sum over $h_1$. 

We now consider the large-$m$ limit of this expression -- keeping $n,r$ and the chemical potentials fixed. We first separate the constant mode from the others
\begin{equation}
    N b_N = -m \sum_{h_2=0}^{n-1} a_0(h_2) - m \sum_{h_2=0}^{n-1}\sum_{l\neq 0}a_{ml}(h_2){\rm e}^{\frac{2\pi\ii}{n}l rh_2}\,.
\end{equation}
The second term is exponentially suppressed. Indeed, using the bound derived in \eqref{eq:aqbound}, we obtain
\begin{equation}\begin{aligned}
    m\sum_{h_2=0}^{n-1} \sum_{l\neq0}|a_{ml}(h_2)|&\leq \frac{6N}{1-|\mathsf q|}\sum_{l\neq0}{\rm e}^{-m|l|\varrho_n}
\\[1mm]
    &= \frac{12N}{1-|\mathsf q|}\frac{{\rm e}^{-m\varrho_n}}{1-{\rm e}^{-m\varrho_n}}={\cal O}(m{\rm e}^{-m\varrho_n}).
\end{aligned}\end{equation}
Consequently, 
\begin{equation}
  N\,  b_N = -m \sum_{h_2=0}^{n-1}a_0(h_2) + {\cal O}(m{\rm e}^{-m\varrho_n})\,.
\end{equation}
It remains to evaluate the finite sum of the constant coefficients $a_0(h_2)$, defined in \eqref{eq:coeffa0}. 
To this end, recalling \eqref{eq:strip_indices}, we use Hermite's identity to derive the relations
\begin{equation}
\begin{aligned}
\sum_{h_2=0}^{n-1} q_I^+(h_2) &= \sum_{h_2=0}^{n-1}\Bigl\lfloor \frac{{\rm Im}\Delta_I}{{\rm Im}\tau} + \frac {h_2}{n}\Bigr\rfloor = \Bigl\lfloor n\frac{{\rm Im}\Delta_I}{{\rm Im}\tau} \Bigr\rfloor\,,
\\[1mm]
\sum_{h_2=0}^{n-1} q_I^-(h_2) &= \sum_{h_2=0}^{n-1}\Bigl\lfloor \frac{{\rm Im}\Delta_I}{{\rm Im}\tau} - \frac {h_2}{n}\Bigr\rfloor = \Bigl\lfloor n\frac{{\rm Im}\Delta_I}{{\rm Im}\tau} \Bigr\rfloor + 1-n\,.
\end{aligned}
\end{equation}
Substituting these expressions into \eqref{eq:coeffa0}, we obtain
\begin{equation}
    \sum_{h_2=0}^{n-1} a_0(h_2) = 4n-3-2\sum_{I=1}^3\Bigl\lfloor n\frac{{\rm Im}\Delta_I}{{\rm Im}\tau} \Bigr\rfloor =  3-2n-2\sum_{I=1}^3p_I = -\epsilon\,,
\end{equation}
where we used \eqref{eq:pdelta} and \eqref{eq:intconstraintN=4SYM}. 
We finally conclude that 
\begin{equation}
    b_N=\frac{\epsilon}{n} + {\cal O}\left( {\rm e}^{-m\varrho_n}\right)\,.
    \label{eq:bN_asymptotic_final}
\end{equation}

\paragraph{Step 4: determine the eigenvalues $\lambda_{\alpha\beta}$ in the large-$m$ limit.}

We finally turn to the large-$m$ behaviour of the eigenvalues $\lambda_{\alpha\beta}$, whose exact expansion was given in \eqref{eq:lambdaexpansion}. Let us first consider the sector with $\alpha=0$. The exponential bound \eqref{eq:aqbound}, together with \eqref{eq:bN_asymptotic_final}, implies
\begin{equation}
    \lambda_{0\beta}= m\Bigl( \epsilon + \sum_{h_2=0}^{n-1}{\rm e}^{\frac{2\pi \ii}{n}\beta h_2}a_0(h_2) + {\cal O}({\rm e}^{-m\varrho_n})\Bigr) \,,
\end{equation}
The case $\beta=0$ corresponds to the vanishing eigenvalue $\lambda_{00} =0$, which is excluded from the final determinant. We therefore restrict to $1\leq \beta < n$. To evaluate the remaining sum, recall Eq.~\eqref{eq:coeffa0}. Since
\begin{equation}
\label{vanishing_for_beta_ne_0}
    \sum_{h_2=0}^{n-1}{\rm e}^{\frac{2\pi\ii}{n}\beta h_2} = 0\,,\qquad 1\leq \beta <n\,,
\end{equation}
we only need to compute
\begin{equation}
    \sum_{h_2=0}^{n-1}{\rm e}^{\frac{2\pi\ii}{n}\beta h_2}q_I^\pm(h_2)\,.
\end{equation}
Using the expressions in footnote \ref{q_pm_explicit} together with \eqref{vanishing_for_beta_ne_0}, we find
\begin{equation}
\begin{aligned}
    {}&\sum_{h_2=0}^{n-1}{\rm e}^{\frac{2\pi \ii}{n}\beta h_2}q_I^+(h_2) = \sum_{h_2=n-\lfloor n\{ \frac{{\rm Im}\Delta_I}{{\rm Im}\tau}\}\rfloor}^{n-1}{\rm e}^{\frac{2\pi \ii}{n}\beta h_2} = \frac{{\rm e}^{\frac{2\pi \ii}{n}\beta(1-p_I)}-1}{1-{\rm e}^{\frac{2\pi\ii}{n}\beta}}\,,\\[1mm]
     {}&\sum_{h_2=0}^{n-1}{\rm e}^{\frac{2\pi \ii}{n}\beta h_2}q_I^-(h_2) = -\sum_{h_2=\lfloor n\{ \frac{{\rm Im}\Delta_I}{{\rm Im}\tau}\}\rfloor+1}^{n-1}{\rm e}^{\frac{2\pi \ii}{n}\beta h_2} = \frac{1-{\rm e}^{\frac{2\pi \ii}{n}\beta p_I}}{1-{\rm e}^{\frac{2\pi\ii}{n}\beta}}\,,
\end{aligned}
\end{equation}
where we introduced the integers $p_I$ defined in \eqref{eq:pdelta} and used $\lfloor n\{ \frac{{\rm Im}\Delta_I}{{\rm Im}\tau}\}\rfloor=p_I-1\mod n$. 
Plugging these identities into \eqref{eq:coeffa0}, we obtain
\begin{equation}
    \sum_{h_2=0}^{n-1}{\rm e}^{\frac{2\pi \ii}{n}\beta h_2}a_0(h_2) = \sum_{I=1}^3\frac{{\rm e}^{\frac{2\pi \ii}{n}\beta p_I}- {\rm e}^{\frac{2\pi \ii}{n}\beta (1-p_I)}}{1-{\rm e}^{\frac{2\pi\ii}{n}\beta}}\,.
\end{equation}
Consequently, the eigenvalues take the form
\begin{equation}
    \lambda_{0\beta} = \frac{m}{1-{\rm e}^{\frac{2\pi \ii}{n}\beta}}\Biggl[\epsilon\left( 1-{\rm e}^{\frac{2\pi \ii}{n}\beta}\right) + \sum_{I=1}^3\left( {\rm e}^{\frac{2\pi \ii}{n}\beta p_I} - {\rm e}^{\frac{2\pi \ii}{n}\beta(1-p_I)}\right) \Biggr] + {\cal O}\left( m{\rm e}^{-m\varrho_n}\right)\,.
\end{equation}
We may rewrite this expression in a more compact form by introducing the integers
\begin{equation}\label{eq:cI}
    c_I = \frac{1+\epsilon}{2}-\epsilon \,p_I\,\,\,\,({\rm mod}\,\,n)\,.
\end{equation}
Using \eqref{eq:intconstraintN=4SYM}, these satisfy
\begin{equation}
    \sum_{I=1}^3 c_I = 1\,\,\,\,({\rm mod}\,\,n)\,.
\end{equation}
Since $\epsilon^2=1$, the resulting expression for the eigenvalues gives
\begin{equation}\label{eq:lambda0beta}
    \lambda_{0\beta} = \frac{\epsilon\,m}{1-{\rm e}^{\frac{2\pi \ii}{n}\beta}}\prod_{I=1}^3\left[1-{\rm e}^{\frac{2\pi \ii}{n}\beta c_I} \right] + {\cal O}\left( m{\rm e}^{-m\varrho_n}\right)\,,\qquad 1\leq \beta <n\,.
\end{equation}

We now turn to the sector with $\alpha \neq 0$. Starting from \eqref{eq:lambdaexpansion}, and using \eqref{eq:bN_asymptotic_final}, we obtain
\begin{equation}
    \lambda_{\alpha\beta} = m \Bigl[\epsilon + \sum_{l\in\mathbb Z}\sum_{h_2=0}^{n-1}a_{lm-\alpha}(h_2) {\rm e}^{\frac{2\pi \ii}{n}h_2(\beta + lr)} \Bigr] + {\cal O}(m{\rm e}^{-m\varrho_n})\,,
\end{equation}
For $1\leq\alpha <m$, we have $|lm-\alpha|\geq m+1$, with $l\neq 0,1$. Therefore, the bound \eqref{eq:aqbound} implies that all terms with $l\neq 0,1$ are exponentially suppressed. Retaining the $l=0,1$ contributions gives
\begin{equation}\label{eq:eigenvalueexp2}
        \lambda_{\alpha\beta} = m \Bigl[\epsilon + \sum_{h_2=0}^{n-1}a_{-\alpha}(h_2) {\rm e}^{\frac{2\pi \ii}{n}\beta h_2} +\sum_{h_2=0}^{n-1}a_{m-\alpha}(h_2) {\rm e}^{\frac{2\pi \ii}{n}h_2(\beta + r)} \Bigr] + {\cal O}(m{\rm e}^{-m\varrho_n})\,.
\end{equation}
To simplify this expression, we first need to evaluate
\begin{equation}
    \sum_{h_2=0}^{n-1}{\rm e}^{\frac{2\pi \ii}{n}\beta h_2}a_q(h_2) \,,\qquad q>0\,.
\end{equation}
Using \eqref{eq:coeffaq}, this becomes 
\begin{equation}
\begin{aligned}
    \sum_{h_2=0}^{n-1}{\rm e}^{\frac{2\pi \ii}{n}\beta h_2}a_q(h_2) &= \frac{1}{1-{\rm e}^{2\pi \ii q\tau}}\sum_{I=1}^3\Biggl[ - {\rm e}^{2\pi \ii q\Delta_I} \sum_{h_2=0}^{n-1}{\rm e}^{\frac{2\pi \ii}{n}h_2(\beta + q\tau)}{\rm e}^{-2\pi \ii q q_I^+(h_2)\tau} 
    \\[1mm]
    &\quad +{\rm e}^{2\pi \ii q(\tau - \Delta_I)}\sum_{h_2=0}^{n-1}{\rm e}^{\frac{2\pi \ii}{n}h_2(\beta + q\tau)}{\rm e}^{2\pi \ii qq_I^-(h_2)\tau} \Biggr]\,.
    \end{aligned}
\end{equation}
Performing the sums over $h_2$ using the expressions in footnote \ref{q_pm_explicit}, gives
\begin{equation}
\begin{aligned}
    \sum_{h_2=0}^{n-1}{\rm e}^{\frac{2\pi \ii}{n}\beta h_2}a_q(h_2) &= \frac{1}{1-{\rm e}^{\frac{2\pi \ii}{n}(\beta + q\tau)}}\sum_{I=1}^3\Biggl[ - {\rm e}^{2\pi \ii q\Delta_I} \,{\rm e}^{-\frac{2\pi \ii}{n}(\beta + q\tau)(p_I + n-1)}
    \\[1mm]
    &\quad +{\rm e}^{-2\pi \ii q \Delta_I}\,{\rm e}^{\frac{2\pi \ii}{n}(\beta + q\tau)(p_I + n)} \Biggr]\,.
    \end{aligned}
\end{equation}
We may express this result in a more compact form by introducing 
\begin{equation}\label{eq:YI}
    \mathbf Y_I = {\rm e}^{2\pi \ii\epsilon \left(\Delta_I - \frac{2n+ 2 p_I -1-\epsilon}{2n}\tau\right)}\,,\qquad \prod_{I=1}^3\mathbf Y_I = {\rm e}^{2\pi \ii \tau/n}\,.
\end{equation}
The quantities $\mathbf Y_I$ also satisfy 
\begin{equation}
    |\mathbf Y_I|= {\rm e}^{-\frac{2\pi \epsilon}{n}{\rm Im}\tau\left( \frac{\epsilon-1}{2} + \Bigl\{ n\frac{{\rm Im}\Delta_I}{{\rm Im}\tau}\Bigr\}\right)} <1\,.
\end{equation}
Using the definition \eqref{eq:cI}, together with \eqref{eq:YI}, the sums can be factorized as
\begin{equation}\label{eq:sumeigenvalues}
    \epsilon +  \sum_{h_2=0}^{n-1}{\rm e}^{\frac{2\pi \ii}{n}\beta h_2}a_q(h_2) = \frac{\epsilon}{1-{\rm e}^{\frac{2\pi \ii}{n}(\beta + q\tau)}}\prod_{I=1}^3\left[ 1- {\rm e}^{\frac{2\pi \ii}{n}\beta c_I}\mathbf Y_I^q\right]\,,\qquad q>0\,.
\end{equation}
To evaluate the contribution from the negative modes, 
\begin{equation}
     \epsilon +  \sum_{h_2=0}^{n-1}{\rm e}^{\frac{2\pi \ii}{n}\beta h_2}a_{-q}(h_2)\,,\qquad q>0\,,
\end{equation}
we use the relation $a_{-q}(h_2) = a_q(-h_2) = a_q(n-h_2)$, which implies 
\begin{equation}
\begin{aligned}
      \epsilon +  \sum_{h_2=0}^{n-1}{\rm e}^{\frac{2\pi \ii}{n}\beta h_2}a_{-q}(h_2) &= \epsilon + \sum_{h_2=1}^{n} {\rm e}^{-\frac{2\pi \ii }{n}\beta h_2}a_q(h_2) = \epsilon + \sum_{h_2=0}^{n-1} {\rm e}^{-\frac{2\pi \ii }{n}\beta h_2}a_q(h_2)
      \\[1mm]
      &= \frac{\epsilon}{1-{\rm e}^{\frac{2\pi \ii}{n}(-\beta + q\tau)}}\prod_{I=1}^3\left[ 1- {\rm e}^{-\frac{2\pi \ii}{n}\beta c_I}\mathbf Y_I^q\right]\,.
      \end{aligned}
\end{equation}
Plugging these expansions into \eqref{eq:eigenvalueexp2} we finally obtain, for $\alpha\ne0$,
\begin{equation}\label{eq:lambdaalphabeta}
    \lambda_{\alpha\beta} = \epsilon m\Biggl( \frac{\prod_{I=1}^3 \left[ 1- {\rm e}^{-\frac{2\pi\ii}{n}\beta c_I}\mathbf Y_I^\alpha\right]}{1-{\rm e}^{\frac{2\pi \ii}{n}(-\beta + \alpha\tau)}} +\frac{\prod_{I=1}^3 \left[ 1- {\rm e}^{\frac{2\pi\ii}{n}(\beta+r) c_I}\mathbf Y_I^{m-\alpha}\right]}{1-{\rm e}^{\frac{2\pi \ii}{n}(\beta+r + (m-\alpha)\tau)}}-1 \Biggr) + {\cal O}(m{\rm e}^{-m\varrho_n})\,.
\end{equation}
We can further simplify this expression in the large-$m$ limit. Since $|\mathbf Y_I|<1$ and $|{\rm e}^{2\pi \ii \tau/n}|<1$, we may choose a constant $\varrho'$, such that 
$$
{\rm max}\big\{|\mathbf Y_I|,|{\rm e}^{\frac{2\pi \ii}{n} \tau}| \big\} \leq {\rm e}^{-\varrho'}<1\,,\qquad I=1,2,3\,.
$$
Consequently,
\begin{equation}
    \prod_{I=1}^3 \left( 1-{\rm e}^{\frac{2\pi \ii}{n} \beta c_I}\mathbf Y_I^q\right) = 1 + {\cal O}({\rm e}^{-q\varrho'})\,,\qquad q>0\,,
\end{equation}
and similarly
\begin{equation}
 \frac{1}{1-{\rm e}^{\frac{2\pi \ii}{n}\left(\beta+q\tau\right)}} = 1 + {\cal O}({\rm e}^{-q\varrho'})\,.
\end{equation}
Using these estimates, the large-$m$ behaviour of $\lambda_{\alpha\beta}$ depends on the range of $\alpha$. For $0<\alpha \leq m/2$, the second fraction in \eqref{eq:lambdaalphabeta} differs from $1$ by an exponentially suppressed term. It therefore cancels the $-1$ appearing, leaving
\begin{equation}\label{eq:lambdaalphabeta1}
    \lambda_{\alpha\beta} = \epsilon m\frac{\prod_{I=1}^3\left[1-{\rm e}^{-\frac{2\pi \ii}{n}\beta c_I}\mathbf Y_I^\alpha\right]}{1-{\rm e}^{\frac{2\pi\ii}{n}(-\beta+\alpha\tau)}} +{\cal O}(m{\rm e}^{-(m-\alpha)\varrho'})\,,\qquad 0< \alpha \leq m/2\,.
\end{equation}
If, on the other hand, $m/2 < \alpha \leq m-1$, the first fraction differs from $1$ by an exponentially suppressed term, while the second gives the relevant contribution:
\begin{equation}\label{eq:lambdaalphabeta2}
    \lambda_{\alpha\beta} = \epsilon m\frac{\prod_{I=1}^3\left[1-{\rm e}^{\frac{2\pi\ii}{n}(\beta+r)c_I}\mathsf Y_I^{m-\alpha}\right]}{1-{\rm e}^{\frac{2\pi \ii}{n}(\beta +r + (m-\alpha)\tau)}} + {\cal O}(m{\rm e}^{-\alpha\varrho'})\,,\qquad m/2<\alpha \leq m-1\,.
\end{equation}

\paragraph{Step 5: compute the final determinant.}

We are finally ready to evaluate the Jacobian $H$ by taking the product of the eigenvalues obtained above. To this end, we assume
\begin{equation}\label{eq:gcdcond}
    {\rm gcd}(c_I,n)=1\,,\qquad I = 1,2,3\,,
\end{equation}
where the integers $c_I$ were introduced in \eqref{eq:cI}. This condition ensures that products of the form
\begin{equation}\label{eq:gcdcond2}
    \prod_{\beta=1}^{n-1} \left( 1- {\rm e}^{2\pi \ii \beta c_I/n}\right) = \begin{cases} 
n\,,& {\rm gcd}(c_I, n)=1\,,
\\[1mm]
0\,,& {\rm gcd}(c_I,n) >1\,,
    \end{cases}
\end{equation}
are non-vanishing. Indeed, if ${\rm gcd}(c_I,n)>1$, the factors vanish for the ${\rm gcd}(c_I,n)-1$ values $\beta = kn/{\rm gcd}(c_I,n)$, with $k=1,...,{\rm gcd}(c_I,n)-1$. 
More generally, for any integer $c$, defining $d = {\rm gcd}(c,n)$, one has
\begin{equation}
    \label{eq:gcdcond3}
    \prod_{\beta=1}^{n-1}\left( 1- {\rm e}^{2\pi \ii\beta c/n} y\right) = \frac{\left( 1- y^{n/d}\right)^{d}}{1-y}\,,
\end{equation}
from which we recover \eqref{eq:gcdcond2} in the $y\to 1$ limit. Nevertheless, we impose \eqref{eq:gcdcond}, since products of the form \eqref{eq:gcdcond2} arise in the computation below. 

Let us first consider the $\alpha=0$ sector. Taking the product of the eigenvalues \eqref{eq:lambda0beta}, we obtain
\begin{equation}
    \prod_{\beta=1}^{n-1}\lambda_{0\beta}= \left( \epsilon m\right)^{n-1} \prod_{\beta=1}^{n-1}\frac{\prod_{I=1}^3\left(1-{\rm e}^{2\pi \ii \beta c_I/n}\right)}{1-{\rm e}^{2\pi \ii \beta /n}}\left[ 1 + {\cal O}\left( {\rm e}^{-m\varrho_n}\right)\right]\,,
\end{equation}
Using \eqref{eq:gcdcond2} and assuming \eqref{eq:gcdcond}, we find
\begin{equation}\label{eq:product0}
     \prod_{\beta=1}^{n-1}\lambda_{0\beta}= \left( \epsilon m\right)^{n-1} n^2 \left( 1 + {\cal O}({\rm e}^{-m\varrho_n})\right)\,.
\end{equation}
We now turn to the sector $0< \alpha \leq m/2$. Taking the product over $\beta = 0,...,n-1$ of the eigenvalues \eqref{eq:lambdaalphabeta1}, and using \eqref{eq:gcdcond3} together with the coprimality condition \eqref{eq:gcdcond}, we obtain
\begin{equation}
    \prod_{\beta=0}^{n-1}\lambda_{\alpha\beta} = \left(\epsilon m\right)^n \frac{\prod_{I=1}^3\left[1-\mathbf Y_I^{n\alpha}\right]}{1-{\rm e}^{2\pi \ii \alpha\tau}}\left[ 1 + {\cal O}({\rm e}^{-(m-\alpha)\varrho'})\right]\,,\qquad 0 < \alpha \leq m/2\,.
 \end{equation}
Similarly, for $m/2< \alpha \leq m-1$, the product over the eigenvalues \eqref{eq:lambdaalphabeta2} gives
\begin{equation}
    \prod_{\beta=0}^{n-1} \lambda_{\alpha\beta}= \left(\epsilon m\right)^n \frac{\prod_{I=1}^3\left[1-{\rm e}^{2\pi \ii r}\mathsf Y_I^{n(m-\alpha)}\right]}{1-{\rm e}^{2\pi\ii r}{\rm e}^{2\pi \ii (m-\alpha)\tau}}\left[ 1 + {\cal O}({\rm e}^{-\alpha\varrho'})\right]\,.
\end{equation}
Notice that since $r\in\mathbb Z$ the dependence on this integer drops out after taking the product over $\beta$, and the resulting leading expression for the Jacobian is independent of $r$.  

Let us finally perform the final products over $\alpha$. We find
\begin{equation}
\begin{aligned}
    \prod_{\alpha=1}^{m-1}\prod_{\beta=0}^{n-1}\lambda_{\alpha\beta} &= \left(\epsilon m\right)^{n(m-1)}\Biggl(\prod_{\alpha=1}^{\lfloor\frac{m}{2}\rfloor}\frac{\prod_{I=1}^3\left[1-\mathbf Y_I^{n\alpha}\right]}{1-{\rm e}^{2\pi \ii \alpha\tau}} \Biggr)
    \\[1mm]
    &\times\Biggl(\prod_{\alpha=\lfloor\frac{m}{2}\rfloor+1}^{m-1}\frac{\prod_{I=1}^3\left[1-\mathbf Y_I^{n(m-\alpha)}\right]}{1-{\rm e}^{2\pi \ii (m-\alpha)\tau}} \Biggr)\left( 1 + {\cal O}({\rm e}^{-cm})\right)
    \\[1mm]
    &= \left(\epsilon m\right)^{n(m-1)}\Biggl[\prod_{\alpha=1}^{\lfloor\frac{m-1}{2}\rfloor}\frac{\prod_{I=1}^3\left[ 1-\mathbf Y_I^{n\alpha}\right]}{1-{\rm e}^{2\pi \ii \alpha\tau}}\Biggr]^2\left( 1 + {\cal O}({\rm e}^{-c'm})\right)\,.
    \end{aligned}
\end{equation}
for some $c,c'>0$. The above expression is valid for both $m$ odd and even.\footnote{For even $m$, the first product contains one additional factor, corresponding to $\alpha=m/2$, which can be shown to be equal to $1$ (up to suppressed terms)
$$
\frac{\prod_{I=1}^3\left[ 1 - \mathbf Y_I^{N/2}\right]}{1-{\rm e}^{\ii \pi m \tau}} = 1 + {\cal O}({\rm e}^{-m})\,,
$$
since $|\mathbf Y_I|<1$ and ${\rm Im}\tau>0$. 
} 
Since $|\mathbf Y_I|<1$ and $|{\rm e}^{2\pi \ii \tau}|<1$, the products converge as $m\to \infty$. Introducing the $q$-Pochhammer symbol
\begin{equation}
    \left(x;x\right)_\infty = \prod_{l=1}^{+\infty}\left(1-x^l\right)\,,
\end{equation}
the final large-$m$ asymptotic expression becomes
\begin{equation}
   \prod_{\alpha=1}^{m-1}\prod_{\beta=0}^{n-1}\lambda_{\alpha\beta}= \left(\epsilon m\right)^{N-n}\frac{\prod_{I=1}^3\left(\mathbf Y_I^n; \mathbf Y_I^n\right)_\infty^2}{\left(\mathsf q;\mathsf q\right)_\infty^2}\left[ 1 + {\cal O}({\rm e}^{-c'm})\right]\,,
\end{equation}
Finally, combining this with \eqref{eq:product0}, we obtain 
\begin{equation}\label{eq:finalproductJacobian}
   H = N \left(\prod_{\beta=1}^{n-1}\lambda_{0\beta} \right)\left(\prod_{\alpha=1}^{m-1}\prod_{\beta=0}^{n-1}\lambda_{\alpha\beta}\right)= N n^2\left(\epsilon m\right)^{N-1}\frac{\prod_{I=1}^3\left(\mathbf Y_I^n; \mathbf Y_I^n\right)_\infty^2}{\left(\mathsf q;\mathsf q\right)_\infty^2} \left( 1 + {\cal O}({\rm e}^{-c''N})\right)\,,
\end{equation}
for some $c''>0$. This concludes the derivation. 

\subsection{Black hole Jacobian from modularity}
\label{app:Jacobian2}

In this section, we employ the modular maps described in section \ref{secis:modular} to generate the Jacobian for the family of HL solutions \eqref{eq:largeNBH} using the modular transformations of $H$ \eqref{eq:modularJacobian}, thereby extending the results of~\cite{Mamroud:2022msu}. 

The idea is to apply the modular transformation
\begin{equation}
    \tau \mapsto \tau' = \frac{a\tau+b}{c\tau+d}\,,\qquad \Delta_{1,2} \mapsto \Delta_{1,2}' = \frac{\Delta_{1,2}}{c\tau +d}\,,\qquad \begin{pmatrix}
        a & b \\ c & d
    \end{pmatrix}\in {\rm SL}(2,\mathbb Z)\,,
\end{equation}
acting on the HL integers as
\begin{equation}
\{N/n,n,r\} \mapsto \{m',N/m',r'\} = \Bigl\{nc,\frac{N}{nc},-an \Bigr\}\,,
\end{equation}
with $c>0$, $N/nc\in\mathbb Z$ and $r=d(N/nc) \mod n$. Here, ``primed'' quantities refer to a HL solution parametrized as \eqref{eq:largeNBH}. Combined with \eqref{eq:modularJacobian}, Eq.~\eqref{eq:finalproductJacobian} gives
\begin{equation}
H_{\{m',N/m',r'\}} \left(\Delta',\tau'\right) = N\,n^2\left[ \epsilon m\left( c\tau +d\right)\right]^{N-1}\frac{\prod_{I=1}^3\left(\mathbf Y_I^n;\mathbf Y_I^n\right)_\infty^2}{\left(\mathsf q;\mathsf q\right)_\infty^2}\left[ 1 + {\cal O}\left( {\rm e}^{-c'' N}\right)\right]\,.
\end{equation}
We then rewrite the right-hand side in terms of the transformed variables. 
Let us define $\wt \tau'$ as
\begin{equation}\label{eq:appmap1}
    \wt \tau ' \equiv m'\tau' + r' = -\frac{n}{c\tau +d}\,. 
\end{equation}
Consequently, one finds
\begin{equation}\label{eq:appmap2}
   \frac{\Delta_{1,2}' }{\wt \tau'} = - \frac{\Delta_{1,2}}{n}\,,\qquad \hat{\mathsf q}= {\rm e}^{2\pi \ii \tau} = {\rm e}^{-\frac{2\pi \ii}{c}\left( d + \frac{n}{\wt\tau'}\right)}\,.
\end{equation}
The third chemical potential is found through the constraint \eqref{eq:constraintN=4SYM}, which gives 
\begin{equation}
    \Delta_3 = - \frac{n}{\wt\tau'}\Delta_3' + (2-2a-cn_0')\tau + n_0-2b-dn_0'\,.
\end{equation}
A more subtle map is one that involves the integers. Recall that the large-$m$ result depends on $n$ and $p_I$, defined by \eqref{eq:pdelta}, while the large-$n$ is written in terms of $m'$, $r'$ and $s_I$ defined as $s_I = m'\Delta_I' - \left[m'\Delta_I'\right]_{\wt\tau'}$. 

From the definition of the $p_I$ \eqref{eq:pdelta}, using \eqref{eq:appmap2}, one finds
\begin{equation}
\begin{aligned}
    p_I &= \Bigl\lfloor - \frac{{\rm Im}(m'\Delta'_I/\wt\tau')}{{\rm Im}(-1/\wt\tau')}\Bigr\rfloor +1- n + n\,\delta_{I3}(2-2a-cn_0')
    \\[1mm]
    &= s_I +1 + \Bigl\lfloor - \frac{{\rm Im}(\left[m'\Delta'_I\right]_{\wt\tau'}/\wt\tau')}{{\rm Im}(-1/\wt\tau')}\Bigr\rfloor - n + n\,\delta_{I3}(2-2a-cn_0')\,.
    \end{aligned}
\end{equation}
By definition of the discontinuous function \eqref{eq:bracket_fnc}, it follows that
\begin{equation}
  0<  \frac{{\rm Im}(\left[m'\Delta'_I\right]_{\wt\tau'}/\wt\tau')}{{\rm Im}(-1/\wt\tau')} <1\,\implies \,\Bigl\lfloor - \frac{{\rm Im}(\left[m'\Delta'_I\right]_{\wt\tau'}/\wt\tau')}{{\rm Im}(-1/\wt\tau')}\Bigr\rfloor=-1\,,
\end{equation}
which also implies
\begin{equation}
\label{eq:apppt0s}
    p_I = s_I  - n + n\,\delta_{I3}(2-2a-cn_0')\,.
\end{equation}
Finally, comparison between \eqref{eq:intconstraintN=4SYM} and \eqref{eq:constraintBHfromFT} yields
\begin{equation}
    \epsilon = 2\delta-1\,.
\end{equation}
We can therefore express the functions $\mathbf Y_I^n$ \eqref{eq:YI} using the transformed variables as
\begin{equation}\label{eq:hatYI}
    \hat{\mathbf Y}_I\equiv \mathbf Y_I^n = {\rm exp}\Bigl[ \frac{2\pi \ii}{c}\left(1-2\delta\right)\Bigl(\frac{{\rm gcd}(m',r')}{\wt\tau'}\left(m'\Delta_I' -s_I + \delta\right)-d\left(s_I-\delta\right) \Bigr)\Bigr]\,,
\end{equation}
where $n={\rm gcd}(m',r')$, $c= m'/{\rm gcd}(m',r')$ and $d$ solves $dr'+ bm' = -{\rm gcd}(m',r')$. We conclude that the Jacobian for the configurations \eqref{eq:largeNBH} becomes
\begin{equation}\label{eq:Jacobianlargen}
    H_{\{m',N/m',r'\}} = N \,({\rm gcd}(m',r'))^2\,\left[\frac{(1-2\delta)N}{\wt\tau'} \right]^{N-1}\frac{\prod_{I=1}^3\left(\hat{\mathbf Y}_I; \hat{\mathbf Y}_I\right)_\infty^2}{\left(\hat {\mathsf q};\hat {\mathsf q}\right)_\infty^2}\left[ 1 + {\cal O}({\rm e}^{-c''N})\right]\,.
\end{equation}
This result holds under the coprimality condition \eqref{eq:gcdcond}, which translates into
\begin{equation}
    {\rm gcd}\left(s_I -\delta,m',r'\right) =1\,,
\end{equation}
using \eqref{eq:apppt0s} and $n={\rm gcd}(m',r')$. 



\bibliography{BAE.bib}
\bibliographystyle{JHEP}

\end{document}